\documentclass[12pt,final]{article}

\pdfoutput=1

\IfFileExists{type1ec.sty}{\usepackage[T1]{fontenc}}{\usepackage[OT1]{fontenc}}
\usepackage[utf8]{inputenc}
\usepackage[english]{babel}
\usepackage{amsmath,amssymb,amsfonts,mathtools}
\usepackage{amsthm}
\usepackage{latexsym}
\usepackage[mathcal]{euscript}
\usepackage[final]{graphicx}
\usepackage{epsfig}
\usepackage{subfig}
\usepackage{psfrag}
\usepackage{array}
\usepackage{float}
\usepackage{cancel}
\usepackage{mathrsfs}
\usepackage{bm}
\usepackage{xcolor}
\usepackage{slashed}
\newif\ifjhepstyle
\IfFileExists{jheppub.sty}{\jhepstyletrue\usepackage{jheppub}}{\jhepstylefalse\usepackage[margin=1in]{geometry}\usepackage{titlesec}\titleformat{\section}{\large\bfseries\raggedright}{\thesection}{1em}{}\usepackage[colorlinks=true,linkcolor=blue,citecolor=blue,urlcolor=blue]{hyperref}}
\usepackage{microtype}
\usepackage{placeins,booktabs}
\setkeys{Gin}{draft=false}
\graphicspath{{./}}

\newcommand{\be}{\begin{equation}}
\newcommand{\ee}{\end{equation}}
\newcommand{\bea}{\begin{eqnarray}}
\newcommand{\eea}{\end{eqnarray}}

\newcommand{\bi}{\begin{itemize}}
\newcommand{\ei}{\end{itemize}}

\newcommand{\dd}{\mathrm d}

\begin{document}

\title{Holographic equilibration, Part I:\\[0.4em]
 {\Large Conserved Charges and Beyond Membrane Theory}}

\ifjhepstyle
\author[a,b]{Dmitry S. Ageev}
\author[b,c,a]{and Vladimir A. Bykov}

\affiliation[a]{Department of Mathematical Methods for Quantum Technologies, Steklov Mathematical Institute of Russian Academy of Sciences, Gubkina str. 8, Moscow 119991, Russia}
\affiliation[b]{Institute for Theoretical and Mathematical Physics, Lomonosov Moscow State University, 119991 Moscow, Russia}
\affiliation[c]{National University of Science and Technology MISIS, Moscow, 119049 Russia}

\emailAdd{ageev@mi-ras.ru}
\emailAdd{vbykov@itmp.msu.ru}

\else
\author{Dmitry S. Ageev and Vladimir A. Bykov\\[5pt]
\small Steklov Mathematical Institute, Russian Academy of Sciences\\
\small Lomonosov Moscow State University\\
\small National University of Science and Technology MISIS\\
\small \texttt{ageev@mi-ras.ru}, \texttt{vbykov@itmp.msu.ru}}
\date{}
\fi
\ifjhepstyle
\abstract{
In this paper we study how the initial thermal state influences the approach to local equilibrium following a homogeneous quench in a holographic conformal field theory with a conserved \(U(1)\) charge. We classify admissible transitions between thermal states and follow the evolution of entanglement entropy, spatial Wilson loops and two-point functions of neutral and charged operators from early times to saturation. To generalize the membrane description of entanglement growth to other nonlocal observables, we reformulate the macroscopic dynamics of the dual extremal surfaces in momentum space. Their critical configurations trace out a single curve in the plane of spatial and temporal momenta, even when the membrane tension is multivalued. The final state determines the curve, while the initial state selects a point on it. The geometry of the curve unifies the description of growth and saturation and reveals the relation between the characteristic velocities of equilibration and the butterfly velocity. For charged correlators, we find that the quasinormal spectrum of the final black hole defines an analogous momentum curve, with the initial screening momentum selecting a point on it.
}
\fi
\maketitle
\clearpage

\section{Introduction}
\label{sec:intro}

One of the basic questions of quantum statistical mechanics is how an isolated many-body system approaches thermal equilibrium and to what extent its properties during this process depend on the preparation of the initial state~\cite{Polkovnikov:2011,EisertFriesdorfGogolin:2015,GogolinEisert:2016,DAlessio:2016}. Local observables can approach their thermal expectation values even though the full quantum state retains all the information about its preparation under unitary evolution. This behavior can be understood in the framework of the eigenstate thermalization hypothesis (ETH)~\cite{Deutsch:1991,Srednicki:1994}, which can also be formulated in terms of reduced density matrices of subsystems in chaotic systems~\cite{DymarskyLashkariLiu:2018,LashkariDymarskyLiu:2018universality}. One can therefore study thermalization through observables supported on a spatial subsystem whose complement is large enough to act as a thermal reservoir. The relaxation of observables probing different correlations in the subsystem to their equilibrium values provides evidence for local thermalization, a process that can also be studied experimentally in isolated systems of ultracold atoms~\cite{Kaufman:2016}.

In quantum field theory the dependence of thermalization on spatial scales can be investigated by considering a global quench produced by a short spatially homogeneous perturbation. In two-dimensional conformal field theories (CFTs) the time evolution of correlation functions and the entanglement entropy can be studied analytically for certain classes of initial states~\cite{CalabreseCardy:2005,CalabreseCardy:2006,CalabreseCardy:2007,CalabreseCardy:2016,Cardy:2016}. In particular, the entanglement entropy of a sufficiently large interval grows linearly with time and saturates at a time proportional to the length of the interval, which admits a simple interpretation in terms of entangled quasiparticles propagating through the system. The study of such regimes of thermalization in strongly coupled field theories is particularly challenging and is of importance, for example, for the description of the quark-gluon plasma produced in heavy ion collisions~\cite{Berges:2021}.

The AdS/CFT correspondence provides a means of studying the dynamics of strongly coupled field theories by relating it to gravitational dynamics in a higher dimensional spacetime~\cite{Maldacena:1997re,Witten:1998thermal,LiuSonner:2020}. In this description the injection of energy and the subsequent thermalization of the system are associated with the formation of a black hole in asymptotically anti-de Sitter (AdS) spacetime~\cite{Bhattacharyya:2009}. A particularly useful feature of the holographic approach is that several nonlocal observables, such as the entanglement entropy, spatial Wilson loops and two-point functions of heavy neutral operators, can all be calculated in terms of bulk extremal surfaces of different dimensions~\cite{Balasubramanian:2011,Ryu:2006bv,Hubeny:2007xt}. This allows one to compare the thermalization time scales of different observables and their dependence on the geometry of the subsystem~\cite{Ageev:2016wilson}.

At spatial and temporal scales large compared to the local equilibration scales, the evolution of the holographic entanglement entropy exhibits universal scaling regimes~\cite{LiuSuh:2013tsunami,Liu:2013iza}. In this limit the dynamics of entanglement in chaotic systems admits an effective description in terms of a membrane in the boundary spacetime~\cite{Jonay:2018,Mezei:2018,MezeiVirrueta:2020}, with the dependence on the final state encoded in the membrane tension and the initial state entering through its entanglement entropy. Recent applications of the membrane theory concern the evolution of reflected entropy and multipartite entanglement~\cite{JiangMezeiVirrueta:2025,BalasubramanianJiangRoss:2026}. An important feature of this description is the relation between equilibration and the spreading of quantum information in chaotic systems~\cite{MezeiStanford:2017,Mezei:2017}. The velocity with which a local perturbation spreads, known as the butterfly velocity $v_B$, can be extracted from thermal out-of-time-ordered correlators (OTOCs)~\cite{Shenker:2014,RobertsSwingle:2016,MaldacenaShenkerStanford:2016,XuSwingle:2024}, and it also constrains the saturation time of the entanglement entropy~\cite{MezeiVanderSchee:2020}. The relation of the butterfly velocity and the membrane tension to the holographic drag force~\cite{Ageev:2021chaos,Ageev:2026drag} illustrates how the characteristics of quantum chaos can manifest themselves in the dynamics of different physical quantities.

In the present work we are interested in quenches of initially thermal states, for which the holographic dual involves the accretion of matter by an existing black hole. The initial entropy and correlations raise the question of which properties of the initial state are probed during the different stages of equilibration. The dependence of the relaxation dynamics on the initial temperature has been studied in free field theory~\cite{SotiriadisCalabreseCardy:2009} and in holographic models of heating, in which the influence of the initial temperature on the entanglement entropy and the mutual information was investigated~\cite{Ageev:2017wet,Ageev:2017waking}. The role of thermal correlations has also been examined in studies of holographic complexity after local quenches~\cite{Ageev:2019complexity} and of quenches of structured thermal pure states~\cite{WeiYoneta:2026}. The sensitivity of post-quench dynamics to the spectral structure of the theory has been explored in holographic studies of chaos in confining geometries and in complex-time local quenches of thermal CFTs exhibiting energy plateaux~\cite{AgeevBykov:2026confinement,AgeevBykov:2026plateaux}. Transitions between equilibrium states are subject to thermodynamic restrictions which have been studied in the presence of conserved quantities and through inequalities involving entropy production~\cite{Dabelow:2025,KibeMukhopadhyayRoy:2025,KibeRoy:2025qnec}.

In a theory with a conserved $U(1)$ charge a pulse transferring energy and charge can change both temperature and chemical potential, allowing for heating at fixed energy density and cooling accompanied by an increase in the energy density. Such quenches offer a way of distinguishing the effects of changes in the energy and entropy densities on the evolution of observables. The influence of a chemical potential on holographic thermalization and the response of charged probes to changes in the bulk geometry and gauge field have been considered in~\cite{GalanteSchvellinger:2012,CaceresKundu:2012,Giordano:2015,Ageev:2020charged}, while real-time correlation functions of charged operators have also been studied in the context of fluctuation-dissipation relations at finite density~\cite{Sharma:2026}. Of particular relevance to our problem is the dependence of the velocity of information spreading on the initial entanglement density established for quenches between charged black holes~\cite{Couch:2020}. Our aim is to understand which properties of the two thermal states govern the different stages of equilibration and whether these stages admit a common description for different nonlocal observables.

We first classify the admissible transitions between thermal states and follow the evolution of the entanglement entropy, spatial Wilson loops and two-point functions from early times up to saturation. For nonlocal observables other than entanglement entropy the membrane description can become ambiguous due to the appearance of a multivalued tension. We introduce a description in terms of critical momentum curves, generalizing the relation between the membrane tension and the entanglement growth rate considered in~\cite{Jonay:2018,AgonMezei:2021}. The final state determines the curve and the initial state selects a point on it, allowing us to determine the growth rates and characteristic velocities of equilibration, establish their relation to the butterfly velocity and classify different regimes of saturation.

For two-point functions of charged operators the coupling to the gauge field can give rise to nonmonotonic dynamics, and we find that an analogue of the geometric momentum curve emerges from the quasinormal spectrum of the final black hole. We also examine in what sense the evolution of the different observables loses its dependence on the subsystem size in the memory loss regime and how it retains information about the initial state. The limiting cases of quenches involving extremal states and those preserving the equilibrium entropy density allow us to identify further departures from the usual picture of equilibration.

This is the first of two papers devoted to local equilibration in holographic systems with conserved charges. Here we consider CFTs on a noncompact space, where arbitrarily large subsystems can still occupy a vanishing fraction of the full system and their entropy can approach that of a new thermal state even though the total entropy is preserved by the quench. In the second paper we will consider compact systems and include additional conserved charges, in particular angular momentum. For subsystems of comparable size to their complement the conservation of the total entropy can affect saturation and is related holographically to the competition between extremal surfaces of different topologies~\cite{Hubeny:2013plateaux}.

The paper is organized as follows. In Sec.~\ref{sec:rnrn-ee} we classify the quenches and study the equilibration of entanglement, while in Sec.~\ref{sec:nonlocal-k} we develop the critical momentum curve formalism for nonlocal observables. In Sec.~\ref{sec:charged} we consider the evolution of charged correlators, and in Sec.~\ref{sec:conclusion} we discuss our results and possible generalizations. In Appendix~\ref{app:ball-sign} we establish the continuous saturation for round contours with $k\geq3$.

\section{Local equilibration of entanglement in charged thermal systems}
\label{sec:rnrn-ee}\label{sec:bhbh-ee}

\subsection{Setup and classification of quenches}
\label{subsec:rnrn-setup}

We consider a $d$-dimensional conformal field theory with a conserved $U(1)$ charge $\widehat Q$, initially prepared in a thermal state at inverse temperature $\beta_i$ and chemical potential $\mu_i$, with the density matrix
\be
\varrho_i=\frac{e^{-\beta_i(H-\mu_i\widehat Q)}}{Z_i}.
\label{eq:quench-state}
\ee
At $t=0$ the system undergoes a homogeneous instantaneous quench characterized by changes in the energy and charge densities
\bea
\varepsilon(t)&=&\varepsilon_i+\Theta(t)(\varepsilon_f-\varepsilon_i),\\
\rho(t)&=&\rho_i+\Theta(t)(\rho_f-\rho_i),
\eea
where the final thermodynamic parameters $(T_f,\mu_f)$ are determined by the Gibbs state $\varrho_f$ with energy and charge densities $\varepsilon_f$ and $\rho_f$, respectively. Such a quench can be realized by a short external pulse, during which the system is coupled to a spatially homogeneous time-dependent source. In the instantaneous limit the subsequent evolution of the density matrix is given by
\be
\varrho(t)=e^{-itH}U_q\varrho_iU_q^\dagger e^{itH},\qquad t>0,
\label{eq:quench-state-2}
\ee
where $U_q$ is the unitary evolution operator associated with the pulse. The energy and charge transfer can be realized by coupling an external source to a charged operator and its Hermitian conjugate. In what follows we leave the microscopic realization of the pulse unspecified and characterize the quench by the thermodynamic parameters of the initial and final states.

The question we would like to address is how the system approaches a new equilibrium state following such a quench and how this process is affected by the thermodynamic properties of the initial thermal state. Since the evolution in (\ref{eq:quench-state-2}) is unitary, the von Neumann entropy of the full system remains equal to its initial value, while the thermodynamic entropy associated with the final energy and charge densities can differ from that of the initial state. For a generic quench the density matrix of the full system thus cannot evolve into the final Gibbs density matrix. However, the information about the initial state preserved under unitary evolution can be encoded in correlations extending over different parts of the system, allowing the observables restricted to a particular subsystem to approach their thermal expectation values.

This motivates us to consider the process of equilibration from the point of view of a spatial subsystem $A$, which can exchange energy and charge with its complement $\bar A$, the latter playing the role of an effective thermal reservoir in the noncompact system. We take the subsystem $A$ itself to be macroscopic, with its characteristic size large compared to the relevant microscopic scales. Local equilibration then corresponds to the approach of the reduced density matrix $\varrho_A(t)=\operatorname{Tr}_{\bar A}\varrho(t)$ to the reduced density matrix of the final Gibbs state $\varrho_{f,A}=\operatorname{Tr}_{\bar A}\varrho_f$.

To study this process we first consider the evolution of the entanglement entropy $S_A(t)=-\operatorname{Tr}_A(\varrho_A(t)\log\varrho_A(t))$, denoting its equilibrium values in the initial and final thermal states by $S_i$ and $S_f$, respectively,
\be
S_a=-\operatorname{Tr}_A(\varrho_{a,A}\log\varrho_{a,A}),\qquad \varrho_{a,A}=\operatorname{Tr}_{\bar A}\varrho_a,\qquad a=i,f.
\label{eq:thermal-reduced-entropy}
\ee
Due to the correlations across the entangling surface, the reduced density matrix $\varrho_{f,A}$ in general differs from the Gibbs density matrix constructed with the Hamiltonian restricted to $A$, and hence $S_f$ depends on the size and shape of the subsystem as well as on the final thermodynamic parameters. Of particular interest to us is how the presence of energy, charge and entropy in the initial state affects the different regimes of the entanglement entropy evolution and the time at which it saturates to the equilibrium value $S_f$, as compared to thermalization following a quench from the vacuum state.

\subsection*{Holographic dual of quench}

We work in the holographic CFT dual to Einstein--Maxwell gravity in asymptotically AdS$_{d+1}$ spacetime, with the bulk action
\be
I=\frac{1}{16\pi G_N}\int d^{d+1}x\sqrt{-g}\left[\mathcal R+\frac{d(d-1)}{L^2}-\frac{L^2}{4g^2}F_{MN}F^{MN}\right],
\label{eq:rnrn-action}
\ee
where $L$ is the AdS radius and $g$ is the gauge coupling. Following the holographic description of homogeneous quenches in \cite{LiuSuh:2013tsunami,Liu:2013iza,Bhattacharyya:2009}, we model the quench by an infalling null shell separating two planar Reissner--Nordstr\"om (RN) black hole (BH) geometries. Such a description is understood as an effective gravity dual of the unitary evolution induced by a short external pulse in the boundary theory, with the emergence of the Vaidya geometry from a time-dependent boundary source demonstrated in the uncharged setting in \cite{Bhattacharyya:2009}. In extending this description to charged quenches we assume a microscopic realization of the pulse compatible with (\ref{eq:quench-state-2}) and an appropriate charged matter content in the bulk. The corresponding RN--Vaidya metric in ingoing Eddington--Finkelstein coordinates takes the form
\be
ds^2=\frac{L^2}{z^2}\left[-h(v,z)dv^2-2dvdz+d\vec x^{\,2}\right],
\label{eq:bhbh-metric}
\ee
where the shell is located at $v=0$ and the coordinate $v$ coincides with the boundary time $t$ at $z=0$. In the thin-shell limit the blackening factor is given by
\be
h(v,z)=h_i(z)+\Theta(v)[h_f(z)-h_i(z)],
\label{eq:bhbh-metric-2}
\ee
with the functions $h_i(z)$ and $h_f(z)$ describing the initial and final stationary geometries, respectively,
\be
h_a(z)=1-m_a z^d+q_a^2z^{2d-2},\qquad a=i,f,
\label{eq:bhbh-metric-3}
\ee
where $m_a$ is mass parameter and $q_a$ is charge parameter of black hole. 

We consider $d>2$ and denote the positions of the outer horizons of the initial and final black holes by $z_i$ and $z_f$, respectively. Introducing the dimensionless parameter $\alpha_a=q_a^2z_a^{2d-2}$, we express the mass parameter and the Hawking temperature as
\be
m_a=\frac{1+\alpha_a}{z_a^d},\qquad T_a=-\frac{h_a'(z_a)}{4\pi}=\frac{d-(d-2)\alpha_a}{4\pi z_a}.
\label{eq:rnrn-thermo}
\ee
In the gauge in which the electric potential vanishes at the horizon, the time component of the gauge field in static coordinates is given by
\be
A_{\tau_a}(z)=\mu_a\left[1-\left(\frac{z}{z_a}\right)^{d-2}\right],\qquad \mu_a=g\sqrt{\frac{2(d-1)}{d-2}}\,q_a z_a^{d-2}.
\label{eq:rnrn-gauge}
\ee
From the boundary perspective $T_a$ and $\mu_a$ determine the temperature and chemical potential of the corresponding thermal states, while their entropy, energy and charge densities are related to the parameters of the bulk geometries as
\be
s_a=\frac{L^{d-1}}{4G_Nz_a^{d-1}},\qquad \varepsilon_a=\frac{(d-1)L^{d-1}}{16\pi G_N}m_a,\qquad \rho_a=\frac{L^{d-1}\sqrt{2(d-1)(d-2)}}{16\pi G_Ng}q_a.
\label{eq:rnrn-thermo-2}
\ee
These quantities satisfy the first law of thermodynamics $d\varepsilon=Tds+\mu d\rho$, with the chemical potential expressed in terms of the charge density as
\be
\mu_a=\frac{16\pi G_Ng^2}{(d-2)L^{d-1}}\rho_a z_a^{d-2}.
\ee

Of particular interest to us will be the case of extremal black holes, for which the inner and outer horizons coincide. While the nonextremal geometries correspond to $0\leq\alpha_a<d/(d-2)$, the extremality condition $\alpha_a=d/(d-2)$ determines the mass and charge parameters in terms of the horizon position
\be
m_a=\frac{2(d-1)}{(d-2)z_a^d},\qquad q_a^2=\frac{d}{(d-2)z_a^{2d-2}}.
\ee
In the dual boundary theory such geometries describe states at zero temperature with nonvanishing energy, charge and entropy densities. In particular, using (\ref{eq:rnrn-gauge}) and (\ref{eq:rnrn-thermo-2}), we obtain the extremal relations
\be
T_a=0,\qquad |\mu_a|=\frac{g\sqrt{2d(d-1)}}{(d-2)z_a},\qquad s_a=\frac{4\pi g|\rho_a|}{\sqrt{2d(d-1)}}.
\ee
The nonvanishing entropy density at zero temperature distinguishes the extremal states from the vacuum state of the boundary theory and gives an extensive initial contribution to the entanglement entropy of a large subsystem. As we will see below, the near-horizon geometry introduces additional scales in the evolution following weak quenches from such states.

\subsection*{Classification of quenches}

The homogeneous quenches can describe transitions between two charged black holes (RN--RN), two uncharged black holes (BH--BH), as well as transitions between charged and uncharged geometries (RN--BH and BH--RN). To classify these transitions we impose two types of consistency conditions, arising from thermodynamics in the boundary theory and from the null energy condition (NEC) in the bulk.

In the presence of several conserved quantities the passivity condition applies to the generalized Gibbs generator $H-\mu_i\widehat Q$ \cite{Guryanova:2016,Sagawa:2012}. Introducing a finite-volume regulator $V$ and using the positivity of quantum relative entropy $D(\varrho\Vert\sigma)=\operatorname{Tr}[\varrho(\log\varrho-\log\sigma)]$ we obtain
\be
D(\varrho(t)\Vert\varrho_i)=\beta_i V\left[(\varepsilon_f-\varepsilon_i)-\mu_i(\rho_f-\rho_i)\right]\geq0.
\label{eq:passivity}
\ee
Another restriction follows from the positivity of the relative entropy with respect to the final Gibbs state $\varrho_f$. Since the expectation values of $H$ and $\widehat Q$ in the two states coincide and the evolution of $\varrho(t)$ is unitary, we have
\be
D(\varrho(t)\Vert\varrho_f)=S(\varrho_f)-S(\varrho_i)\geq0,
\label{eq:passivity-2}
\ee
where $S(\varrho_{i,f})$ denotes the von Neumann entropy of the full system, which for a Gibbs state coincides with its thermodynamic entropy. Dividing (\ref{eq:passivity-2}) by $V$ and taking the thermodynamic limit $V\to\infty$, we obtain the condition $s_f\geq s_i$, where $s_i$ and $s_f$ are the thermodynamic entropy densities of the initial and final states, respectively.

Using (\ref{eq:rnrn-thermo})--(\ref{eq:rnrn-thermo-2}), we express the two thermodynamic conditions in terms of the parameters of the initial and final geometries
\be
\mathcal W_i=m_f-m_i-2q_i(q_f-q_i)z_i^{d-2}\geq0.
\ee
\be
s_f\geq s_i\qquad\Longleftrightarrow\qquad z_f\leq z_i.
\ee
For nonextremal RN geometries the entropy condition implies the passivity condition. Indeed, expressing the mass parameters through the horizon positions and charges, we rewrite the generalized work as
\be
\begin{aligned}
\mathcal W_i={}&
\frac{1}{z_f^d}-\frac{1}{z_i^d}
-q_i^2z_i^{d-2}\left[\left(\frac{z_i}{z_f}\right)^{d-2}-1\right]\\
&+z_f^{d-2}\left[q_f-q_i\left(\frac{z_i}{z_f}\right)^{d-2}\right]^2.
\end{aligned}
\ee
For $z_f\leq z_i$ one has
\be
\left(\frac{z_i}{z_f}\right)^d-1
\geq\frac{d}{d-2}
\left[\left(\frac{z_i}{z_f}\right)^{d-2}-1\right],
\ee
which, together with $q_i^2z_i^{2d-2}\leq d/(d-2)$, ensures that $\mathcal W_i\geq0$. For extremal endpoints we understand the thermodynamic inequalities as limiting conditions obtained from the positive-temperature Gibbs states.

The second type of restriction is imposed by the NEC for the matter supporting the charged Vaidya geometry \cite{Ori:1991,Chatterjee:2016,Caceres:2014}. As discussed in \cite{Callan:2012,Caceres:2014}, violations of the NEC in Vaidya geometries can lead to violations of strong subadditivity of the holographic entanglement entropy when the extremal surfaces probe the NEC-violating region. We therefore restrict our consideration to quenches for which the evolution of the extremal surfaces takes place within the region where the NEC is satisfied.

For the thin shell the NEC takes the form
\be
m_f-m_i-(q_f^2-q_i^2)z^{d-2}\geq0,
\label{eq:rnrn-nec-bulk}
\ee
and can be expressed in terms of the difference between the initial and final blackening factors
\be
h_i(z)-h_f(z)=z^d\left[m_f-m_i-(q_f^2-q_i^2)z^{d-2}\right]\geq0.
\label{eq:rnrn-nec-bulk-2}
\ee
It follows from (\ref{eq:rnrn-nec-bulk}) that transitions with decreasing energy density necessarily violate the NEC in the vicinity of the boundary, while at fixed energy density the magnitude of the charge density cannot increase. Depending on the changes in the energy and charge densities, we distinguish three types of transitions with a nontrivial change of the bulk metric
\begin{equation}\tag{A}\label{eq:rnrn-case-A}
m_f-m_i=0,\qquad q_f^2-q_i^2<0,
\end{equation}
\begin{equation}\tag{B}\label{eq:rnrn-case-B}
m_f-m_i>0,\qquad q_f^2-q_i^2\leq0,
\end{equation}
\begin{equation}\tag{C}\label{eq:rnrn-case-C}
m_f-m_i>0,\qquad q_f^2-q_i^2>0.
\end{equation}

A reversal of the signed charge at fixed mass and charge magnitude, $q_f=-q_i\ne0$ and $m_f=m_i$, leaves the metric unchanged, so the neutral geometric observables considered below are insensitive to this transition, although its realization by a charged shell requires a separate analysis.

We will refer to the transition (\ref{eq:rnrn-case-A}) as isoenergetic discharging, since the system is heated by decreasing the magnitude of the charge density at fixed energy. It describes RN--RN transitions, including the RN--BH transition when $q_f=0$. Both the boundary thermodynamic conditions and the bulk NEC are satisfied.

We will refer to the transition (\ref{eq:rnrn-case-B}) as energetic discharging, with the energy density increasing at constant or decreasing magnitude of the charge density. The name includes the limiting case of unchanged charge magnitude, which still allows for a reversal of the signed charge. Such quenches describe RN--RN, RN--BH and BH--BH transitions, with the latter corresponding to $q_i=q_f=0$. As for isoenergetic discharging, the thermodynamic entropy increases and the NEC is satisfied at every value of the radial coordinate.

For charging transitions (\ref{eq:rnrn-case-C}) the increase of both the energy and the magnitude of the charge density corresponds to RN--RN and BH--RN transitions and leads to a violation of the NEC in the region $z>z_{\rm NEC}$, where
\be
z_{\rm NEC}^{d-2}=\frac{m_f-m_i}{q_f^2-q_i^2}=\frac{(d-2)L^{d-1}(\varepsilon_f-\varepsilon_i)}{8\pi G_Ng^2(\rho_f^2-\rho_i^2)}.
\label{eq:rnrn-znec}
\ee
Let us first exclude transitions with decreasing thermodynamic entropy, which are incompatible with the boundary condition following from (\ref{eq:passivity-2}). For such transitions one has $z_i<z_f$, and using $h_f(z_i)>0$ in (\ref{eq:rnrn-nec-bulk-2}) we obtain the ordering $z_{\rm NEC}<z_i<z_f$. For this ordering the NEC-violating region extends into the exterior of both black holes and lies within the range of radial depths relevant to the evolution of extremal surfaces for sufficiently large subsystems.

The remaining charging transitions can be divided into two classes according to the relation between the initial and final thermodynamic entropy densities
\begin{equation}\tag{C1}\label{eq:rnrn-case-C1}
s_f>s_i,\qquad z_f<z_i,\qquad z_{\rm NEC}>z_f,
\end{equation}
\begin{equation}\tag{C2}\label{eq:rnrn-case-C2}
s_f=s_i,\qquad z_f=z_i=z_{\rm NEC}.
\end{equation}
Both cases include transitions between charged geometries and transitions from an initially uncharged black hole to a charged one.

We will refer to the transition (\ref{eq:rnrn-case-C1}) as nonisentropic charging, for which the thermodynamic entropy increases, while the temperature of the final state can be either higher or lower than the initial one. The ordering $z_{\rm NEC}>z_f$ follows from $h_i(z_f)>0$ and (\ref{eq:rnrn-nec-bulk-2}). Depending on the parameters of the quench, the extremal surfaces can probe the NEC-violating region. As we will see below, in the limit of large subsystems the maximal radial depth reached by the extremal surfaces approaches the initial horizon $z_i$. To ensure that the entire evolution takes place within the region where the NEC is satisfied, we therefore impose the sufficient condition
\be
z_{\rm NEC}>z_i.
\label{eq:c1-full-depth}
\ee
Equivalently, one has $h_f(z_i)<0$, so that the initial horizon lies between the inner and outer horizons of the final geometry.

The transition (\ref{eq:rnrn-case-C2}), which we will refer to as isentropic charging, describes cooling at fixed horizon position and hence at constant thermodynamic entropy density, with the NEC satisfied in the exterior of both black holes. At $z_i=z_f=z_h$ the generalized work reduces to $\mathcal W_i=(q_f-q_i)^2z_h^{d-2}\geq0$, so that both boundary thermodynamic inequalities are satisfied. The classification of the quenches considered in this work is summarized in Table~\ref{tab:quench-classification}.

\begin{table}[htbp]
 \centering
 \begin{tabular}{clcccc}
 \toprule
 Case & Type of quench & $\varepsilon_f-\varepsilon_i$ & $|\rho_f|-|\rho_i|$ & $s_f-s_i$ & NEC restriction \\
 \midrule
 A & Isoenergetic discharging & $=0$ & $<0$ & $>0$ & All $z$ \\
 B & Energetic discharging & $>0$ & $\leq0$ & $>0$ & All $z$ \\
 C1 & Nonisentropic charging & $>0$ & $>0$ & $>0$ & $z_{\rm NEC}>z_i$ \\
 C2 & Isentropic charging & $>0$ & $>0$ & $=0$ & $z_{\rm NEC}=z_i=z_f$ \\
 \bottomrule
 \end{tabular}
 \caption{Classification of quenches involving a nontrivial change of the bulk metric. The last column indicates the radial restrictions imposed in our analysis, with the NEC satisfied at all radial depths for the two types of discharging and (\ref{eq:c1-full-depth}) imposed for nonisentropic charging.}
 \label{tab:quench-classification}
\end{table}

Nevertheless, the interpretation of isentropic charging as a process of equilibration requires additional consideration.

Since the von Neumann entropy of the full system in a Gibbs state coincides with its thermodynamic entropy, the exact equality of the initial and final thermodynamic entropies at finite volume would imply the vanishing of the relative entropy in (\ref{eq:passivity-2}). In this case the pulse itself would have to transform the initial Gibbs state into the final one, and the subsequent evolution would be stationary.

Of particular relevance to this case is the result of \cite{Jaksic:2022ckg}, where for a class of translation-invariant quantum spin systems it was shown that a nontrivial process of approach to thermal equilibrium is accompanied by a strict increase of the thermodynamic entropy density. Although the applicability of this result to the charged continuum CFT considered here requires additional justification, it suggests that isentropic charging should be regarded as a degenerate limit of the equilibration process. Furthermore, the equality of the classical horizon areas establishes the equality of the entropy densities only at leading semiclassical order.

A related difficulty arises on the gravity side, which can be seen by considering a smooth charged shell with $m(v)=z_h^{-d}+q(v)^2z_h^{d-2}$, so that the horizon remains at $z=z_h$ throughout the pulse. The contribution of the external matter to the null stress tensor is proportional to $\partial_v m-2q\partial_v q\,z^{d-2}$ and vanishes at the horizon, while the charge current proportional to $\partial_v q$ remains nonzero. The surface at which the null-fluid energy vanishes coincides with the null horizon, so the construction of a charged-fluid continuation by matching to an outgoing Vaidya solution on a spacelike surface \cite{Ori:1991,Chatterjee:2016} does not apply directly. For regular minimally coupled charged scalar matter the vanishing null stress on the horizon would also imply a vanishing charge flux through it.

In what follows we consider isentropic charging as a degenerate limit of nonisentropic charging, leaving the question of its microscopic realization open. As we will see below, the shell still joins distinct geometries outside the common horizon, and despite the equality of the thermodynamic entropy densities the entanglement entropy evolves nontrivially due to the different correlations in the two thermal states.

Let us now specify which transitions involving extremal black holes are compatible with the restrictions imposed above. For both isoenergetic and energetic discharging an initially extremal black hole necessarily evolves into a nonextremal one, since $h_f(z_i)<0$. The same holds for nonisentropic charging under the condition (\ref{eq:c1-full-depth}). Indeed, the blackening factor of an extremal RN black hole is nonnegative on both sides of its double horizon, so that a transition to a final extremal geometry at $z_f<z_i$ would require $z_{\rm NEC}<z_i$.

Within the limiting geometry of isentropic charging one can consider charging towards extremality, with the temperature decreasing to zero at fixed horizon position. An initially extremal black hole cannot undergo such a transition, since a further increase of the charge parameter at fixed horizon position would violate the condition $\alpha_f\leq d/(d-2)$. Consequently, within the restrictions imposed on the quenches, we distinguish quenches from extremal states accompanied by an increase of the thermodynamic entropy density and isentropic charging towards extremality, while nontrivial transitions between two extremal geometries are excluded.

\subsection{Extremal surfaces and entanglement dynamics}
\label{subsec:rnrn-early}

We now turn to the holographic description of the entanglement entropy evolution. In the time-dependent geometry, the holographic prescription for entanglement entropy \cite{Ryu:2006bv,Hubeny:2007xt} gives
\be
 S_A(R,t)=\frac{\mathcal A[\gamma_A(R,t)]}{4G_N},
 \label{eq:bhbh-hrt}
\ee
where $\gamma_A$ is a spacelike extremal surface homologous to the boundary region $A$ and anchored on its entangling surface at boundary time $t$. If there are several admissible extremal surfaces satisfying these conditions, in the Hubeny--Rangamani--Takayanagi (HRT) prescription one has to select the surface with the smallest regulated area.

We consider two types of subsystems, an infinite strip of width $2R$ defined by $-R\leq x_1\leq R$ with the remaining spatial coordinates extending to infinity, and a ball of radius $R$ defined by $|\vec x|\leq R$. Denoting the regulated transverse area of one of the faces of the strip by $A_\perp$ and the area of a unit $(d-2)$-dimensional sphere by $\Omega_{d-2}$, we introduce the area $A_\Sigma$ of the entangling surface and the volume $V_A$ of the subsystem
\begin{gather}
 A_\Sigma=\begin{cases}2A_\perp,&\text{strip},\\ \Omega_{d-2}R^{d-2},&\text{ball},\end{cases}
 \label{eq:planar-region-measures} \\
 V_A=\begin{cases}2A_\perp R,&\text{strip},\\ \Omega_{d-2}R^{d-1}/(d-1),&\text{ball}.\end{cases}
 \label{eq:planar-region-measures-2}
\end{gather}
For both subsystems the symmetries of the problem allow us to describe the extremal surface by two functions $z(s)$ and $v(s)$, where $s=x_1$ on the half-strip $0\leq x_1\leq R$ and $s=r=|\vec x|$ for the ball. We can then write the area functional for both geometries in the same form
\be
\mathcal A[z,v]=\mathcal N\int_0^R ds\,\frac{\omega(s)}{z^{d-1}}\sqrt{\mathcal W},
\qquad \mathcal W=1-h(v,z)v'^2-2v'z',
\label{eq:bhbh-common-functional}
\ee
where the geometrical factors are given by
\be
\omega(s)=\begin{cases}
1,&\text{strip},\\
s^{d-2},&\text{ball},
\end{cases}
\ee
\be
\mathcal N=\begin{cases}
L^{d-1}A_\Sigma,&\text{strip},\\
L^{d-1}\Omega_{d-2},&\text{ball}.
\end{cases}
\ee
Here primes on the embedding functions denote differentiation with respect to $s$, and the normalization for the strip includes both halves of the surface. The Euler--Lagrange equations corresponding to variations of $z(s)$ and $v(s)$ are
\begin{gather}
 \frac{d}{ds}\left(\frac{\omega(s)v'}{z^{d-1}\sqrt{\mathcal W}}\right)
 =\frac{\omega(s)}{z^{d-1}\sqrt{\mathcal W}}
 \left(\frac{d-1}{z}\mathcal W+\frac{v'^2}{2}\,\partial_z h\right),
 \label{eq:bhbh-euler-lagrange} \\
 \frac{d}{ds}\left(\frac{\omega(s)[z'+h(v,z)v']}{z^{d-1}\sqrt{\mathcal W}}\right)
 =\frac{\omega(s)v'^2}{2z^{d-1}\sqrt{\mathcal W}}\,\partial_v h.
 \label{eq:bhbh-euler-lagrange-2}
\end{gather}
In a stationary part of the geometry $\partial_v h_a=0$, so that from (\ref{eq:bhbh-euler-lagrange-2}) we obtain the integral of motion
\be
 \mathcal P_a=\frac{\omega(s)[z'+h_a(z)v']}{z^{d-1}\sqrt{\mathcal W_a}},
 \qquad a=i,f,
 \label{eq:bhbh-static-momentum}
\ee
where $\mathcal W_a$ is obtained from $\mathcal W$ by setting $h=h_a$. This integral of motion exists for both geometries and in the following we will use the common equations (\ref{eq:bhbh-euler-lagrange}) and (\ref{eq:bhbh-euler-lagrange-2}).\footnote{The strip admits an additional integral of motion due to translation invariance in the spatial coordinate $s$, which we do not use in the common analysis of the two subsystems.}

A regular solution satisfies the center conditions
\be
 z(0)=p,\qquad v(0)=v_*,\qquad z'(0)=v'(0)=0,
 \label{eq:bhbh-center}
\ee
where $p$ and $v_*$ are to be determined from the boundary anchoring. For the shell-crossing solutions the central part of the surface lies in the initial geometry and $v_*<0$. Since (\ref{eq:bhbh-center}) implies $\mathcal P_i=0$, the initial part satisfies $z'+h_i(z)v'=0$ and hence lies on a constant static-time slice of the initial geometry.

\begin{figure}[t]
 \centering
 \includegraphics[width=0.94\textwidth]{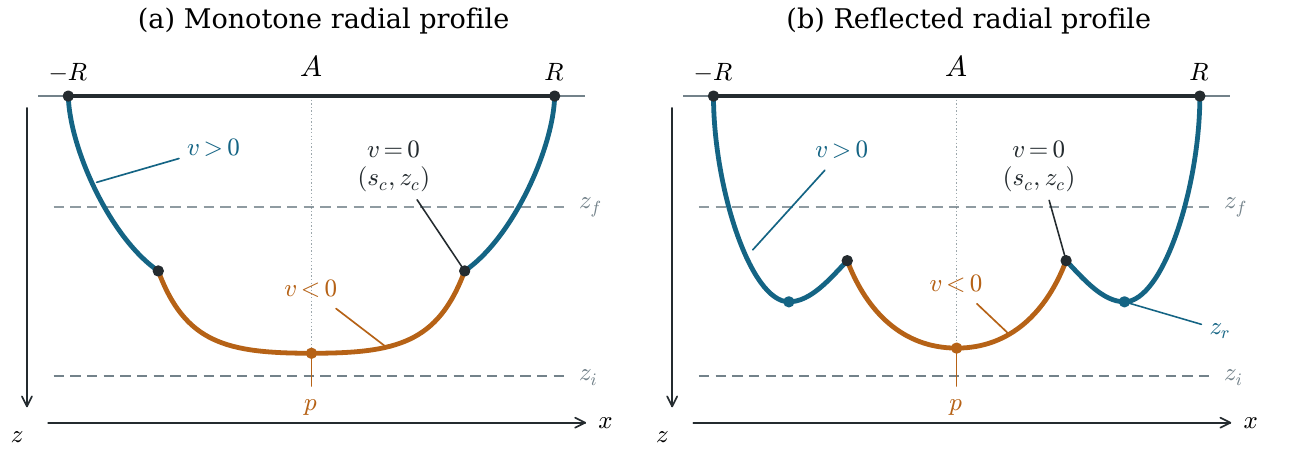}
 \caption{Schematic $(x,z)$ projections of the extremal surface for a strip or a section of a ball through its center. The orange and blue curves correspond to the initial and final geometries and are joined at the intersections with the shell $v=0$. The left and right panels show a monotone profile and a reflected profile with turning depth $z_r$, respectively. The dashed lines indicate the depths of the stationary horizons.}
 \label{fig:planar-shell-crossing}
\end{figure}

Let us denote by $s_c$ the spatial coordinate at which the surface intersects the shell and by $z_c=z(s_c)$ the corresponding depth. The functions $z$ and $v$ are continuous at the intersection, whereas their derivatives are determined by integrating (\ref{eq:bhbh-euler-lagrange}) and (\ref{eq:bhbh-euler-lagrange-2}) across $v=0$, where $\partial_v h=[h_f(z)-h_i(z)]\delta(v)$. The resulting refraction conditions at a transverse crossing are
\begin{gather}
 v'_+=v'_-\equiv v'_c,
 \label{eq:bhbh-shell-refraction} \\
 z'_+=z'_-+\frac{h_i(z_c)-h_f(z_c)}{2}v'_c,
 \label{eq:bhbh-shell-refraction-2}
\end{gather}
where $-$ and $+$ correspond to the initial and final sides of the shell, respectively, and $\mathcal W$ is continuous at the crossing. Using $z'_-=-h_i(z_c)v'_c$ in (\ref{eq:bhbh-shell-refraction-2}) we find that $z'_+=-[h_i(z_c)+h_f(z_c)]v'_c/2$. For the solutions with $v'_c>0$ this gives two possible types of trajectories in the final geometry
\be
 z'_+>0\qquad\Longleftrightarrow\qquad h_i(z_c)+h_f(z_c)<0,
 \label{eq:bhbh-reflection-condition}
\ee
with the threshold given by $h_i(z_c)+h_f(z_c)=0$. While in the monotone case the surface goes towards the boundary after crossing the shell, in the reflected case it first moves deeper into the final geometry and, if a returning solution exists, reaches a depth $z_r>z_c$ at which $z'=0$. Both types of surfaces are illustrated in Fig.~\ref{fig:planar-shell-crossing} in a spatial section through the center of the subsystem.

In each stationary geometry the ingoing Eddington--Finkelstein coordinate $v$ is related to the static time coordinate $\tau_a$ by $v=\tau_a-\int_0^z d\zeta/h_a(\zeta)$, with $a=i,f$. Since at the boundary the static time coordinate coincides with the boundary time $t$, at a radial cutoff $z=\epsilon$ the anchoring conditions are given by
\be
z(R)=\epsilon,\qquad v(R)=t-\int_0^\epsilon\frac{d\zeta}{h_f(\zeta)}.
\label{eq:bhbh-boundary}
\ee
The family of shell-crossing extremal surfaces is parametrized by the radial depth $p$ at the center of the surface and the radial position $z_c$ of its intersection with the shell. For given $p$ and $z_c$ we solve the equations of motion in the initial geometry up to the shell, impose the refraction conditions (\ref{eq:bhbh-shell-refraction}) and (\ref{eq:bhbh-shell-refraction-2}) and continue the solution in the final geometry until it reaches the boundary. In this way we determine the subsystem size $R(p,z_c)$, the boundary time $t(p,z_c)$ and the corresponding area of the extremal surface.

Since we are interested in the evolution of the entanglement entropy for a subsystem of fixed size, we need to express the area as a function of the boundary variables $R$ and $t$, selecting the surface with the smallest area whenever several admissible solutions exist. For the subsequent analysis it is convenient to consider the derivative of the entanglement entropy with respect to the boundary time at fixed $R$.

Denoting the integrand in (\ref{eq:bhbh-common-functional}) by $\mathcal L=\omega(s)z^{-(d-1)}\sqrt{\mathcal W}$, the variation of the area on a family of extremal surfaces reduces to the boundary terms
\[
\delta S_A=\frac{\mathcal N}{4G_N}
\left[\frac{\partial\mathcal L}{\partial z'}\delta z+
\frac{\partial\mathcal L}{\partial v'}\delta v\right]_0^R.
\]
The contributions at the shell cancel due to the refraction conditions, while the contribution at the center vanishes by (\ref{eq:bhbh-center}). At fixed $R$ and radial cutoff $\epsilon$, the anchoring conditions (\ref{eq:bhbh-boundary}) give $\delta z(R)=0$ and $\delta v(R)=\delta t$. Using
\[
\left.\frac{\partial\mathcal L}{\partial v'}\right|_{s=R}
=-\left.\frac{\omega(s)[h_f(z)v'+z']}{z^{d-1}\sqrt{\mathcal W_f}}\right|_{s=R}
=-\mathcal P_f,
\]
we obtain the Hamilton-Jacobi equation
\be
\frac{\partial S_A}{\partial t}=-\frac{\mathcal N}{4G_N}\mathcal P_f.
\label{eq:exact-rate}
\ee
For a shell-crossing surface the value of $\mathcal P_f$ can be expressed in terms of the embedding functions at the shell using (\ref{eq:bhbh-static-momentum}) and the refraction conditions
\be
\mathcal P_f=-\frac{\omega(s_c)[h_i(z_c)-h_f(z_c)]v'_c}{2z_c^{d-1}\sqrt{\mathcal W_c}}.
\ee
The problem of determining the time dependence of the entanglement entropy thus reduces to expressing the position of the shell crossing $(s_c,z_c)$ and the values of the embedding functions and their derivatives at this point in terms of the boundary variables $R$ and $t$.

\subsection*{Equilibrium entanglement entropy in the large-$R$ limit}

To study local equilibration in the macroscopic regime we consider the limit of large subsystems, taking $R$ large compared with the characteristic microscopic scales of both the initial and final states. Depending on the values of $RT_a$ and $R|\mu_a|$, one can distinguish different regimes of the equilibrium entanglement entropy \cite{KunduPedraza:2016}. Since we are interested in the regime in which the leading finite contribution to the entanglement entropy is extensive, the relevant length scale is set by the horizon position $z_a$, which depends on both temperature and chemical potential. In particular, at vanishing chemical potential we have $z_a\sim T_a^{-1}$, whereas in the limit of vanishing temperature we have $z_a\sim g/|\mu_a|$. In what follows we therefore take $R\gg z_i,z_f$ at fixed thermodynamic parameters, which away from extremality corresponds to $RT_i,RT_f\gg1$ without imposing an additional restriction on $R\mu_i$ and $R\mu_f$.

For the strip and the ball the equilibrium entanglement entropy at finite temperature and chemical potential has been studied in detail in \cite{KunduPedraza:2016,Gushterov:2017}, with integral representations for the strip and a large-subsystem expansion applicable to both geometries. Here we are interested in the large-$R$ behavior of the equilibrium entropies $S_i$ and $S_f$, which can be understood directly from the geometry of the corresponding extremal surfaces. Using $\mathcal P_a=0$ in (\ref{eq:bhbh-common-functional}), we write the entropy in either of the equilibrium states as
\be
S_a(\epsilon)=\frac{\mathcal N}{4G_N}
\int_0^R ds\,\frac{\omega(s)}{z^{d-1}}
\sqrt{1+\frac{z'^2}{h_a(z)}},\qquad a=i,f.
\label{eq:static-planar-area}
\ee

\begin{figure}[t]
 \centering\includegraphics[width=0.79\textwidth]{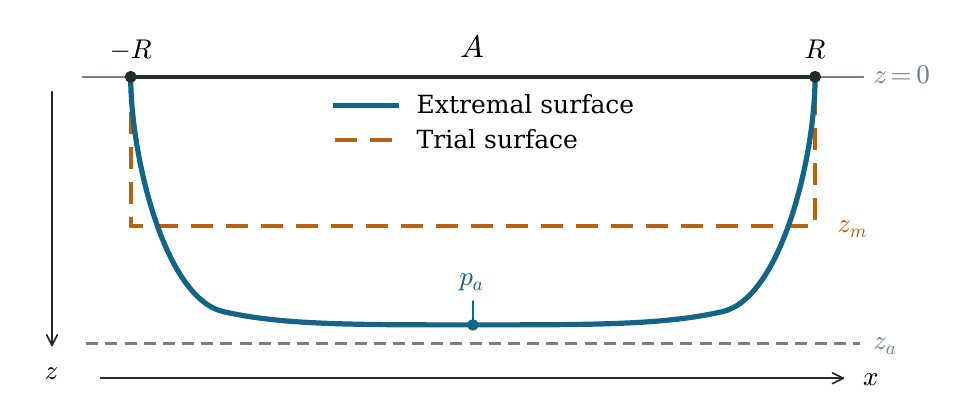}
 \caption{Schematic $(x,z)$ projection of the static extremal surface (blue) and the auxiliary trial surface (dashed orange) for a strip or a section of a ball through its center. The horizontal part of the trial surface at $z=z_m$ gives a contribution proportional to the volume of $A$, while the vertical part is proportional to the area of its boundary. The turning point $p_a$ of the extremal surface approaches the horizon $z=z_a$ as the size of the subsystem increases.}
 \label{fig:planar-equilibrium-trial}
\end{figure}

Let us first see how the position of the turning point $p_a=z(0)$ depends on the size of the subsystem. At fixed cutoff a surface whose turning point remains at a finite distance from the horizon has an area per unit spatial volume bounded from below by $L^{d-1}/p_a^{d-1}$. Now consider an auxiliary trial surface consisting of a horizontal part at some fixed depth $z_m<z_a$ and a vertical part connecting it to the boundary, as illustrated in Fig.~\ref{fig:planar-equilibrium-trial}.
The horizontal part has area $L^{d-1}V_A/z_m^{d-1}$, while at fixed cutoff and $z_m$ the area of the vertical part is proportional to $A_\Sigma$. Since the area of the minimal surface cannot exceed that of the trial surface, we have
\be
\frac{L^{d-1}}{p_a^{d-1}}\leq
\frac{4G_NS_a(\epsilon)}{V_A}\leq
\frac{L^{d-1}}{z_m^{d-1}}+O(A_\Sigma/V_A).
\ee
For both geometries $A_\Sigma/V_A$ vanishes as $R$ increases, and since $z_m$ can be chosen arbitrarily close to $z_a$ we obtain $p_a\to z_a$ in the large-$R$ limit.

To determine the rate of this approach for a nonextremal black hole, we introduce $\psi(s)=\sqrt{1-z(s)/z_a}$ and expand the integrand in (\ref{eq:static-planar-area}) near the horizon, where $h_a(z)\simeq 4\pi T_a(z_a-z)$. To leading order the contribution of the near-horizon part of the surface takes the form
\be
\frac{\mathcal N}{4G_Nz_a^{d-1}}
\int ds\,\omega(s)
\left[1+(d-1)\psi^2+
\frac{z_a}{2\pi T_a}\psi'^2\right].
\label{eq:static-planar-near-horizon}
\ee
The corresponding equation of motion is
\be
\psi''+\frac{\omega'}{\omega}\psi'
-\lambda_a^2\psi=0,\qquad
\lambda_a=\sqrt{\frac{2\pi(d-1)T_a}{z_a}}.
\label{eq:static-planar-tip-equation}
\ee
For the strip the regular solution is $\psi(s)=\psi(0)\cosh(\lambda_a s)$, while for the ball the regular solution behaves as $\psi(s)\propto\psi(0)e^{\lambda_a s}/(\lambda_a s)^{(d-2)/2}$ at large $\lambda_a s$. Matching these solutions to the remaining part of the extremal surface extending towards the boundary, we obtain
\be
1-\frac{p_a}{z_a}\propto
\begin{cases}
e^{-2\lambda_a R},&\text{strip},\\
(\lambda_a R)^{d-2}e^{-2\lambda_a R},&\text{ball}.
\end{cases}
\label{eq:static-planar-tip}
\ee
For both geometries at nonzero temperature the turning point approaches the horizon exponentially with the size of the subsystem, and the surface runs almost parallel to the horizon over the greater part of its spatial extent. At extremality the approach becomes algebraic, as given in (\ref{eq:extremal-contact}).

Let us divide the static surface into a part extending from its turning point to some fixed depth $z_m<z_a$ close to the horizon and the remaining part extending from $z_m$ to the cutoff. Denoting by $s_m$ the spatial coordinate corresponding to $z_m$, we rewrite (\ref{eq:static-planar-area}) as
\be
\begin{aligned}
S_a(\epsilon)=\frac{\mathcal N}{4G_N}\bigg[&
\int_0^{s_m}ds\,\frac{\omega(s)}{z^{d-1}}
\sqrt{1+\frac{z'^2}{h_a(z)}}\\
&+\int_\epsilon^{z_m}dz\,
\frac{\omega(s(z))}{z^{d-1}}
\sqrt{\frac{1}{h_a(z)}+
\left(\frac{ds}{dz}\right)^2}\bigg].
\end{aligned}
\label{eq:static-planar-split}
\ee
In the first integral we have $z\simeq z_a$ and $z'^2/h_a(z)\ll1$ over the greater part of the spatial extent of the surface, while at fixed $z_m$ the width $R-s_m$ of the remaining part stays microscopic as $R$ increases. Using the volume of the subsystem in (\ref{eq:planar-region-measures-2}), we obtain to leading order
\be
S_{a,\rm int}\simeq
\frac{\mathcal N}{4G_Nz_a^{d-1}}
\int_0^{s_m}ds\,\omega(s)
=s_aV_A+o(V_A).
\label{eq:static-planar-volume}
\ee
This contribution is determined by the area of the horizon lying beneath the subsystem and reproduces the thermodynamic entropy associated with its volume.

In the second integral in (\ref{eq:static-planar-split}) we have $s(z)\to R$, $ds/dz\to0$ and $h_a(z)\to1$ as $z\to0$, whereas $\mathcal N\omega(R)=L^{d-1}A_\Sigma$ for both the strip and the ball. Its leading singular contribution is therefore
\be
\frac{L^{d-1}A_\Sigma}{4G_N}
\int_\epsilon^{z_m}\frac{dz}{z^{d-1}}
=
\frac{L^{d-1}A_\Sigma}{4G_N(d-2)}
\left(\frac{1}{\epsilon^{d-2}}-
\frac{1}{z_m^{d-2}}\right).
\label{eq:static-planar-uv}
\ee
For the ball the expansion of the second integrand can also give curvature-dependent divergences, whereas its finite part and the deviations from the near-horizon approximation in the first integral give contributions subleading compared with the volume term. The dependence on the arbitrary separation depth $z_m$ cancels in the sum of the two integrals. For both geometries we then obtain the large-$R$ form of the equilibrium entanglement entropy
\be
S_a(\epsilon)=S_{\rm UV}(A,\epsilon)+s_aV_A
+S_a^{\rm sub}(A)+o(1),\qquad a=i,f,
\label{eq:planar-volume-entropy}
\ee
where $o(1)$ vanishes as $\epsilon\to0$ at fixed $R$. The finite contribution $S_a^{\rm sub}(A)$ is subleading compared with the volume term, with its leading large-$R$ behavior given by an area contribution whose coefficient is the same for the strip and the ball.

Since the boundary metric and the entangling surface remain unchanged throughout the quench, the divergent contribution $S_{\rm UV}(A,\epsilon)$ is the same for $S_i$, $S_f$ and $S_A(t)$. In what follows we consider the entropy differences $S_A(t)-S_i$ and $S_f-S_A(t)$, in which all UV divergences cancel, so that we can safely take the limit $\epsilon\to0$.

\subsection*{Early-time evolution.}

Let us consider small times $t\ll\min(R,z_i,z_f)$. In the near-boundary region the metric approaches that of pure AdS, and from (\ref{eq:bhbh-static-momentum}) the embedding in the final geometry satisfies
\be
\frac{dv}{dz}=-1+O(z^d)+O\left(\frac{\mathcal P_f z^{d-1}}{\omega(R)}\right).
\label{eq:early-v}
\ee
Integrating from the boundary where $v=t$ to the shell where $v=0$, we obtain $z_c\simeq t$, so that at small times only the near-boundary part of the extremal surface lies in the final geometry, while the greater part of the surface lies on a constant static-time slice of the initial black hole.

To study the evolution of the entanglement entropy we use the Hamilton-Jacobi equation (\ref{eq:exact-rate}) together with the value of $\mathcal P_f$ determined by the refraction conditions
\be
\frac{dS_A}{dt}=\frac{\mathcal N}{8G_N}
\frac{\omega(s_c)}{z_c^{d-1}}
[h_i(z_c)-h_f(z_c)]
\frac{v'_c}{\sqrt{\mathcal W_c}}.
\label{eq:early-shell-rate}
\ee
Since $z'_-+h_i(z_c)v'_c=0$ and $\mathcal W$ is continuous at the shell, the last factor can be evaluated in the initial geometry
\be
\frac{v'_c}{\sqrt{\mathcal W_c}}=
\frac{1}{h_i(z_c)\sqrt{h_i(z_c)^{-1}+(ds/dz)_-^2}},
\label{eq:early-shell-factor}
\ee
where $(ds/dz)_-$ denotes the derivative of the spatial profile on the initial side of the shell. Using (\ref{eq:rnrn-nec-bulk-2}), we obtain
\be
\frac{1}{C_A}\frac{dS_A}{dt}=
\frac{(m_f-m_i)z_c-(q_f^2-q_i^2)z_c^{d-1}}{2}
\frac{\omega(s_c)}{\omega(R)h_i(z_c)
\sqrt{h_i(z_c)^{-1}+(ds/dz)_-^2}},
\label{eq:early-rate-planar}
\ee
where $C_A=L^{d-1}A_\Sigma/(4G_N)$. In the limit $z_c\to0$ we have $s_c\to R$, $h_i(z_c)\to1$ and $(ds/dz)_-\to0$ for both the strip and the ball. Integrating (\ref{eq:early-rate-planar}) with the initial condition $S_A(0)=S_i$, we obtain the leading contributions associated with the changes in the mass and charge parameters
\be
\frac{S_A(t)-S_i}{C_A}=
\frac{m_f-m_i}{4}t^2
-\frac{q_f^2-q_i^2}{2d}t^d+\cdots.
\label{eq:early-bulk-result}
\ee
In terms of the boundary energy and charge densities (\ref{eq:rnrn-thermo-2}), these contributions take the form
\be
S_A(t)-S_i=
\frac{\pi A_\Sigma}{d-1}(\varepsilon_f-\varepsilon_i)t^2
-\frac{16\pi^2G_Ng^2A_\Sigma}
{d(d-1)(d-2)L^{d-1}}
(\rho_f^2-\rho_i^2)t^d+\cdots.
\label{eq:rnrn-early}
\ee

The two displayed terms in (\ref{eq:early-bulk-result}) are the leading explicit contributions of the mass and charge parameters in the locally planar limit. For a ball at fixed $R$, the near-boundary profile $s(z)\simeq\sqrt{R^2-z^2}$ gives an additional factor $(1-z_c^2/R^2)^{(d-1)/2}$ in (\ref{eq:early-rate-planar}) at the relevant orders, and hence a curvature correction $-(d-1)(m_f-m_i)t^4/(16R^2)$. In $d=4$ this is of the same order as the explicit charge contribution and in $d>4$ it precedes it. These corrections are suppressed in the large-$R$ limit and do not change the leading time dependence.

For isoenergetic discharging the energy density remains unchanged throughout the quench, and the leading growth of the entanglement entropy is determined entirely by the change in the charge density
\be
S_A(t)-S_i=
\frac{16\pi^2G_Ng^2A_\Sigma}
{d(d-1)(d-2)L^{d-1}}
(\rho_i^2-\rho_f^2)t^d.
\ee
This behavior differs from the quadratic growth characteristic of the vacuum--BH and BH--BH transitions \cite{Liu:2013iza,Ageev:2017wet}.

For energetic discharging and nonisentropic charging we recover the quadratic growth of the entanglement entropy, with the growth coefficient determined solely by the difference between the initial and final energy densities. This expression reproduces the result of \cite{Ageev:2017wet} obtained for transitions between BTZ black holes.

\subsection{Membrane description of entanglement growth}
\label{subsec:rnrn-linear}

For intermediate regime of the entanglement entropy evolution, in which local equilibration has already taken place $R,t\gg\ell_{\rm loc}$, the bulk extremal surface problem admits an effective description in terms of a membrane in the boundary spacetime \cite{Mezei:2018,Jonay:2018,MezeiVirrueta:2020}. We would like to develop this description for transitions from a nontrivial initial thermal state and study how the thermodynamic properties of this state affect the entanglement entropy evolution.

\begin{figure}[t]
\centering
\includegraphics[width=0.95\textwidth]{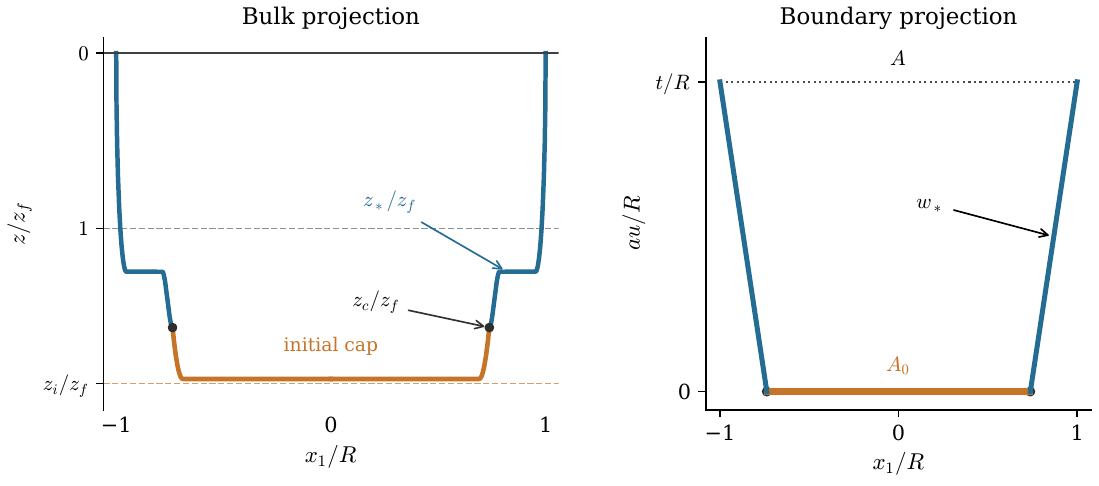}
\caption{Spatial and radial projection of a strip extremal surface (left) and its boundary membrane (right). The initial cap (orange) runs close to the initial horizon $z_i$, while the extended part of the final segment (blue) lies at the critical depth $z_*=z_f\zeta(w_*)$ behind the final horizon. The shell intersections (dots) determine the initial footprint $A_0$. The short radial matching regions are schematic.}
\label{fig:membrane-footprint}
\end{figure}

The shell-crossing surface consists of two parts joined at $v=0$, $s=s_c$ and $z=z_c$, so that
\be
S_A(t)=S_{\rm cap}+S_{\rm seg},
\label{eq:membrane-split}
\ee
where $S_{\rm cap}$ and $S_{\rm seg}$ are the contributions from the initial and final geometries, respectively. Using $\mathcal P_i=0$ in (\ref{eq:bhbh-common-functional}), we write the contribution from the initial geometry as
\be
S_{\rm cap}=\frac{\mathcal N}{4G_N}\int_0^{s_c}ds\,
\frac{\omega(s)}{z^{d-1}}\sqrt{1+\frac{z'^2}{h_i(z)}}.
\label{eq:membrane-initial-cap}
\ee
For a macroscopic $s_c$, the consideration leading to (\ref{eq:static-planar-volume}) applies with $R$ replaced by $s_c$, giving to leading order
\be
S_{\rm cap}\simeq s_i V_{A_0},
\label{eq:membrane-initial-volume}
\ee
where $A_0$ is the initial footprint enclosed by the projection of the shell intersection onto the boundary spatial slice, as illustrated in Fig.~\ref{fig:membrane-footprint}. For a vacuum--RN transition the initial part of the extremal surface extends into pure AdS and has no extensive entropy contribution, corresponding to $s_i=0$ in (\ref{eq:membrane-initial-volume}).

To treat the strip and the ball simultaneously, we introduce the area $A(s)$ and the volume $V(s)$ of a spatial region of half-width or radius $s$,
\be
A(s)=N_\Sigma s^D,\qquad
V(s)=\frac{N_\Sigma s^{D+1}}{D+1},
\ee
where
\be
D=\begin{cases}
0,&\text{strip},\\
d-2,&\text{ball},
\end{cases}
\qquad
N_\Sigma=\begin{cases}
A_\Sigma,&\text{strip},\\
\Omega_{d-2},&\text{ball}.
\end{cases}
\ee
Then the volume of the initial footprint is $V_{A_0}=V(s_c)$, while $V_A=V(R)$ and $A_\Sigma=A(R)$.

For the part of the extremal surface lying in the final geometry it is convenient to use the ingoing time $v$ as the parameter. This parametrization also applies to the reflected surfaces discussed after (\ref{eq:bhbh-reflection-condition}), since at any zero of $v'$ away from the center (\ref{eq:bhbh-euler-lagrange}) gives $v''=(d-1)/z>0$. Together with positivity of $v'$ near the center and continuity across the shell, this implies that $v$ increases monotonically along the surface, and the radial reflection corresponds to a regular point with $dz/dv=0$. Thus for both types of surfaces the contribution from the final geometry can be written as
\be
S_{\rm seg}=\frac{\mathcal N}{4G_N}\int_0^{v(R)}dv\,
\frac{\omega(s(v))}{z^{d-1}}
\sqrt{\left(\frac{ds}{dv}\right)^2-h_f(z)-2\frac{dz}{dv}}.
\label{eq:membrane-segment-exact}
\ee

Introducing $\zeta=z/z_f$ and $\tau=v$, we rescale the spatial and temporal coordinates according to
\be
s=R\bar s,\qquad \tau=R\bar\tau,\qquad t=R\bar t,
\ee
so that the slope $w=ds/d\tau=d\bar s/d\bar\tau$ remains invariant under this rescaling. Using the geometrical factors introduced above and taking the cutoff to zero in the upper integration limit, we rewrite (\ref{eq:membrane-segment-exact}) as
\be
S_{\rm seg}=s_f N_\Sigma R^{D+1}
\int_0^{\bar t}d\bar\tau\,
\frac{\bar s^D}{\zeta^{d-1}}
\sqrt{w^2-a(\zeta)-\frac{2z_f}{R}\frac{d\zeta}{d\bar\tau}},
\label{eq:membrane-segment}
\ee
where $a(\zeta)=h_f(z_f\zeta)=1-(1+\alpha_f)\zeta^d+\alpha_f\zeta^{2d-2}$ and the common ultraviolet divergent contribution is understood to be subtracted. Taking the limit $R/z_f\to\infty$ with $\bar t$ fixed, we can neglect the term containing the radial derivative wherever the rescaled profile $\zeta(\bar\tau)$ varies smoothly. The radial matching regions, including those associated with the reflected part of the extremal surface, give subleading contributions provided their extent remains microscopic or submacroscopic in this limit.

Returning to the original boundary coordinates, we obtain the leading contribution
\be
S_{\rm seg}\simeq s_f N_\Sigma\int_0^t d\tau\,
\frac{s(\tau)^D}{\zeta^{d-1}}
\sqrt{w^2-a(\zeta)}.
\label{eq:membrane-segment-leading}
\ee
Variation of (\ref{eq:membrane-segment-leading}) with respect to $\zeta$ at fixed $s$ and $w$ gives algebraic equation for $\zeta$
\be
0=\partial_\zeta
\left[\frac{\sqrt{w^2-a(\zeta)}}{\zeta^{d-1}}\right].
\label{eq:membrane-radial-variation}
\ee
For the RN geometry this condition takes the form
\be
w^2=a(\zeta)-\frac{\zeta a'(\zeta)}{2(d-1)}
=1-\frac{(d-2)(1+\alpha_f)}{2(d-1)}\zeta^d.
\label{eq:membrane-radial}
\ee
The solution of (\ref{eq:membrane-radial}) describes the extended part of the surface in the final geometry associated with the critical extremal surfaces studied in \cite{Liu:2013iza}, which we will refer to as the critical tube. For a strip its radial position $z_*=z_f\zeta(w_*)$ is constant to leading order, whereas for a ball its depth varies along the surface on the scale of the subsystem. The critical tube lies behind the final horizon, as shown in Fig.~\ref{fig:membrane-footprint}. The effective membrane is obtained by projecting the tube onto the boundary spacetime.

Substituting $\zeta(w)$ determined by (\ref{eq:membrane-radial}) into (\ref{eq:membrane-segment-leading}), we introduce the membrane tension
\be
\mathcal E(w)=
\frac{\sqrt{w^2-a(\zeta(w))}}{\zeta(w)^{d-1}}
=\sqrt{A_d(\alpha_f)(1-w^2)^{-(d-2)/d}-\alpha_f},
\label{eq:tension}
\ee
where
\be
A_d(\alpha_f)=\frac{d(1+\alpha_f)}{2(d-1)}
\left[\frac{(d-2)(1+\alpha_f)}{2(d-1)}\right]^{(d-2)/d}.
\ee

In the large-$R$ limit the final segment of the extremal surface is represented by a codimension-one membrane $\mathcal M$ in the boundary spacetime $(\tau,\vec x)$, whose spatial sections $\Sigma_\tau$ move with normal velocity $w$, with the function $\mathcal E(w)$ determining the contribution of the corresponding membrane element to the entropy. Combining (\ref{eq:membrane-initial-volume}) and (\ref{eq:membrane-segment-leading}), we obtain the effective variational problem
\be
S(t)=\min_{\mathcal M}\left[
s_i V_{A_0}+s_f\int_0^t d\tau
\int_{\Sigma_\tau}dA\,\mathcal E(w)
\right].
\label{eq:membrane}
\ee
The upper edge $\partial A$ of the membrane is fixed at $\tau=t$, while its lower edge $\partial A_0$ at $\tau=0$ is varied together with the membrane profile.

For the strip and the ball the membrane is described by the single function $s(\tau)$ satisfying $s(0)=s_c$ and $s(t)=R$. Introducing the ratio of the initial and final thermodynamic entropy densities $\xi=s_i/s_f=(z_f/z_i)^{d-1}$, the functional (\ref{eq:membrane}) takes the form
\be
S[s]=s_fN_\Sigma\left[
\frac{\xi s(0)^{D+1}}{D+1}
+\int_0^t d\tau\,s^D\mathcal E(w)
\right].
\label{eq:membrane-common-action}
\ee
Varying $s(\tau)$ with $\delta s(t)=0$ and arbitrary $\delta s(0)$, we obtain
\be
\begin{aligned}
\frac{\delta S}{s_f N_\Sigma}={}&
s_c^D[\xi-\mathcal E'(w(0))]\delta s(0)\\
&+\int_0^t d\tau\left[
Ds^{D-1}\mathcal E(w)
-\frac{d}{d\tau}(s^D\mathcal E'(w))
\right]\delta s.
\end{aligned}
\label{eq:membrane-common-variation}
\ee
For a nonzero initial footprint the vanishing of the boundary term determines the initial slope $w_*=w(0)$ through
\be
\mathcal E'(w_*)=\xi,
\label{eq:membrane-initial-slope}
\ee
while the variation of the membrane profile gives the equation of motion
\be
\frac{d}{d\tau}\big(s^D\mathcal E'(w)\big)
=Ds^{D-1}\mathcal E(w).
\label{eq:ball-mem-el}
\ee
Notice that according to (\ref{eq:membrane-initial-slope}) the initial slope is determined entirely by the thermodynamic parameters of the quench, whereas the size of the initial footprint $s_c$ depends on both $R$ and $t$.

Since the integrand in (\ref{eq:membrane-common-action}) has no explicit dependence on $\tau$, the corresponding Hamiltonian
\be
\mathcal H=s_fN_\Sigma s^D
[w\mathcal E'(w)-\mathcal E(w)]
\ee
is conserved along the membrane. Evaluating it at $\tau=0$ and using (\ref{eq:membrane-initial-slope}), we obtain $\mathcal H=-s_fN_\Sigma s_c^D v_E$, where we have introduced the entanglement velocity
\be
v_E=\mathcal E(w_*)-\xi w_*.
\label{eq:ve-slope}
\ee
In contrast to the vacuum--RN transition, for which $w_*=0$ and $v_E=\mathcal E(0)$, as in \cite{Mezei:2018}, the entanglement velocity now depends on the thermodynamic properties of both the initial and final states through $\xi$ and $\mathcal E(w)$, respectively. The conservation of the Hamiltonian gives the relation
\be
s^D[\mathcal E(w)-w\mathcal E'(w)]
=s_c^D v_E.
\label{eq:membrane-ball-hamiltonian}
\ee

\begin{figure}[t]
\centering
\includegraphics[width=0.94\textwidth]{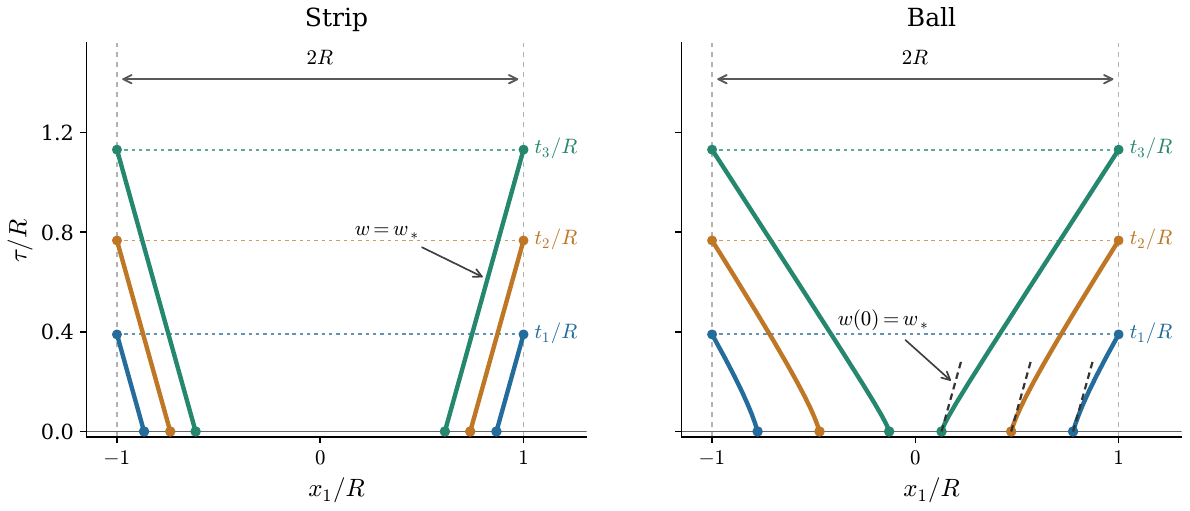}
\caption{Families of membranes for the strip (left) and the ball (right) in a section through their spatial centers, for $d=4$, $\xi=0.15$ and $\alpha_f=0.1$. The upper edges at three observation times enclose regions of the same size $2R$ along a diameter, while the initial footprints decrease in size. The dashed tangents on the right illustrate that every membrane has the same initial slope $w_*\simeq0.342$, equal also to the constant slope of the strip membrane. The lateral profiles of the ball bend away from these tangents as the slope increases.}
\label{fig:ball-membrane-footprint}
\end{figure}

The distinction between membrane description of the strip and the ball entanglement entropy dynamics follows from the geometrical factor $D$ in (\ref{eq:ball-mem-el}), which can also be written as
\be
\frac{dw}{d\tau}
=\frac{D}{s}
\frac{\mathcal E(w)-w\mathcal E'(w)}
{\mathcal E''(w)}.
\label{eq:membrane-slope-evolution}
\ee
For the strip $D=0$ and hence $w(\tau)=w_*$ throughout the membrane, independently of the observation time. For the ball the slope increases from $w_*$ at $\tau=0$ to its value $w_R=w(t)$ at the entangling surface. In Fig.~\ref{fig:ball-membrane-footprint} we show families of membranes for the same quench and the same subsystem size at different observation times. In both geometries the membranes have the same initial slope $w_*$ fixed by (\ref{eq:membrane-initial-slope}), while the initial footprint changes with the observation time.

\begin{figure}[t]
\centering
\includegraphics[width=0.94\textwidth,height=0.62\textheight,keepaspectratio]{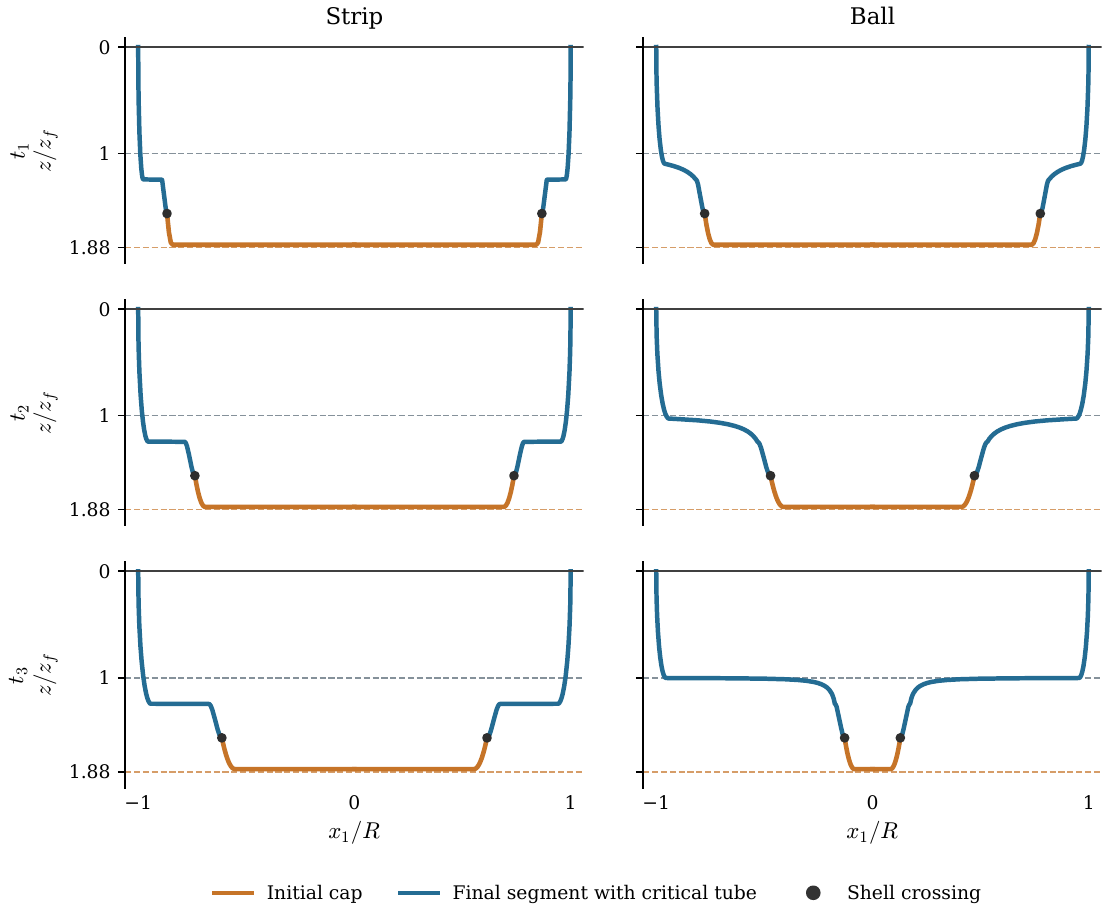}
\caption{Bulk projections for the strip and the ball at the three observation times of Fig.~\ref{fig:ball-membrane-footprint}. The extended final segments follow the critical radial depths determined by the membrane slopes, while the initial caps and the short matching regions are schematic. All surfaces have the same boundary anchoring size.}
\label{fig:tube-families}
\end{figure}

In the bulk, the increase of the observation time is accompanied by a decrease in the extent of the initial cap and an increase in the extent of the critical tube. For the strip the tube grows at fixed radial depth, whereas for the ball the increase of $w$ towards the boundary corresponds to a decrease of the critical depth according to (\ref{eq:membrane-radial}). The radial profiles corresponding to the membrane family in Fig.~\ref{fig:ball-membrane-footprint} are illustrated in Fig.~\ref{fig:tube-families}.

The membrane theory allows us to obtain the entanglement entropy for general macroscopic times $t\gg\ell_{\rm loc}$. Given the thermodynamic parameters of the quench, we first determine $w_*$ and $v_E$ from (\ref{eq:membrane-initial-slope}) and (\ref{eq:ve-slope}). For a prescribed initial footprint $s_c$ we then use (\ref{eq:membrane-ball-hamiltonian}) to determine the slope as a function of $y=s/s_c$,
\be
\mathcal E(w(y))-w(y)\mathcal E'(w(y))=v_E y^{-D},
\qquad w(1)=w_*.
\label{eq:ball-sat-characteristic}
\ee
The membrane reaches the fixed size $R$ at the observation time determined by
\be
t(s_c)=\int_{s_c}^R\frac{ds}{w(s/s_c)}
=s_c\int_1^{R/s_c}\frac{dy}{w(y)}.
\label{eq:ball-mem}
\ee
For given $R$ and $t$ we determine $s_c$ from (\ref{eq:ball-mem}) and obtain $w_R=w(R/s_c)$ from (\ref{eq:ball-sat-characteristic}). The time integral is applicable to the membranes with a changing spatial section. For the strip with $w_*=0$ the profile is instead given directly by $s(\tau)=R$.

To calculate the on-shell entropy, we combine (\ref{eq:ball-mem-el}) and (\ref{eq:membrane-ball-hamiltonian}), obtaining
\be
\frac{d}{d\tau}[s^{D+1}\mathcal E'(w)]
=(D+1)s^D\mathcal E(w)-s_c^D v_E.
\ee
Integrating between $\tau=0$ and $\tau=t$, the contribution from the lower endpoint cancels the initial entropy term in (\ref{eq:membrane-common-action}) by (\ref{eq:membrane-initial-slope}), so that using $S_i\simeq s_iV_A$ we obtain
\be
\frac{S_A(t)-S_i}{s_f V_A}
\simeq\mathcal E'(w_R)-\xi
+\frac{t}{R}[\mathcal E(w_R)-w_R\mathcal E'(w_R)].
\label{eq:ball-mem-2}
\ee
Equations (\ref{eq:ball-sat-characteristic})--(\ref{eq:ball-mem-2}) give the parametric dependence of the entropy on the observation time at fixed $R$.

In analogy with the Hamilton--Jacobi equation (\ref{eq:exact-rate}) for the bulk extremal surface, we can obtain the entropy growth rate by varying the upper time endpoint of the on-shell membrane functional at fixed $s(t)=R$
\be
\frac{\partial S_A}{\partial t}\simeq
-\mathcal H=s_f A(s_c)v_E
=s_f A_\Sigma v_E\left(\frac{s_c(t)}{R}\right)^D.
\label{eq:membrane-hj-rate}
\ee

In the strip case the area of the boundary of the initial footprint is independent of its width, and hence integrating (\ref{eq:membrane-hj-rate}) we obtain
\be
S_A(t)-S_i\simeq s_f A_\Sigma v_E t.
\label{eq:strip-mem}
\ee
For the ball the area of the boundary of the initial footprint decreases with time, leading to a nonlinear evolution of the entanglement entropy.

To study the growth regime analytically for both geometries, we now consider $\ell_{\rm loc}\ll t\ll R$. In this regime $s\simeq R$ throughout the membrane and (\ref{eq:membrane-slope-evolution}) implies $dw/d\tau=O(1/R)$, with the derivative vanishing identically for the strip. Taking the initial condition $w(0)=w_*$ into account, we have $w(\tau)=w_*+O(t/R)$, and integrating at fixed $s(t)=R$ gives
\be
s(\tau)=R-w_*(t-\tau)+O(t^2/R).
\ee
In particular $s_c=R-w_*t+O(t^2/R)$, and substituting this expression into (\ref{eq:membrane-hj-rate}) we find
\be
\frac{\partial S_A}{\partial t}\simeq
s_f A_\Sigma v_E
\left[1-\frac{Dw_*}{R}t+O(t^2/R^2)\right].
\ee
Integrating in time, with the leading initial entropy contribution given by $s_iV_A$, we obtain
\be
S_A(t)-S_i\simeq s_f A_\Sigma v_E
\left[t-\frac{\mathcal K w_*}{2}t^2
+O(t^3/R^2)\right],
\label{eq:ball-macro}
\ee
where $\mathcal K=D/R$ is the trace of the spatial extrinsic curvature of the entangling surface.

One can obtain the same result directly from (\ref{eq:membrane-common-action}) by evaluating it on the straight profile $s(\tau)=R-w_*(t-\tau)$. The contribution linear in the $O(t^2/R)$ correction to this profile cancels to quadratic order by (\ref{eq:membrane-initial-slope}), since the initial variation $\xi R^D\delta s(0)$ and the membrane variation $R^D\mathcal E'(w_*)\int_0^t d\tau\,\delta w$ are equal in magnitude and opposite in sign for fixed $s(t)$. We are left with
\be
\frac{S_A(t)-S_i}{s_fN_\Sigma}\simeq
\frac{\xi[(R-w_*t)^{D+1}-R^{D+1}]}{D+1}
+\mathcal E(w_*)\int_0^t d\tau\,
[R-w_*(t-\tau)]^D.
\ee
Expanding the two contributions in $t/R$ and using (\ref{eq:ve-slope}), we recover (\ref{eq:ball-macro}) in the form
\be
\frac{S_A(t)-S_i}{s_f A_\Sigma}
\simeq v_E\left(t-\frac{Dw_*}{2R}t^2\right)
+O(t^3/R^2).
\label{eq:membrane-direct-growth}
\ee
For the two geometries we therefore have
\be
\frac{S_A(t)-S_i}{s_f A_\Sigma v_E}\simeq
\begin{cases}
t,&\text{strip},\\[4pt]
t-\dfrac{(d-2)w_*}{2R}t^2+O(t^3/R^2),
&\text{ball}.
\end{cases}
\label{eq:membrane-geometry-growth}
\ee
The strip result holds throughout its dynamical membrane branch for $t\gg\ell_{\rm loc}$, while the explicit expansion for the ball requires $t/R\ll1$. The quadratic correction for the ball is a consequence of the decreasing area of its initial footprint and depends on both the curvature of the entangling surface and the initial membrane slope. In the vacuum--RN transition $w_*=0$, so that this correction is absent.

The above consideration applies to all three classes of quenches with increasing thermodynamic entropy density, including transitions from an initially extremal state, for which the leading entropy increase is extensive.

\subsection*{Entanglement velocity and butterfly velocity}

Let us now examine the dependence of the entanglement velocity on the initial and final thermodynamic states. Using (\ref{eq:membrane-initial-slope}) and (\ref{eq:membrane-radial}), we can express the velocity (\ref{eq:ve-slope}) in terms of the critical radial position $\zeta_*=\zeta(w_*)$ as
\be
v_E=\sqrt{-a(\zeta_*)\left(\zeta_*^{-2d+2}-\xi^2\right)}.
\label{eq:critical-maximum}
\ee
which coincides with the growth coefficient obtained for thermal initial states in \cite{Couch:2020}, where $\zeta_*$ satisfies the algebraic equation
\be
 \zeta_* a'(\zeta_*)\big(1-\xi^2\zeta_*^{2d-2}\big)
 =2(d-1)a(\zeta_*).
 \label{eq:critical-maximum-2}
\ee
For $0\leq\xi<1$ we select the interior solution corresponding to the initial slope (\ref{eq:membrane-initial-slope}) with $a(\zeta_*)<0$ and $\zeta_*^{-(d-1)}>\xi$. In particular the latter condition implies $z_f\zeta_*<z_i$ for a thermal initial state, and for the ball the macroscopic radial depth subsequently decreases according to (\ref{eq:membrane-radial}) and (\ref{eq:membrane-slope-evolution}). Hence for nonisentropic charging the imposed condition (\ref{eq:c1-full-depth}) guarantees that the macroscopic radial saddle lies at depths smaller than $z_{\rm NEC}$.

The velocity $v_E$ depends on the final state through $a(\zeta)$ and on the initial state through $\xi$, and at fixed final geometry its derivative with respect to $\xi$ follows directly from (\ref{eq:ve-slope}) and (\ref{eq:membrane-initial-slope}),
\be
\label{eq:dv_e/dxi}
 \frac{dv_E}{d\xi}=-w_*.
\ee
From this relation we see that the entanglement velocity decreases with increasing initial entropy fraction. For isoenergetic discharging, energetic discharging and nonisentropic charging the same $\alpha_f$ and $\xi$ give the same leading membrane dynamics at fixed $s_f$, although the early-time growth differs between the classes. Setting $\alpha_f=0$ and $\xi=0$, we recover the vacuum--BH entanglement velocity
\be
 v_E=\sqrt{\frac{d}{2(d-1)}}
 \left(\frac{d-2}{2(d-1)}\right)^{(d-2)/(2d)}.
\ee

The final geometry also determines the spreading of localized perturbations in the equilibrated state, which in the gravitational shock-wave description \cite{Shenker:2014,RobertsSwingle:2016} is characterized by the butterfly velocity
\be
v_B=\sqrt{-\frac{z_f h_f'(z_f)}{2(d-1)}}
=\sqrt{\frac{d-(d-2)\alpha_f}{2(d-1)}}.
\label{eq:membrane-vb}
\ee
The relation between the chaotic spreading of operators and the evolution of entanglement entropy has been studied in different contexts in \cite{MezeiStanford:2017,Mezei:2017,Jonay:2018,Mezei:2018}. Within the membrane description this relation manifests itself in the properties of the tension at the slope $w=v_B$. Since $a(1)=0$, (\ref{eq:membrane-radial}) gives $w^2=v_B^2$ at the final outer horizon, and from (\ref{eq:tension}) we obtain
\be
\mathcal E(v_B)=v_B,
\label{eq:tangency}
\ee
\be
\mathcal E'(v_B)=1.
\label{eq:tangency-2}
\ee
These relations hold independently of the initial state and determine the behavior of the entanglement velocity in the vicinity of $\xi=1$. Since $w_*\to v_B$ and $v_E\to0$ as $\xi\to1^-$, integration of (\ref{eq:dv_e/dxi}) gives
\be
v_E(\xi)=\int_\xi^1du\,w_*(u),
\label{eq:weak-velocity}
\ee
where $w_*(u)$ denotes the solution of $\mathcal E'(w_*)=u$. The ratio $v_E/(1-\xi)$ can therefore be interpreted as the average of the membrane slope over the corresponding interval of initial entropy densities. Since $w_*(u)\leq v_B$, this also gives the bound $v_E\leq(1-\xi)v_B$.

For small entropy contrasts at fixed nonzero final temperature we expand (\ref{eq:membrane-initial-slope}) about $w=v_B$, obtaining
\be
w_*=v_B-\frac{1-\xi}{\mathcal E''(v_B)}+O((1-\xi)^2).
\label{eq:weak-initial-slope}
\ee
Integrating (\ref{eq:weak-velocity}) gives
\be
v_E=(1-\xi)v_B-\frac{(1-\xi)^2}{2\mathcal E''(v_B)}+O((1-\xi)^3).
\label{eq:weak-velocity-2}
\ee
For the RN geometry, differentiating (\ref{eq:tension}) or using the radial equation (\ref{eq:membrane-radial}), we obtain
\be
\mathcal E''(v_B)=\frac{4(d-1)v_B}{d(1-v_B^2)}.
\label{eq:membrane-horizon-curvature}
\ee
At leading order in the entropy contrast, substituting
(\ref{eq:weak-velocity-2}) and (\ref{eq:weak-initial-slope})
into (\ref{eq:ball-macro}), we obtain
\be
S_A(t)-S_i\simeq (s_f-s_i)A_\Sigma v_B
\left[t-\frac{\mathcal K v_B}{2}t^2
+O(t^3/R^2)\right].
\label{eq:weak-entropy-growth}
\ee
The coefficient of linear growth is therefore determined by the difference between the initial and final thermodynamic entropy densities and the butterfly velocity, in agreement with the relation between the initial entanglement fraction and the velocity of information spreading found in \cite{Couch:2020}. The next order in (\ref{eq:weak-velocity-2}) characterizes the departure from butterfly-controlled entanglement growth at finite entropy contrast.

In the uncharged two-dimensional case the linear growth coefficient obtained for BTZ--BTZ transitions in \cite{Ageev:2017wet} gives $v_E=1-\xi$, since $s_i/s_f=T_i/T_f$ and $v_B=1$ in BTZ. In this case the leading linear dependence on $1-\xi$ in (\ref{eq:weak-velocity-2}) is exact.

\subsection{Saturation and the memory loss regime}
\label{subsec:planar-saturation}

\begin{figure}[t]
\centering
\includegraphics[width=0.94\textwidth]{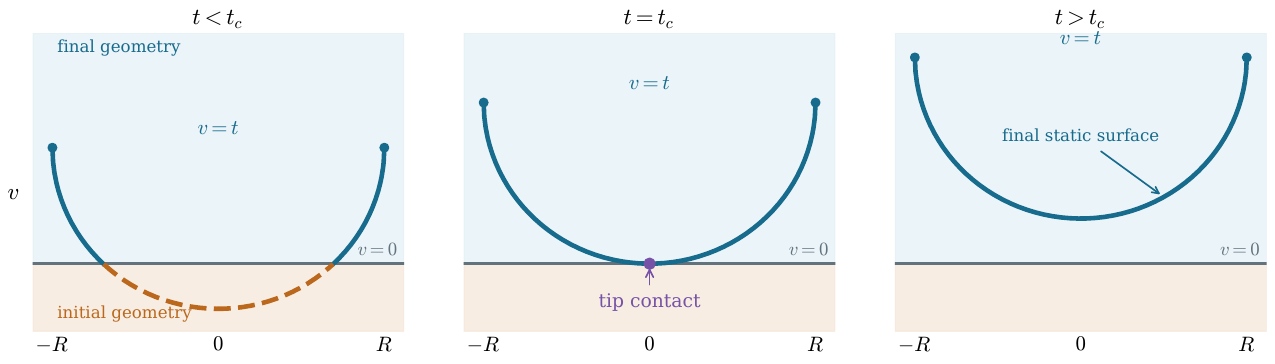}
\caption{Appearance of the final static extremal surface at $t=t_c$, when its tip touches the shell $v=0$.}
\label{fig:static-contact}
\end{figure}

The membrane description also allows us to study the late-time evolution of the entanglement entropy and the nature of its saturation. To relate the membrane predictions to the bulk description, let us first determine the time $t_c$ at which the static extremal surface associated with $S_f$ becomes available in the Vaidya geometry. Since its ingoing time is $v(s)=t-\int_0^{z(s)}dz/h_f(z)$, it touches the shell at its deepest point $p_f$ at
\be
t_c=\int_0^{p_f}\frac{dz}{h_f(z)}.
\label{eq:planar-contact}
\ee
For $t\geq t_c$ the final static surface lies entirely in the final geometry, as illustrated in Fig.~\ref{fig:static-contact}. For a nonextremal final black hole, using the near-horizon expansion of $h_f$ and the large-$R$ dependence of $p_f$ in (\ref{eq:static-planar-tip}), we obtain
\be
t_c=-\frac{\log(1-p_f/z_f)}{4\pi T_f}+O(1)
=\frac{R}{v_B}+o(R).
\label{eq:planar-contact-large}
\ee
For nonzero final temperature we denote the leading value of $t_c$ by $t_B=R/v_B$, while the actual saturation time $t_{\rm sat}$ is determined by comparing the areas of the dynamical and stationary extremal surfaces.

Depending on the evolution of the dynamical extremal surface and its relation to the final stationary surface, we distinguish two types of saturation \cite{Liu:2013iza}, referring to the continuity of the first time derivative of the entropy. Within the entanglement membrane description these two types are realized by the following mechanisms.

\paragraph{Continuous saturation.} As the entanglement entropy approaches its equilibrium value, the initial footprint of the membrane shrinks continuously to zero and the dynamical extremal surface approaches the final static surface. In this case the saturation time coincides with the time at which the final static surface becomes available, and in the large-$R$ limit we have
\be
t_{\rm sat}\simeq t_c\simeq t_B,\qquad
\lim_{t\to t_{\rm sat}^{-}}\frac{s_c(t)}{R}=0.
\ee
For the ball the disappearance of the initial footprint implies, according to (\ref{eq:membrane-hj-rate}), that the entropy growth rate continuously approaches zero at saturation.

\paragraph{Discontinuous saturation.} The dynamical extremal surface can remain dominant even after the final static surface becomes available, so that within the interval $t_c<t<t_{\rm sat}$ the two surfaces coexist, with the dynamical one having a smaller area. At $t=t_{\rm sat}$ their areas become equal and the dominant surface changes discontinuously, while the initial footprint of the dynamical membrane remains finite
\be
t_{\rm sat}>t_B,\qquad
\lim_{t\to t_{\rm sat}^{-}}\frac{s_c(t)}{R}>0.
\ee
The entanglement entropy itself remains continuous at saturation, whereas its time derivative changes discontinuously from a finite positive value determined by (\ref{eq:membrane-hj-rate}) to zero.

Let us now determine which of these saturation mechanisms is realized for the strip and the ball.

\paragraph{Strip.} Comparing (\ref{eq:strip-mem}) with $S_f-S_i\simeq(s_f-s_i)V_A$ gives
\be
t_{\rm sat}=\frac{(1-\xi)R}{v_E}.
\label{eq:strip-sat}
\ee
By (\ref{eq:weak-velocity}) and the convexity of $\mathcal E(w)$ we have $w_*<v_E/(1-\xi)<v_B$, so that
\be
t_B<t_{\rm sat}<R/w_*.
\ee
The stationary surface therefore becomes dominant while the footprint $s_c=R-w_*t$ of the dynamical membrane is still nonzero, and the growth rate (\ref{eq:membrane-hj-rate}) jumps to zero at saturation. Discontinuous saturation of the entanglement entropy of the strip is common to all transitions with increasing thermodynamic entropy density. For a small entropy contrast, substituting (\ref{eq:weak-velocity-2}) and (\ref{eq:membrane-horizon-curvature}) into (\ref{eq:strip-sat}), we obtain
\be
\frac{t_{\rm sat}}{t_B}
=1+\frac{d(1-v_B^2)}{8(d-1)v_B^2}(1-\xi)+O((1-\xi)^2).
\label{eq:strip-sat-weak}
\ee

\paragraph{Ball.} Using the parametric solution (\ref{eq:ball-sat-characteristic})--(\ref{eq:ball-mem-2}), we write the difference between the equilibrium entropy and the entropy of the dynamical branch as
\be
\frac{S_f-S_A(t)}{s_f V_A}\simeq
1-\mathcal E'(w_R)
-\frac{t}{R}[\mathcal E(w_R)-w_R\mathcal E'(w_R)].
\label{eq:ball-sat-gap}
\ee
The limit $s_c/R\to0$ implies $w_R\to v_B$ and $t\to t_B$, with a vanishing growth rate. To determine whether the solution reaches this limit from earlier times, for $D=d-2>1$ we introduce
\be
C_{\rm ball}=-\frac{1}{v_B}
+\int_1^\infty dy\left(\frac1{w(y)}-\frac1{v_B}\right),
\label{eq:ball-criterion-2}
\ee
where $w(y)$ follows from (\ref{eq:ball-sat-characteristic}). Expanding near $w=v_B$ using (\ref{eq:tangency})--(\ref{eq:tangency-2}), we obtain
\be
\frac1{w(y)}-\frac1{v_B}
=\frac{v_E}{v_B^3\mathcal E''(v_B)}y^{-D}
+O(y^{-2D}).
\label{eq:ball-sat-tail}
\ee
Substitution in (\ref{eq:ball-mem}) gives
\be
t_B-t(s_c)=-C_{\rm ball}s_c
+\Lambda\frac{s_c^D}{R^{D-1}}+\cdots,
\qquad
\Lambda=\frac{v_E}{(D-1)v_B^3\mathcal E''(v_B)}>0.
\label{eq:ball-sat-time-expansion}
\ee
Since $w(y)$ increases, differentiation of (\ref{eq:ball-mem}) gives
\be
\frac{d^2t}{ds_c^2}
=\frac{R^2}{s_c^3}
\left.\frac{d}{dy}\frac1{w(y)}\right|_{y=R/s_c}<0.
\ee
For $C_{\rm ball}\leq0$ the footprint shrinks monotonically to zero and the entropy saturates continuously at $t_B$, with the critical case $C_{\rm ball}=0$ governed by the second term in (\ref{eq:ball-sat-time-expansion}).

For $C_{\rm ball}>0$ the function $t(s_c)$ develops a maximum at finite $s_c$, and several dynamical membranes can correspond to the same observation time. At $t=t_B$ the entropy of the branch with the larger footprint is still below $S_f$, as follows by integrating (\ref{eq:membrane-hj-rate}) by parts from the solution with $s_c=0$. At the maximum of the function $t(s_c)$ the entropy exceeds $S_f$, so that the transition to the stationary surface takes place at $t_{\rm sat}>t_B$ while the initial footprint remains finite, which corresponds to discontinuous saturation.

For a small entropy contrast at fixed nonzero final temperature the expansion (\ref{eq:ball-sat-tail}) is uniform, giving
\be
C_{\rm ball}=-\frac1{v_B}
+\frac{v_E}{(d-3)v_B^3\mathcal E''(v_B)}
+O(v_E^2).
\label{eq:ball-sat-weak}
\ee
It follows that for sufficiently small quenches in $d>3$ the entanglement entropy of the ball saturates continuously.

\begin{figure}[t]
\centering
\includegraphics[width=0.94\textwidth]{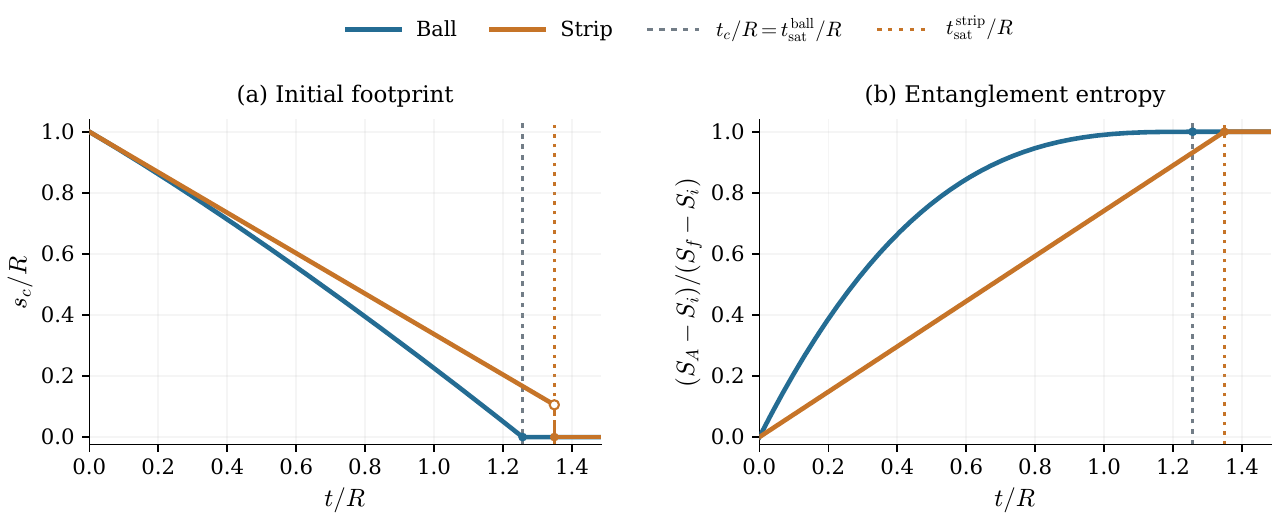}
\caption{Evolution of the initial footprint (a) and the entanglement entropy (b) obtained from the membrane equations for the strip and the ball with $d=4$, $\xi=0.5$ and $\alpha_f=0.1$. The ball exhibits continuous saturation at $t_{\rm sat}=t_c$ in the macroscopic limit, while for the strip saturation occurs at $t_{\rm sat}>t_c$ and is accompanied by a discontinuous change in the initial footprint and the entropy growth rate.}
\label{fig:saturation-mechanisms}
\end{figure}

For arbitrary nonzero entropy contrast, the sign of (\ref{eq:ball-criterion-2}) can be established analytically. In Appendix~\ref{app:ball-sign} we derive a pointwise inequality for the critical surfaces which gives $C_{\rm ball}<0$ for integer $d\geq4$ throughout the admissible domain of quenches with increasing thermodynamic entropy density, including the condition (\ref{eq:c1-full-depth}) for nonisentropic charging. As we show in the same Appendix, this result can be extended to extremal surfaces of other dimensions using the first-order area functional (\ref{eq:probe-first-order}). The entropy of the ball therefore saturates continuously in the leading membrane approximation. The different saturation mechanisms characteristic of the strip and the ball in $d>3$ are illustrated in Fig.~\ref{fig:saturation-mechanisms}.

In $d=3$ one has $D=1$ and the integral in (\ref{eq:ball-criterion-2}) diverges logarithmically. Separating the asymptotic term (\ref{eq:ball-sat-tail}) in the integral (\ref{eq:ball-mem}), we obtain
\be
t(s_c)-t_B=s_c\left[\gamma\log\frac{R}{s_c}+C_0\right]+O(s_c^2/R),
\label{eq:ee-ball-log}
\ee
where
\be
\gamma=\frac{v_E}{v_B^3\mathcal E''(v_B)},\qquad
C_0=-\frac1{v_B}+\int_1^\infty dy\left[\frac1{w(y)}-\frac1{v_B}-\frac{\gamma}{y}\right].
\label{eq:ee-ball-log-coeff}
\ee
The time map remains strictly concave and $\gamma>0$, so that saturation takes place at a finite footprint after the final surface becomes available. For small entropy contrast the integral defining $C_0$ is of order $v_E^2$. The saturation condition can then be determined analytically. Starting at the zero-footprint solution with $S_A=S_f$, the on-shell relation (\ref{eq:membrane-hj-rate}) gives
\be
S_A(t(s_c))-S_f\simeq s_f\Omega_1 v_E\int_0^{s_c} ds_0\,s_0\,\frac{dt(s_0)}{ds_0}
\simeq \frac{s_f\Omega_1 v_Es_c^2}{2}\left[\gamma\log\frac{R}{s_c}+C_0-\frac{\gamma}{2}\right].
\ee
Equality of the two entropies therefore requires $\log(R/s_{c,\rm sat})\simeq 1/2-C_0/\gamma$. Using the quadratic correction in (\ref{eq:weak-velocity-2}) when expanding this ratio, at fixed positive final temperature we obtain
\be
\frac{s_{c,\rm sat}}R\simeq\exp\left[-1-\frac{v_B\mathcal E''(v_B)}{1-\xi}\right].
\label{eq:ee-ball-log-footprint}
\ee
Substitution into (\ref{eq:ee-ball-log}) gives the saturation delay
\be
\frac{t_{\rm sat}-t_B}{R}\simeq
\frac{1-\xi}{2v_B^2\mathcal E''(v_B)}
\exp\left[-1-\frac{v_B\mathcal E''(v_B)}{1-\xi}\right].
\label{eq:ee-ball-log-delay}
\ee
The change of the saturation time in $d=3$ is therefore invisible in any finite-order expansion in $1-\xi$. The exponentially small footprint and delay explain why resolving the discontinuous exchange requires taking the macroscopic limit before the weak-contrast limit.

\subsection*{Memory loss regime}

The memory loss regime introduced in \cite{LiuSuh:2013tsunami,Liu:2013iza} and studied for thermal initial states in \cite{Ageev:2017wet} is characterized by the independence of the entropy deficit expressed as a function of $t_{\rm sat}-t$ on the size of the subsystem. For the strip this property holds throughout the macroscopic branch, since from (\ref{eq:strip-sat}) we have $(S_f-S_A)/A_\Sigma\simeq s_fv_E(t_{\rm sat}-t)$. For the continuously saturating ball with $C_{\rm ball}<0$, substituting $s_c\simeq(t_{\rm sat}-t)/|C_{\rm ball}|$ into (\ref{eq:membrane-hj-rate}) and integrating, we obtain
\be
S_f-S_A(t)\simeq
\frac{s_f\Omega_{d-2}v_E}{(d-1)|C_{\rm ball}|^{d-2}}
(t_{\rm sat}-t)^{d-1}.
\label{eq:ball-memory}
\ee
This expression holds in the regime $\ell_{\rm loc}\ll s_c\ll R$ in which the initial footprint of the membrane is still macroscopic but its size is small compared with the radius of the ball.\footnote{At fixed finite $R$, sufficiently close to a regular continuous exchange of the ball surface in $d>3$, one instead obtains $t_c-t\simeq s_c^2/(2p_f)$ and $\partial_t S_A\propto s_c^{d-1}$ from the near-tip refraction equations, giving $S_f-S_A\propto(t_c-t)^{(d+1)/2}$ in the microscopic terminal regime, with the two powers corresponding to different orders of limits.}

Within the membrane description the emergence of the memory loss regime for the ball has a simple geometrical interpretation. As the system approaches saturation, the radius of the initial footprint becomes a function of the time remaining until saturation, independent of the radius of the original subsystem. Since according to (\ref{eq:membrane-hj-rate}) the entropy growth rate is proportional to the area of the boundary of this footprint, balls of different radii exhibit the same approach to equilibrium when their entropy deficits are compared at equal values of $t_{\rm sat}-t$. For the strip the analogous property holds for the entropy deficit per unit area of the entangling surface, since the area of the boundary of the initial footprint remains constant throughout the evolution. The size of the subsystem still determines the saturation time and the equilibrium entanglement entropy, and hence at a given time after the quench the entropy deficits of subsystems of different sizes generally differ.

Of particular interest to us is the information about the initial thermal state that is retained in this regime. At fixed final thermodynamic parameters the coefficient of the entropy deficit for the strip depends on the initial entropy density through the entanglement velocity $v_E$, while for the ball an additional dependence on the initial state enters through $C_{\rm ball}$ in (\ref{eq:ball-criterion-2}). In particular, even though the saturation time of the continuously saturating ball is determined entirely by its radius and the butterfly velocity of the final state, the approach to saturation depends on the entropy density of the initial state. Within the leading macroscopic approximation, initial states with different temperatures and chemical potentials but the same entropy density give rise to the same entanglement dynamics for a given final state, although their early-time evolution can differ.

The dependence on the initial entropy density becomes particularly transparent in the limit of small entropy contrast at fixed nonzero final temperature. In the approximation considered in (\ref{eq:weak-entropy-growth}) the initial footprint evolves as $s_c(t)\simeq R-v_Bt$, and the entropy deficit throughout the leading macroscopic growth regime takes the form
\be
S_f-S_A(t)\simeq (s_f-s_i)V_A(R-v_Bt),
\label{eq:weak-tsunami}
\ee
where $V_A(r)$ denotes the volume of a subsystem of the same shape with half-width or radius $r$, and the large-$R$ limit is taken before $\xi\to1$. At this order the saturation time is given by $R/v_B$, so that the evolution of the entropy deficit as a function of $t_{\rm sat}-t$ is determined by the geometry of the subsystem and the butterfly velocity of the final state, while the information about the initial state is contained in the overall factor $s_f-s_i$.

\subsection{Extremal quenches}
\label{sec:rnrn-extremal}

We now consider quenches from a state at zero temperature with nonvanishing energy, charge and entropy densities, described by an extremal RN black hole. From the NEC condition (\ref{eq:rnrn-nec-bulk-2}) and the restriction (\ref{eq:c1-full-depth}) for nonisentropic charging, nontrivial admissible transitions from such a state increase the thermodynamic entropy density and the final black hole is nonextremal. The early-time evolution and the macroscopic membrane description remain applicable, while the double zero of the initial blackening factor modifies the geometry of the initial cap and, as we will see below, gives rise to an additional regime of entanglement growth for sufficiently weak quenches.

\subsubsection*{Equilibrium entanglement entropy}

Let us first examine the approach of the turning point $p_a$ of the equilibrium surface to the horizon $z_a$ in the large-$R$ limit. In the extremal case the near-horizon expansion of the blackening factor gives
\be
h_a(z)\simeq K y^2,\qquad y=1-z/z_a,\qquad K=d(d-1).
\label{eq:extremal-lapse}
\ee
The corresponding near-horizon geometry is $AdS_2\times\mathbb R^{d-1}$, with the proper radial distance diverging logarithmically as $y\to0$. We will refer to this extended near-horizon region as the extremal throat. Repeating the expansion of the area functional leading to (\ref{eq:static-planar-near-horizon}), we obtain for the double horizon
\be
\frac{\mathcal N}{4G_Nz_a^{d-1}}
\int ds\,\omega(s)
\left[1+(d-1)y+\frac{z_a^2}{2K}\left(\frac{d\log y}{ds}\right)^2\right].
\label{eq:extremal-static-density}
\ee
Introducing $y_p=1-p_a/z_a$, $y=y_pe^{F(r)}$ and $r=s\sqrt{(d-1)Ky_p}/z_a$, we express the equation for the spatial profile in the form
\be
F''+\frac{D}{r}F'=e^F,\qquad F(0)=F'(0)=0,
\label{eq:ext-static-universal}
\ee
where primes denote differentiation with respect to $r$, and $D=0$ for the strip and $D=d-2$ for the ball. Denoting the position of the divergence of the regular solution by $r_D$ and matching the throat profile to the exterior part of the equilibrium surface at $s\simeq R$, we obtain
\be
1-\frac{p_a}{z_a}\simeq\frac{r_D^2z_a^2}{d(d-1)^2R^2}.
\label{eq:extremal-contact}
\ee
For the strip the solution of (\ref{eq:ext-static-universal}) is $F(r)=-2\log\cos(r/\sqrt{2})$, giving $r_0=\pi/\sqrt{2}$, whereas for the ball the coefficient $r_D$ depends on the dimension of spacetime.\footnote{For $D=1$ the solution is $F(r)=-2\log(1-r^2/8)$, giving $r_1=\sqrt{8}$.}

In contrast to the exponential dependence (\ref{eq:static-planar-tip}), in the presence of the extremal throat the turning point approaches the horizon algebraically with increasing $R$. The large-$R$ form of the equilibrium entanglement entropy (\ref{eq:planar-volume-entropy}) remains unchanged, and the same consideration for the initial cap of a shell-crossing surface gives the extensive contribution (\ref{eq:membrane-initial-volume}) even at $T_i=0$.

\subsubsection*{Growth in the initial extremal throat}

The early-time growth (\ref{eq:rnrn-early}) is determined by the near-boundary geometry and hence (\ref{eq:early-bulk-result}) gives the same $t^d$ dependence for isoenergetic discharging and quadratic dependence for energetic discharging and nonisentropic charging for an initially extremal black hole. Of interest to us here is the additional intermediate growth regime in which the extremal surface probes the throat of the initial geometry before the macroscopic tube in the final geometry develops.

For this regime to emerge we consider weak quenches with $\epsilon_h=1-z_f/z_i\ll1$ and denote the shell-crossing depth in the initial throat by $y_c=1-z_c/z_i$, taking
\be
\epsilon_h\ll y_c\ll1.
\label{eq:ext-throat-window-depth}
\ee
The shell intersection lies in the near-horizon region of both geometries at a radial distance from the horizons much larger than their separation. In this regime $h_i(z_c)\simeq Ky_c^2$ and the difference between the blackening factors to leading order has the form
\be
h_i(z_c)-h_f(z_c)\simeq
\mathcal B_i+\mathcal C_i y_c,
\label{eq:ee-throat-jump}
\ee
where $\mathcal B_i=h_i(z_i)-h_f(z_i)=z_i^d(m_f-m_i)-z_i^{2d-2}(q_f^2-q_i^2)$ and $\mathcal C_i=(d-2)z_i^{2d-2}(q_f^2-q_i^2)$. Introducing the parameter
\be
\chi=\frac{\mathcal C_i}{K\epsilon_h},
\label{eq:ee-throat-chi}
\ee
we expand the horizon condition $h_f(z_f)=0$ and the final temperature for weak quenches at finite limiting $\chi$, obtaining
\be
\mathcal B_i\simeq K(1-\chi)\epsilon_h^2,\qquad
\kappa_f\simeq K(2-\chi)\epsilon_h.
\label{eq:ee-throat-bound}
\ee
For isoenergetic and energetic discharging the change in the squared charge is at most of order $\epsilon_h^2$, giving $\chi\to0$, while for nonisentropic charging the condition (\ref{eq:c1-full-depth}) allows for charge injection of order $\epsilon_h$ with $0<\chi<1$ in the interior of this scaling regime. Paths approaching the endpoints of this interval may require a higher-order expansion.

In the locally planar regime, where the extent of the surface in the throat is small compared with $R$, the solution of (\ref{eq:ext-static-universal}) close to its divergence gives $y(s)\simeq 2z_i^2/[(d-1)K(s_\infty-s)^2]$ for either subsystem shape, with $s_\infty$ the extrapolated position of the divergence. Using the static relation $z'+h_i v'=0$ in the initial geometry, we obtain the slope at the shell
\be
v'_c\simeq\sqrt{\frac{2(d-1)}{Ky_c}}.
\label{eq:ee-throat-slope}
\ee
Since the difference between the two blackening factors is small compared with $h_i$ in the region (\ref{eq:ext-throat-window-depth}), the leading time integral gives
\be
\frac{t}{z_i}\simeq\frac{1}{Ky_c}.
\label{eq:ee-throat-time}
\ee
Using (\ref{eq:ee-throat-slope}) in (\ref{eq:early-shell-rate}), with $\mathcal W_c\simeq1$ and $\omega(s_c)\simeq\omega(R)$, we find the entropy growth rate
\be
\frac{1}{s_iA_\Sigma}\frac{\partial S_A}{\partial t}
\simeq\frac{h_i(z_c)-h_f(z_c)}{2}
\sqrt{\frac{2(d-1)}{Ky_c}}.
\label{eq:ee-throat-rate}
\ee
Substituting (\ref{eq:ee-throat-jump}) and (\ref{eq:ee-throat-time}) into this expression and integrating with respect to time, we obtain
\be
\begin{aligned}
\frac{S_A(t)-S_i}{s_i A_\Sigma z_i}\simeq{}&
C_{\rm th}^{(S)}+\frac{\sqrt{2(d-1)}}{3}\mathcal B_i(t/z_i)^{3/2}\\
&+\frac{\sqrt{2(d-1)}}{K}\mathcal C_i(t/z_i)^{1/2}.
\end{aligned}
\label{eq:ee-throat-growth}
\ee
Here $C_{\rm th}^{(S)}$ is a time-independent contribution arising from the matching to the preceding regime. This expression describes the leading time dependence in $z_i\ll t\ll z_i/\kappa_f$, provided the spatial extent of the throat segment of order $\sqrt{z_i t}$ is small compared with $R$. The error in the time-dependent part is small compared with the larger of the two indicated contributions, while resolving the smaller contribution can require corrections to the leading near-horizon approximation. For $R\gg z_i/\sqrt{\kappa_f}$ this regime precedes the contact of the final equilibrium surface with the shell.

The two contributions in (\ref{eq:ee-throat-growth}) have different relative magnitudes depending on the type of quench. For isoenergetic and energetic discharging the term proportional to $t^{3/2}$ dominates and using (\ref{eq:ee-throat-bound}) we obtain, up to the matching contribution
\be
S_A(t)-S_i\simeq s_i A_\Sigma z_i
\frac{\sqrt{2}\kappa_f^2}{12d\sqrt{d-1}}(t/z_i)^{3/2}.
\label{eq:ext-ab-throat}
\ee
For nonisentropic charging with fixed $0<\chi<1$, the coefficient $\mathcal C_i$ is of order $\epsilon_h$, whereas $\mathcal B_i$ is of order $\epsilon_h^2$, so the leading growth in the throat regime is proportional to $\sqrt{t}$. The appearance of different powers of time can be traced to the radial dependence of the difference between the two blackening factors probed by the surface moving through the throat. For isoenergetic and energetic discharging subleading corrections to the static profile and to the time integral produce terms of order $\mathcal B_i\sqrt{t/z_i}\log(t/z_i)$ and $\mathcal B_i\sqrt{t/z_i}$ in the normalized entropy, so the term proportional to $\mathcal C_i$ in (\ref{eq:ee-throat-growth}) does not give the complete subleading dependence in these cases.

For nonisentropic charging at fixed $0<\chi<1$ it is also possible to determine the first correction of order $t^{3/2}$ to the growth proportional to $\sqrt{t}$, taking into account the correction to the time-depth relation (\ref{eq:ee-throat-time}). In the locally planar limit the spatial momentum in units of $s_iA_\Sigma$ is fixed to unity by the initial cap, giving $\mathcal W=1+b(y)$ with $b(y)=(1-y)^{-2(d-1)}-1$. Introducing the dimensionless time momentum $e=-z_i^{d-1}\mathcal P_f/\omega(R)$, the radial equation in the final geometry becomes $z'^2=e^2+h_f b$. Using the negative root corresponding to the exterior returning segment and the refraction conditions, we obtain
\be
\frac{t}{z_i}=\int_{y_c}^1\frac{dy}{h_f}
\left(1-\frac{e}{\sqrt{e^2+h_f b(y)}}\right),
\qquad
e=\frac{h_i(z_c)-h_f(z_c)}{2}\sqrt{\frac{b(y_c)}{h_i(z_c)}}.
\label{eq:throat-time-integral}
\ee
Here $h_a$ under the integral is evaluated at $z_i(1-y)$. Expanding both the inverse blackening factor and the time-momentum contribution for $b(y)\simeq2(d-1)y$ and $h_i\simeq Ky^2$ gives
\be
\frac{t}{z_i}=\frac{1}{Ky_c}
\left[1+\frac{2\mathcal B_i}{15Ky_c^2}
+\frac{3\mathcal C_i}{10Ky_c}
+O(y_c|\log y_c|+\eta_c^2)\right],
\label{eq:throat-time-correction}
\ee
where $\eta_c=\mathcal B_i/(Ky_c^2)+|\mathcal C_i|/(Ky_c)\ll1$. Writing $y_0=z_i/(Kt)$ and inverting (\ref{eq:throat-time-correction}) in the subwindow $y_0^2|\log y_0|\ll\epsilon_h\ll y_0\ll1$, we obtain $\sqrt{y_c}=\sqrt{y_0}[1+3\mathcal C_i/(20Ky_0)+o(\epsilon_h/y_0)]$. Using this expansion in (\ref{eq:ee-throat-rate}) yields the corrected entropy growth for nonisentropic charging
\be
\begin{aligned}
\frac{S_A(t)-S_i}{s_i A_\Sigma z_i}={}&C_{\rm th}^{(S)}
+\frac{\sqrt{2(d-1)}\mathcal C_i}{K}(t/z_i)^{1/2}\\
&+\frac{\sqrt{2(d-1)}}{3}
\left(\mathcal B_i+\frac{3\mathcal C_i^2}{20K}\right)
(t/z_i)^{3/2}
+o(\epsilon_h^2(t/z_i)^{3/2}).
\end{aligned}
\label{eq:ee-throat-corrected}
\ee
The remainder refers to the time-dependent increment between comparable times within this subwindow, with the time-independent matching contribution absorbed into $C_{\rm th}^{(S)}$. For parametrically smaller charge injection (\ref{eq:ee-throat-growth}) gives the leading dependence also in the crossover between the two power laws.

\subsubsection*{Entanglement velocity and butterfly velocity close to extremality}

Since the leading contribution of the initial cap remains extensive even at $T_i=0$, the membrane description based on (\ref{eq:membrane-common-action}) applies after the throat regime, and the membrane tension is determined by the final nonextremal geometry. In particular, we would like to examine the relation between the entanglement and butterfly velocities for weak quenches close to extremality, where both velocities approach zero.

For quenches with increasing thermodynamic entropy density the condition $h_f(z_i)<0$ excludes a final extremal black hole at fixed $\xi<1$. Writing $r=z_i/z_f-1$, close to the final horizon this condition takes the form $-\kappa_f r+Kr^2<0$ to leading order, which in terms of the entropy fraction gives
\be
0<1-\xi<\frac{\kappa_f}{d}+O(\kappa_f^2).
\label{eq:ext-c1-contrast}
\ee
Consequently, the limits of small entropy contrast and small final temperature are related, and we take $\kappa_f\to0$ at fixed $Q_*=d(1-\xi)/\kappa_f$ with $0<Q_*<1$. Substituting $\zeta=1+\kappa_f u/K$ into (\ref{eq:critical-maximum}), we obtain
\be
v_E\simeq\frac{\sqrt{2(d-1)}\kappa_f^{3/2}}{K}
\sqrt{u_*(1-u_*)(Q_*-u_*)},
\label{eq:ext-ee-velocity}
\ee
where the radial stationarity condition (\ref{eq:critical-maximum-2}) gives the interior maximum at
\be
u_*=\frac{1+Q_*-\sqrt{Q_*^2-Q_*+1}}{3}.
\label{eq:joint-velocity-2}
\ee
Using $v_B=\sqrt{\kappa_f/[2(d-1)]}$ from (\ref{eq:membrane-vb}), we find the ratio
\be
\frac{v_E}{(1-\xi)v_B}\simeq\frac{2}{Q_*}
\sqrt{u_*(1-u_*)(Q_*-u_*)}.
\label{eq:joint-velocity}
\ee
For $Q_*\ll1$ we recover the leading dependence in (\ref{eq:weak-velocity-2}), whereas for finite $Q_*$ the relative velocity $v_E/(1-\xi)$ depends on the path through the space of thermodynamic parameters. Hence even for arbitrarily small entropy contrast the relative velocity can differ from the butterfly velocity close to extremality. At fixed $Q_*$ and fixed limiting horizon scale, $v_E$ scales as $\kappa_f^{3/2}$, while both $v_E/(1-\xi)$ and $v_B$ scale as $\sqrt{\kappa_f}$.

For quenches from an extremal initial state the dependence on the type of quench is particularly simple. For isoenergetic and energetic discharging, using (\ref{eq:ee-throat-bound}) with $\chi\to0$ and $1-\xi\simeq(d-1)\epsilon_h$, we have $Q_*\to1/2$ and obtain
\be
v_E\simeq\frac{\kappa_f^{3/2}}{d\sqrt{6\sqrt{3}(d-1)}},
\qquad\frac{v_E}{(1-\xi)v_B}\to\frac{2}{3^{3/4}}.
\ee
For nonisentropic charging with charge injection of order $\epsilon_h$ one has $Q_*\simeq1/(2-\chi)$ varying between $1/2$ and $1$, so that the difference between these types of quench enters already at leading order in the relative entanglement velocity. More generally (\ref{eq:joint-velocity}) describes also transitions between two near-extremal states at nonzero initial temperature, provided that the extensive initial cap approximation remains applicable.

The saturation mechanisms and the memory loss regimes obtained from (\ref{eq:strip-sat}), (\ref{eq:ball-sat-time-expansion}) and (\ref{eq:ball-memory}) remain applicable to quenches from extremal initial states, since the proof of continuous saturation of the ball in Appendix~\ref{app:ball-sign} holds also at $T_i=0$. In the joint near-extremal limit we take the large-$R$ limit at positive final temperature before $\kappa_f\to0$, with $R\gg z_f/\kappa_f$ a sufficient scale separation for the extensive entropy increase to dominate the subleading area contributions at fixed $Q_*$. The contact and saturation times then scale as $R/\sqrt{\kappa_f}$, with the ratio $t_{\rm sat}/t_B=(1-\xi)v_B/v_E$ for the strip determined by (\ref{eq:joint-velocity}), while for the continuously saturating ball one has $t_{\rm sat}\simeq t_B$.

\subsection{Degenerate equilibration under isentropic charging}
\label{subsec:ee-C2}

Let us now consider isentropic charging (\ref{eq:rnrn-case-C2}) as a limiting model. The equality of the initial and final horizon depths $z_h=z_i=z_f$ gives $\xi=1$ in (\ref{eq:membrane-common-action}), so for a nonextremal final horizon the entanglement velocity vanishes by (\ref{eq:tangency-2}) and (\ref{eq:ve-slope}). The leading volume contribution is constant, and the entropy evolution is determined by the subleading area of the extremal surface. The same volume-order degeneracy persists at exact final extremality, where the region behind the final outer horizon supporting the critical tube disappears.

\subsubsection*{Equilibrium entropy and early-time evolution}

The shell still changes the blackening factor according to
\be
 h_i(z)-h_f(z)=(q_f^2-q_i^2)z^d(z_h^{d-2}-z^{d-2}),
 \label{eq:c2-lapse-jump}
\ee
which is positive in the exterior and vanishes at the horizon. Both blackening factors are positive in the exterior, excluding reflection by (\ref{eq:bhbh-reflection-condition}). Subtracting the common volume term $s_hV_A$ from (\ref{eq:static-planar-area}) and minimizing the remaining locally planar integrand $z^{-(d-1)}\sqrt{h_a^{-1}+(ds/dz)^2}-z_h^{-(d-1)}|ds/dz|$, we obtain the finite area-order difference
\be
 S_f-S_i=s_h A_\Sigma z_h\int_0^1du\,
 \frac{\sqrt{1-u^{2d-2}}}{u^{d-1}}
 \left[\frac{1}{\sqrt{h_f(z_hu)}}-\frac{1}{\sqrt{h_i(z_hu)}}\right]+o(A_\Sigma),
 \label{eq:c2-edge}
\ee
where $s_h=s_i=s_f$. The difference is positive by (\ref{eq:c2-lapse-jump}) and remains finite for an extremal final horizon, since the near-horizon singularity of the integrand in (\ref{eq:c2-edge}) is integrable. The early-time evolution is again given by (\ref{eq:early-bulk-result}) and is quadratic, with the leading coefficient proportional to $\varepsilon_f-\varepsilon_i$ as for energetic discharging and nonisentropic charging, despite the equality of the thermodynamic entropy densities.

\subsubsection*{Relaxation and saturation at nonzero final temperature}

For fixed positive initial and final temperatures, introduce $y=1-z/z_h$, $U=e^{2\pi T_f v}$ and $V=ye^{-2\pi T_f v}$. Expanding (\ref{eq:bhbh-common-functional}) near the common horizon gives the density proportional to $\omega(s)[1+(d-1)UV+z_hU'V'/(2\pi T_f)]$. Both $U$ and $V$ then satisfy the linear equation (\ref{eq:static-planar-tip-equation}) with $\lambda_f$ in the final geometry. The data at the shell are $U=1$, $V=y_c$, $U'=2\pi T_fv'_c$ and $V'=2\pi T_iy_cv'_c$ by the refraction conditions. For a macroscopic initial segment the regular static solution gives $v'_c\simeq\lambda_i/(2\pi T_i)$, so $U$ and $V/y_c$ have the same leading exponential growth. Matching to the exterior at fixed small $y$ gives $\log y_c=-4\pi T_ft+O(1)$ and the spatial time map
\be
 t=\frac{R-s_c}{v_B}+o(R).
 \label{eq:c2-footprint}
\ee
The entropy rate in (\ref{eq:early-shell-rate}) is proportional to $A(s_c)y_c$ near the horizon by (\ref{eq:c2-lapse-jump}). Integration in the locally planar regime $(4\pi T_f)^{-1}\ll t\ll R/v_B$ yields
\be
 S_f-S_A(t)\simeq A_\Sigma K_{if} e^{-4\pi T_ft},
 \label{eq:c2-exp}
\ee
where $K_{if}$ depends on the equilibrium geometries. At macroscopic times the factor $A(s_c)/A_\Sigma=(s_c/R)^D$ accounts for the remaining footprint. Since the regular returning exterior branch is depleted at (\ref{eq:c2-footprint}) and the static surface becomes available at (\ref{eq:planar-contact-large}), the leading saturation time in this class is
\be
 t_{\rm sat}=\frac{R}{v_B}+o(R).
 \label{eq:c2-macro-saturation}
\ee
This does not fix the nature of the finite-size exchange. The exponential area-order relaxation on a microscopic time scale is consistent with the much later contact at $t\sim R$, since by then the unsaturated entropy per unit area is already very small.

\subsubsection*{Charging to extremality}
\label{subsec:ee-extC2}

When the final black hole is extremal, with $T_i>0$ and $T_f=0$, the static area contribution (\ref{eq:c2-edge}) is still finite and the volume-order entropy response vanishes. The double zero of the final blackening factor modifies the relaxation of the remaining area contribution.

Introducing $y=1-z/z_h$, we have $h_i\simeq\kappa_i y$ and $h_f\simeq Ky^2$ near the common horizon. The shell-crossing surface is monotone, and the refraction conditions give $e\propto y_c$ for a macroscopic initial cap at fixed $\kappa_i>0$, where $e=-z_h^{d-1}\mathcal P_f/\omega(s_c)$. Expanding (\ref{eq:bhbh-common-functional}) near the final horizon, we obtain the density, apart from the factor $\omega(s)/z_h^{d-1}$,
\be
1+(d-1)y-\frac{Ky^2v'^2}{2}+z_hv'y'.
\label{eq:ext-c2-nh-density}
\ee
In the locally planar regime, $\omega(s)$ is constant to leading order and variation with respect to $v$ and $y$ gives
\be
z_h y'=e+Ky^2v',
\label{eq:ext-c2-time-momentum}
\ee
\be
z_h v''=d-1-Kyv'^2.
\ee
Differentiating (\ref{eq:ext-c2-time-momentum}) and eliminating $v'$ and $v''$, we find $z_h^2y''=(z_h^2y'^2-e^2)/y+K(d-1)y^2$. Integration with respect to $y$ yields $z_h^2y'^2=e^2+2K(d-1)y^3+C y^2$, where evaluating the equation at the shell and using (\ref{eq:ext-c2-time-momentum}) gives $C=2Ke v'_c+K^2y_c^2(v'_c)^2-2(d-1)Ky_c=O(y_c)$ at fixed nonzero initial temperature. In the region $y=O(e^{2/3})$ responsible for the leading time delay, the term $C y^2$ can be neglected, and we obtain the common radial equation
\be
z_h y'\simeq\sqrt{e^2+2(d-1)Ky^3}.
\label{eq:ext-c2-nh-radial}
\ee
From (\ref{eq:ext-c2-time-momentum}) we can now integrate $dv/dy$, using (\ref{eq:ext-c2-nh-radial}), which gives the leading time delay
\be
\frac{t}{z_h}\simeq\frac{[2(d-1)K]^{1/3}}{K e^{2/3}}B_0,
\label{eq:ext-c2-time}
\ee
where
\be
B_0=\int_0^\infty\frac{du}{u^2}\left(1-\frac{1}{\sqrt{1+u^3}}\right)=\frac12\mathrm B(2/3,5/6).
\label{eq:ext-c2-2}
\ee
Using the Hamilton--Jacobi equation (\ref{eq:exact-rate}) with $\omega(s_c)\simeq\omega(R)$, we obtain $\partial_t S_A\simeq s_hA_\Sigma e$, and integrating towards the equilibrium value in the locally planar large-$R$ limit yields
\be
S_f-S_A(t)\simeq
s_hA_\Sigma z_h\frac{2\sqrt{2}B_0^{3/2}}{d\sqrt{d-1}}
\sqrt{\frac{z_h}{t}}.
\label{eq:ext-c2}
\ee
The exponential relaxation (\ref{eq:c2-exp}) characteristic of isentropic charging to a nonextremal state is replaced by algebraic relaxation, with the leading coefficient determined by the final double horizon. This result applies to both geometries in the window $z_h/\kappa_i\ll t\ll R^2/z_h$, in which the spatial extent of the final throat segment of order $\sqrt{z_h t}$ is small compared with $R$.

The contact time is given, as before, by (\ref{eq:planar-contact}). Using the double-horizon expansion (\ref{eq:extremal-lapse}) and the equilibrium relation (\ref{eq:extremal-contact}), we find
\be
t_c\simeq\frac{z_h}{K(1-p_f/z_h)}
\simeq\frac{d-1}{r_D^2}\frac{R^2}{z_h}.
\label{eq:extremal-contact-2}
\ee
For the strip this gives
\be
t_c^{\rm strip}\simeq\frac{2(d-1)}{\pi^2}\frac{R^2}{z_h},
\label{eq:extremal-contact-3}
\ee
while for the ball the coefficient is determined by (\ref{eq:ext-static-universal}). As for isentropic charging to a nonextremal state, most of the finite area-order entropy difference can relax well before the final static surface becomes available. The comparison of subleading areas at times of order $R^2/z_h$ is necessary to determine the actual terminal exchange, so (\ref{eq:extremal-contact-2}) establishes the contact time rather than equality of $t_c$ and $t_{\rm sat}$.

At small positive final temperature the algebraic regime crosses over to exponential relaxation near $t\sim T_f^{-1}$, provided contact takes place later, while the static crossover is governed by $R\sqrt{\kappa_f}/z_h$. The ballistic contact formula (\ref{eq:planar-contact-large}) at positive temperature and the quadratic contact law at exact extremality correspond to different orders of limits, with no finite butterfly velocity controlling the latter.

In both cases the nontrivial entropy evolution takes place at unchanged thermodynamic entropy density and is governed by the area contribution rather than the volume contribution. After normalization by $A_\Sigma$, the exponential and algebraic deficits (\ref{eq:c2-exp}) and (\ref{eq:ext-c2}) are independent of the subsystem size in their respective locally planar regimes. This form of size independence concerns the elapsed time, in contrast to the memory loss regime described by (\ref{eq:strip-sat}) and (\ref{eq:ball-memory}) which is formulated in terms of $t_{\rm sat}-t$. The equilibrium entropy difference and the relaxation crossover still contain information about the initial state, and the leading decay coefficient in the exactly extremal limit is determined by the final double horizon.

\section{Equilibration of nonlocal observables beyond the membrane description}
\label{sec:nonlocal-k}

The relaxation of nonlocal observables probing different correlations in the boundary theory provides further evidence for local equilibration and allows us to examine which features of the entanglement entropy evolution are shared by these observables. Here we consider observables whose holographic description is formulated in terms of an extremal area functional, which for the entanglement entropy is given by (\ref{eq:bhbh-common-functional}) and corresponds to bulk surfaces of dimension $d-1$. Following \cite{Liu:2013iza}, we extend this construction to extremal surfaces of dimension $k$ in the same quench geometry, treating $k$ as a parameter of the area functional. For $k=1$ this functional gives the geodesic length entering the holographic calculation of two-point correlation functions of heavy neutral operators \cite{BalasubramanianRoss:1999,LoukoMarolfRoss:2000}, while for $k=2$ it describes the area of a string worldsheet determining the expectation value of a Wilson loop.

\subsection{Extremal surfaces of arbitrary dimension}
\label{subsec:probe-early}

We consider two types of spatial anchoring in the corresponding $k$-dimensional boundary subspace, parallel planes separated by $2R$ and round contours of radius $R$. The former include the two endpoints of a geodesic and the long sides of a rectangular Wilson loop, while the latter include a circular Wilson loop. Using the notation of (\ref{eq:membrane-common-action}), we write the common area functional as
\be
 \mathcal A_k=L^kN_\Sigma\int_0^Rds\,\frac{s^D}{z^k}\sqrt{\mathcal W},
 \qquad \mathcal W=1-h(v,z)v'^2-2v'z',
 \label{eq:probe-functional}
\ee
where
\be
 D=\begin{cases}0,&\text{parallel planes},\\ k-1,&\text{round contours},\end{cases}
 \qquad N_\Sigma=\begin{cases}A_\Sigma,&\text{parallel planes},\\\Omega_{k-1},&\text{round contours}.\end{cases}
\ee
The measure of the anchoring contour is $A_\Sigma=N_\Sigma R^D$ and the enclosed spatial volume is $V_\Sigma=N_\Sigma R^{D+1}/(D+1)$. For a geodesic we have $A_\Sigma=2$, while for a long rectangular Wilson loop it is twice the length of one long side with the short ends neglected.

The equations of motion (\ref{eq:bhbh-euler-lagrange}) and (\ref{eq:bhbh-euler-lagrange-2}), the boundary and center conditions (\ref{eq:bhbh-boundary}) and (\ref{eq:bhbh-center}), the conserved time momentum (\ref{eq:bhbh-static-momentum}) and the refraction conditions (\ref{eq:bhbh-shell-refraction})--(\ref{eq:bhbh-shell-refraction-2}) follow directly from (\ref{eq:probe-functional}) upon the replacements $d-1\to k$ in the area density and $\omega(s)\to s^D$. In particular the reflection criterion (\ref{eq:bhbh-reflection-condition}) is independent of $k$, and the reflected surfaces are parametrized by the same data $(p,z_c)$. We impose the same full-depth condition for nonisentropic charging and compare the areas of admissible extremal surfaces. In the large-$R$ equilibrium calculation the turning point again approaches the horizon, with the scale $\lambda_{k,a}=\sqrt{2\pi kT_a/z_a}$ for nonextremal geometries as in (\ref{eq:static-planar-tip-equation}) and with the algebraic dependence (\ref{eq:probe-extremal-tip}) for extremal ones. For either type of horizon we obtain
\be
 \mathcal A_{k,a}(\epsilon)=\mathcal A_{k,\rm UV}(\epsilon)+\sigma_{k,a}V_\Sigma+\mathcal A_{k,a}^{\rm sub}+o(1),
 \qquad \sigma_{k,a}=\left(\frac L{z_a}\right)^k.
 \label{eq:probe-static-volume}
\ee
The finite subleading term grows more slowly than $V_\Sigma$. The common UV divergences, logarithmic for a geodesic and with the leading power $\epsilon^{1-k}$ for $k>1$, cancel in differences between areas for the same anchoring contour. In the following the common divergent contribution is understood to be subtracted from the areas.

At small times the intersection is close to the boundary, $z_c\simeq t$. From the analogue of (\ref{eq:early-shell-rate}) and (\ref{eq:early-shell-factor}) we have $\partial_t\mathcal A_k\simeq L^k A_\Sigma[h_i(z_c)-h_f(z_c)]/(2z_c^k)$, and integration gives
\be
 \mathcal A_k(t)-\mathcal A_{k,i}
 =\frac{L^k A_\Sigma}{2}\left[
 \frac{(m_f-m_i)}{d-k+1}t^{d-k+1}
 -\frac{q_f^2-q_i^2}{2d-k-1}t^{2d-k-1}\right]+\cdots .
 \label{eq:probe-early}
\ee
The displayed terms are the leading direct contributions of the two changes in the locally planar approximation. For round contours with $k>1$ the geometric correction to the mass term is $-kL^k A_\Sigma(m_f-m_i)t^{d-k+3}/[4R^2(d-k+3)]$, and this contribution can precede the explicit charge response at finite $R$. For isoenergetic discharging the leading power is $2d-k-1$, while for energetic discharging and nonisentropic charging it is $d-k+1$ as for vacuum--BH and BH--BH quenches of the same dimensionality. For energetic discharging the explicit charge correction increases the area growth when the magnitude of the charge decreases, while for nonisentropic charging it has the opposite sign.

\subsection{Critical momentum curve description of equilibration}
\label{subsec:probe-momentum}

We now turn to the macroscopic dynamics of extremal surfaces of dimension $k$ for quenches with increasing thermodynamic entropy density, denoting $\sigma_k=\sigma_{k,f}$ and $\xi_k=(z_f/z_i)^k=\xi^{k/(d-1)}$. Using the separation (\ref{eq:membrane-split}) into an initial cap and a final segment, we obtain the initial contribution $\sigma_k\xi_k V(s_c)$ by (\ref{eq:probe-static-volume}). Repeating the rescaling leading to (\ref{eq:membrane-segment-leading}), we express the area functional in terms of $\zeta=z/z_f$, $\tau=v$ and $w=ds/d\tau$ as
\be
\frac{\mathcal A_k}{\sigma_kN_\Sigma}\simeq
\frac{\xi_k s_c^{D+1}}{D+1}+\int_0^t d\tau\,s^D\mathcal L_k(\zeta,w),
\qquad \mathcal L_k(\zeta,w)=\frac{\sqrt{w^2-a(\zeta)}}{\zeta^k}.
\label{eq:probe-local-density}
\ee
Varying (\ref{eq:probe-local-density}) with respect to $\zeta$ at fixed $w$ gives
\be
w^2=c_k(\zeta)=a(\zeta)-\frac{\zeta a'(\zeta)}{2k}
=1+\frac{d-2k}{2k}(1+\alpha_f)\zeta^d
-\frac{d-1-k}{k}\alpha_f\zeta^{2d-2}.
\label{eq:probe-radial}
\ee
When the radial position $\zeta(w)$ is uniquely determined by the slope, we obtain the membrane tension
\be
\mathcal E_k(w)=\frac{\sqrt{-\zeta(w)a'(\zeta(w))/(2k)}}{\zeta(w)^k}.
\label{eq:probe-tension}
\ee
An important difference from the case of entanglement entropy is that for $2k<d$ and sufficiently small positive $\alpha_f$ the function $c_k(\zeta)$ has a maximum behind the outer horizon at
\be
\zeta_{\rm fold}^{d-2}=\frac{d(d-2k)(1+\alpha_f)}{4(d-1)(d-1-k)\alpha_f}.
\label{eq:probe-fold-depth}
\ee
Different radial positions can then correspond to the same slope of the projected surface if the radial interval covered by the critical tubes contains this maximum, giving rise to a multivalued membrane tension. Strict decrease of $c_k$ along the entire interior branch is ensured for $2k>d$ and also for $2k=d$ at nonzero final charge, while for $2k<d$ the corresponding condition is
\be
\alpha_f>\frac{d(d-2k)}{(d-2)(3d-2-2k)}.
\label{eq:probe-convex-bound}
\ee
In the neutral geometry with $2k<d$ the tension is concave, whereas at $2k=d$ the radial condition (\ref{eq:probe-radial}) degenerates to $w^2=1$. These properties motivate us to develop a macroscopic description applicable also when the construction in terms of a single-valued convex membrane tension fails.

To this end we introduce the dimensionless spatial momentum at fixed radial depth
\be
P=\partial_w\mathcal L_k=\frac{w}{\zeta^k\sqrt{w^2-a(\zeta)}}.
\label{eq:probe-momentum}
\ee
For $a(\zeta)<0$ the relation is invertible at fixed $\zeta$, independently of the monotonicity of $c_k$, giving
\be
w=\frac{P\sqrt{-a(\zeta)}}{\sqrt{\zeta^{-2k}-P^2}}.
\ee
Performing the partial Legendre transformation of $\mathcal L_k$ at fixed $\zeta$, we introduce the negative Hamiltonian density
\be
J(\zeta,P)=\mathcal L_k-Pw=\sqrt{-a(\zeta)(\zeta^{-2k}-P^2)},
\label{eq:probe-transform}
\ee
and write the macroscopic area functional in first-order form with $s(\tau)$, $P(\tau)$ and $\zeta(\tau)$ as independent variables
\be
\frac{\mathcal A_k[s,P,\zeta]}{\sigma_kN_\Sigma}
=\frac{\xi_k s_c^{D+1}}{D+1}+\int_0^t d\tau\,s^D[P\dot s+J(\zeta,P)],
\qquad s(t)=R.
\label{eq:probe-first-order}
\ee
Varying (\ref{eq:probe-first-order}) with respect to $\zeta$ at fixed $P$, we obtain $\partial_\zeta J=0$, or equivalently
\be
\zeta_*a'(\zeta_*)(1-P^2\zeta_*^{2k})=2ka(\zeta_*).
\label{eq:probe-momentum-radial}
\ee
Denoting the stationary radial position by $\zeta_*(P)$, we define the critical momentum curve which plays the central role in our description of macroscopic dynamics
\be
\label{eq:probe-critical-curve}
J_k(P)=J(\zeta_*(P),P).
\ee

\begin{figure}[t]
 \centering\includegraphics[width=0.96\textwidth]{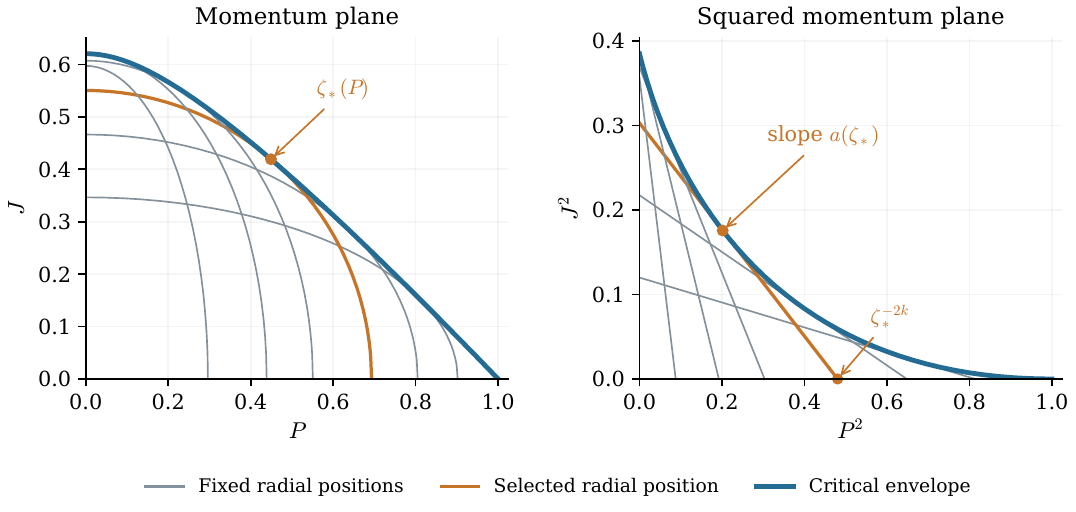}
 \caption{Geometrical representations of the critical momentum curve for the $d=4$ Schwarzschild geometry with $k=3$. The left panel shows the envelope of fixed-radius ellipses, with the selected ellipse touching at $P\simeq0.449$. In the squared momentum plane (right) these ellipses become straight lines, and the slope and horizontal intercept of the highlighted tangent determine $a(\zeta_*)$ and $\zeta_*^{-2k}$, respectively.}
 \label{fig:critical-envelope}
\end{figure}

The stationary radial positions $\zeta_*(P)$ obtained from (\ref{eq:probe-momentum-radial}) determine the depths of the critical tubes of the extremal surface, generalizing the critical configurations (\ref{eq:critical-maximum-2}) for the entanglement entropy. In the present description the different critical configurations in the final geometry are parametrized by the momentum $P$. For a given $P$ the function $J(\zeta,P)^2$ is positive in the interval $1<\zeta<\min(P^{-1/k},\zeta_-)$, where $\zeta_-$ denotes the inner horizon or infinity in the neutral geometry, and vanishes at its endpoints. For nonextremal planar RN and $0<P<1$ there is a unique interior maximum,\footnote{Indeed, writing $-a(\zeta)(\zeta^{-2k}-P^2)=\zeta^{d-2k}[1+\alpha_f-\zeta^{-d}-\alpha_f\zeta^{d-2}][1-P^2\zeta^{2k}]$, the two brackets are positive strictly concave functions of $\log\zeta$ on the relevant interval. Since the logarithm of the full expression is strictly concave, there is precisely one interior maximum.} so that the critical momentum curve can be expressed as
\be
J_k(P)^2=\max_{\zeta}\left[-a(\zeta)(\zeta^{-2k}-P^2)\right].
\label{eq:probe-critical-envelope}
\ee
This representation admits a simple geometrical interpretation in the momentum plane. At a fixed radial depth behind the outer horizon, the relation (\ref{eq:probe-transform}) between $P$ and $J$ defines an ellipse
\be
\zeta^{2k}P^2+\frac{\zeta^{2k}J^2}{-a(\zeta)}=1.
\label{eq:probe-ellipse}
\ee
Varying $\zeta$, we obtain a family of ellipses whose upper envelope, according to (\ref{eq:probe-critical-envelope}), is precisely the critical momentum curve $J_k(P)$. For a given $P$ the ellipse tangent to the envelope at $(P,J_k(P))$ determines the radial position $\zeta_*(P)$ of the corresponding critical tube, as illustrated in the left panel of Fig.~\ref{fig:critical-envelope}.

To see how the blackening factor of the final geometry is encoded in the critical momentum curve, it is convenient to consider the squared momentum plane in which the ellipses become straight lines
\be
J^2=a(\zeta)P^2-a(\zeta)\zeta^{-2k}.
\ee
The envelope in this plane is convex as the maximum of affine functions, and using radial stationarity when differentiating (\ref{eq:probe-critical-envelope}) we obtain the slope of the tangent
\be
\frac{dJ_k^2}{dP^2}=a(\zeta_*(P)),
\label{eq:probe-squared-slope}
\ee
while its horizontal intercept gives
\be
\zeta_*^{-2k}=P^2-\frac{J_k^2}{dJ_k^2/dP^2}.
\label{eq:probe-squared-intercept}
\ee
The tangent in the squared momentum plane determines both the position of the critical tube and the blackening factor at this radial depth, as illustrated in the right panel of Fig.~\ref{fig:critical-envelope}. The entire family of critical tubes sampled by the observable is therefore encoded in the critical momentum curve.

\begin{figure}[t]
 \centering\includegraphics[width=0.96\textwidth]{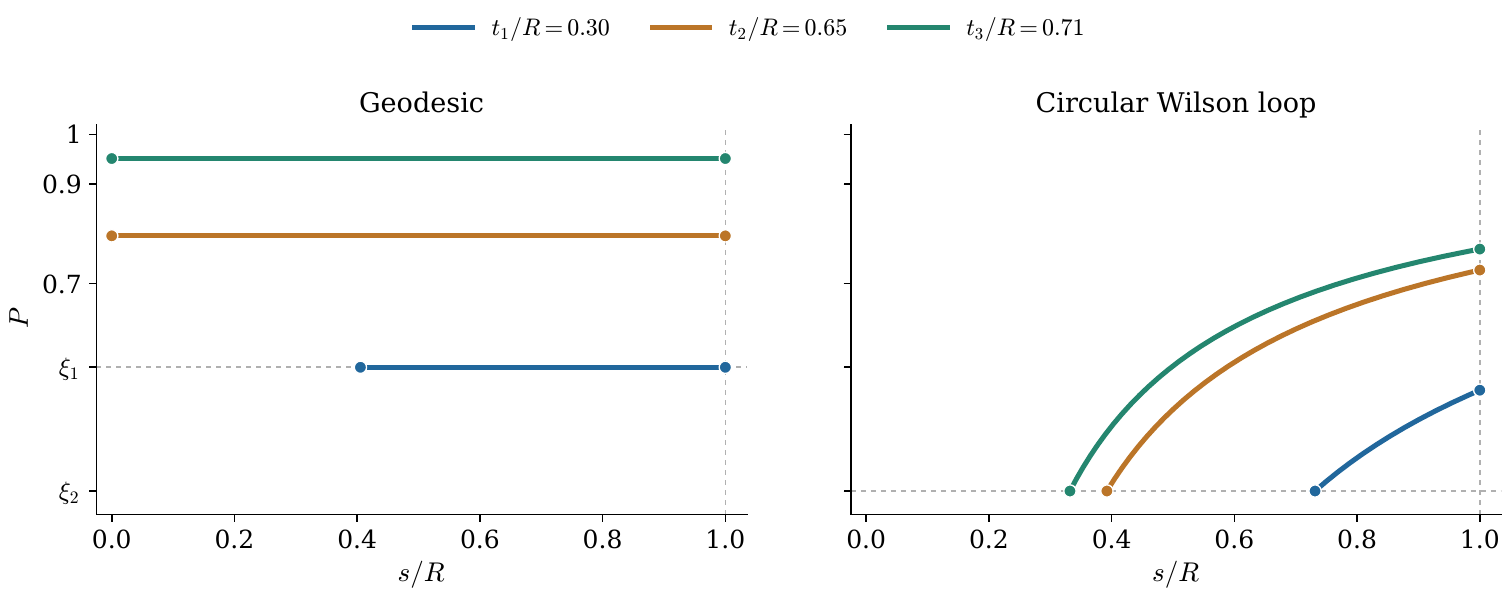}
 \caption{Phase space trajectories for a geodesic (left) and a circular Wilson loop (right) at the same three observation times in a $d=4$ quench with $\alpha_f=0.1$ and the ratio of thermodynamic entropy densities $\xi=0.15$. The initial momenta are $\xi_1=\xi^{1/3}\simeq0.531$ and $\xi_2=\xi^{2/3}\simeq0.282$. The circles denote the endpoints of the trajectories. At the two later times the initial footprint of the geodesic is microscopic, so that its trajectory extends from $s=0$ at leading macroscopic order with $P>\xi_1$, while the Wilson loop still has a finite initial footprint.}
 \label{fig:probe-phase-space}
\end{figure}

The variational problem in terms of the critical momentum curve (\ref{eq:probe-critical-curve}) has the following form
\be
\frac{\mathcal A_k[s,P]}{\sigma_kN_\Sigma}
=\frac{\xi_k s_c^{D+1}}{D+1}+\int_0^t d\tau\,s^D[P\dot s+J_k(P)],
\qquad s(t)=R.
\label{eq:probe-phase-space}
\ee
Varying this functional with respect to $P$, we express the slope of the projected surface through the derivative of the critical momentum curve
\be
w(P)=-J_k'(P)=-\frac{Pa(\zeta_*)}{J_k(P)}.
\label{eq:probe-envelope}
\ee
The variation with respect to $s$ gives the bulk equation for $P$ together with the initial boundary term $s_c^D[\xi_k-P(0)]\delta s(0)$, so that for a nonzero macroscopic initial footprint we have
\be
\dot P=\frac{D}{s}J_k(P),\qquad P(0)=\xi_k.
\label{eq:probe-characteristics}
\ee
The conservation of the Hamiltonian $\mathcal H=-\sigma_kN_\Sigma s^DJ_k(P)$ gives
\be
s^DJ_k(P)=s_c^DJ_k(\xi_k).
\label{eq:probe-hamiltonian}
\ee
The initial condition $P(0)=\xi_k$ specifies the starting point on the critical momentum curve, whereas the shape of the spatial anchoring determines the evolution along this curve. At $P=\xi_k$ we have $s=s_c$, and the trajectory in the $(P,s)$ plane extending from this point to $s=R$ describes the final part of the extremal surface. For parallel planes $D=0$, so that these trajectories lie on the line $P=\xi_k$ and correspond to critical tubes at the same radial depth for all observation times within the branch with a macroscopic initial footprint. For round contours the momentum increases along the trajectory according to (\ref{eq:probe-characteristics}), and the trajectories starting at different $s_c$ sample different intervals of the critical curve and of the corresponding radial positions $\zeta_*(P)$. The observation time parametrizing the family of trajectories is obtained by integration of (\ref{eq:probe-envelope})
\be
 t(s_c)=-\int_{s_c}^R\frac{ds}{J_k'(P(s))}.
 \label{eq:probe-round-time}
\ee
The phase space trajectories for a circular Wilson loop and a geodesic in the same quench are shown in Fig.~\ref{fig:probe-phase-space}. For a circular Wilson loop each trajectory describes the projected spatial evolution of the corresponding membrane, with its local slope replaced by the conjugate momentum and the time along it recovered from (\ref{eq:probe-round-time}). For a geodesic in addition to the trajectories on the line $P=\xi_1$ there can be other horizontal trajectories extending from $s=0$ to $s=R$ at different momenta, which correspond to the regime with a microscopic initial part of the extremal surface described by (\ref{eq:probe-tube}). The phase space representation also distinguishes the configurations with different radial positions of the critical tubes and the same projected slope, which are indistinguishable by specifying the slope alone.

An immediate consequence of the phase space description is a relation between the area and the endpoint momentum. By the Hamilton--Jacobi relations for the variations of $t$ and $R$ and the homogeneity of the macroscopic action in these variables, the analogue of (\ref{eq:ball-mem-2}) takes the form
\be
 \frac{\mathcal A_k(t)}{\sigma_kV_\Sigma}\simeq P_R+\frac{t}{R}J_k(P_R),
 \qquad P_R=P(t).
 \label{eq:probe-endpoint-area}
\ee
Geometrically the normalized area is the horizontal intercept of the line through $(P_R,J_k(P_R))$ of slope $-R/t$.

\begin{figure}[t]
 \centering\includegraphics[width=0.98\textwidth]{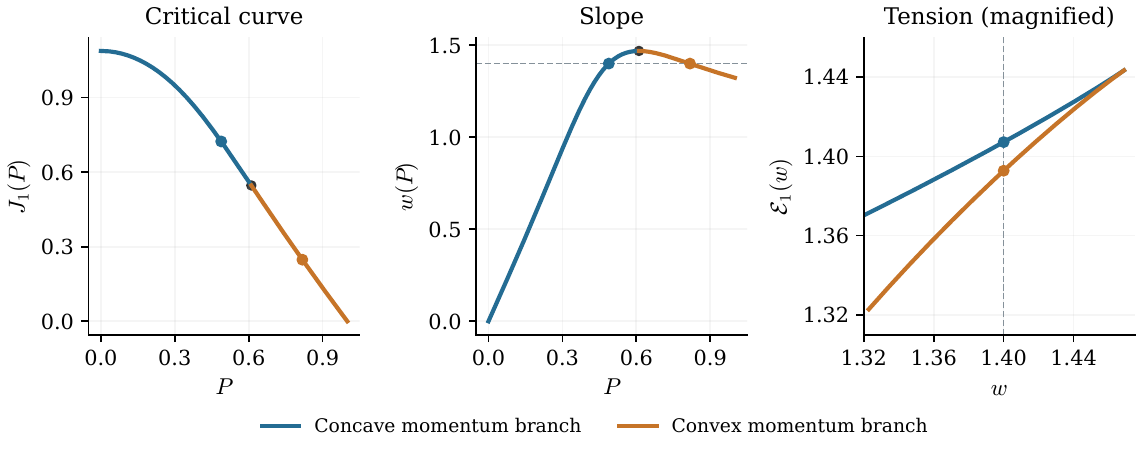}
 \caption{A nonconcave critical momentum curve for a neutral geodesic in the $d=4$ RN geometry with $\alpha_f=0.25$. The middle panel shows the nonmonotone projected slope and the right panel the two stationary tension branches. At $w=1.4$ the two momenta are approximately $0.488$ and $0.818$, with different radial positions and tensions. The example is accessible within the admissible domain of nonisentropic charging with $\xi_1=0.47$ and a neutral initial state.}
 \label{fig:critical-nonconcave}
\end{figure}

Whenever (\ref{eq:probe-envelope}) can be inverted to express $P$ as a function of $w$, substituting it into (\ref{eq:probe-phase-space}) recovers the membrane description with the tension
\be
\mathcal E_k(w)=J_k(P)-PJ_k'(P),
\label{eq:probe-recover}
\ee
which corresponds geometrically to the vertical intercept of the tangent to the critical momentum curve in the $(P,J)$ plane. From (\ref{eq:probe-envelope}) we have $\mathcal E_k'(w)=P$ and
\be
\mathcal E_k''(w)=-\frac1{J_k''(P)}.
\label{eq:probe-convex}
\ee
A strictly concave momentum curve gives a convex membrane tension, whereas a convex curve gives a concave tension. In the planar RN geometry the possible shapes of the critical momentum curve on the interval $\xi_k\leq P\leq1$ follow from (\ref{eq:probe-radial}), since $w^2=c_k(\zeta_*(P))$ and $\zeta_*(P)$ decreases with increasing $P$. For $2k>d$, for $2k=d$ at nonzero final charge and for $2k<d$ at or above the charge in (\ref{eq:probe-convex-bound}), the curve is concave, with the endpoint curvature vanishing precisely at the threshold in (\ref{eq:probe-convex-bound}). In the neutral geometry with $2k<d$ the curve is convex. For $2k<d$ and positive final charge below (\ref{eq:probe-convex-bound}), the curve is convex when $\zeta_*(\xi_k)\leq\zeta_{\rm fold}$, while for $\zeta_*(\xi_k)>\zeta_{\rm fold}$ it changes from concave to convex as the momentum increases. Here $\zeta_{\rm fold}$ is given by (\ref{eq:probe-fold-depth}), and the momentum $P_{\rm fold}$ corresponding to this radial position satisfies $J_k''(P_{\rm fold})=0$. In the latter case the slope map has a fold, so that different points of the critical momentum curve correspond to the same slope as illustrated in Fig.~\ref{fig:critical-nonconcave}. The first-order equations (\ref{eq:probe-envelope}) and (\ref{eq:probe-characteristics}) remain regular at such folds, since their formulation in terms of $P$ does not require inversion of the slope map. In the neutral marginal case $2k=d$ one obtains $J_k(P)=1-P$ and $\zeta_*(P)=P^{-1/d}$, while every radial position gives the same projected slope $w=1$.

For the entanglement entropy the curve $J_{d-1}(P)$ coincides with the growth function related to the membrane tension by a Legendre transformation in \cite{Jonay:2018}. The dual bit-thread construction of \cite{AgonMezei:2021} likewise describes a convex domain bounded by the function $\mathcal E(w)-w\mathcal E'(w)$ of the conjugate variable, with its bulk norm constraint related to (\ref{eq:probe-ellipse}). The geometrical reconstruction from the information velocity curve and its relation to holographic drag were considered in \cite{Ageev:2026drag}. Our construction extends these considerations to probes for which the ordinary convex membrane description fails, keeping the regular stationary branches parametrized by $P$.

The phase space representation also provides a way of reconstructing the critical momentum curve from the time dependence of a nonlocal observable. Introducing $\theta=t/R$ and $F_k(\theta)=\mathcal A_k(t)/(\sigma_k V_\Sigma)$ with the common divergent part subtracted, we obtain from (\ref{eq:probe-endpoint-area}) and the Hamilton--Jacobi equation
\be
 P_R=F_k-\frac{\theta}{D+1}F_k',\qquad J_k(P_R)=\frac{F_k'}{D+1}.
 \label{eq:probe-boundary-reconstruction}
\ee
Here primes on $F_k$ denote derivatives with respect to $\theta$. In a regular regime sampling an interval of momenta the slope of the curve is given by $J_k'(P_R)=F_k''/(DF_k'-\theta F_k'')$, and the relations (\ref{eq:probe-squared-slope}) and (\ref{eq:probe-squared-intercept}) determine the blackening factor over the interval of radial depths sampled by the dominant tubes. For instance, for the ball on the continuously saturating branch (\ref{eq:ball-sat-gap})--(\ref{eq:ball-sat-time-expansion}), this procedure determines $J_{d-1}(P)$ for $\xi\leq P\leq1$.

It is interesting that knowledge of a critical momentum curve of dimension $k$ also allows one to reconstruct portions of the curves for other dimensions of the extremal surface in the same geometry. For a given point $(P,J_k(P))$ we find $\zeta_*(P)$ from (\ref{eq:probe-squared-intercept}) and use the radial stationarity equation (\ref{eq:probe-momentum-radial}) for a surface of dimension $\widetilde k$ at the same radial position. Denoting its momentum by $\widetilde P$, we obtain
\be
 \widetilde P^2=\zeta_*^{-2\widetilde k}
 \left[1-\frac{\widetilde k}{k}(1-P^2\zeta_*^{2k})\right],
 \qquad
 J_{\widetilde k}(\widetilde P)^2=
 \frac{\widetilde k}{k}\zeta_*^{2(k-\widetilde k)}J_k(P)^2.
 \label{eq:probe-cross-reconstruction}
\ee
The reconstruction applies on the common interval of admissible critical depths and for real $\widetilde P$ in the physical momentum interval of the corresponding observable. In particular a round contour or a family of quenches sampling a range of critical depths gives information about the evolution of other observables, whereas the linear growth of a single parallel-plane probe samples only one point of its curve. The radial intervals probed by the different surfaces are compared in (\ref{eq:probe-depth-hierarchy}).

\subsection{Velocities from critical momentum curve}
\label{subsec:probe-growth}

The critical momentum curve provides natural analogues of the velocities determined by (\ref{eq:membrane-initial-slope}) and (\ref{eq:ve-slope}). In particular we define the coefficient of linear growth and the initial slope of the projected surface through the value of the critical momentum curve and its derivative at $\xi_k$
\be
 v_k=J_k(\xi_k),\qquad w_*=-J_k'(\xi_k).
 \label{eq:probe-growth-velocities}
\ee
We obtain the analogue of (\ref{eq:membrane-hj-rate}) on the branch with a macroscopic initial footprint from the Hamilton--Jacobi relation
\be
 \partial_t\mathcal A_k\simeq\sigma_k A_\Sigma J_k(P_R)=\sigma_k A_\Sigma v_k(s_c/R)^D.
 \label{eq:probe-hj-rate}
\ee
Expanding $s_c=R-w_*t+O(t^2/R)$ as in the derivation of (\ref{eq:ball-macro}), we find at $\ell_{\rm loc}\ll t\ll R$
\be
 \frac{\mathcal A_k(t)-\mathcal A_{k,i}}{\sigma_k A_\Sigma}
 \simeq J_k(\xi_k)t+
 \frac{D}{2R}J_k(\xi_k)J_k'(\xi_k)t^2+
 O(t^3/R^2).
 \label{eq:probe-growth}
\ee
The value of the critical momentum curve determines the linear coefficient and its slope determines the first curvature correction. The planar growth coefficient agrees with the result of \cite[App.~A]{Couch:2020} for different dimensionalities of the extremal surface, while (\ref{eq:probe-growth}) also gives the curvature correction for a round contour. Its curvature governs the invertibility of the membrane description and, as discussed below, the saturation mechanisms. For parallel planes $D=0$ and the linear growth holds throughout the branch with a macroscopic initial footprint. Preparations of the three types with increasing thermodynamic entropy density and the same $\alpha_f$ and $\xi_k$ give identical leading macroscopic dynamics, even though their early growth laws can differ. For nonisentropic charging the condition (\ref{eq:c1-full-depth}) implies that the tubes are admissible with respect to the radial bound since $\zeta_*^{-k}>P\geq\xi_k$ entails $z_f\zeta_*<z_i<z_{\rm NEC}$. The exact matching regions must also satisfy the restriction.

\begin{figure}[t]
 \centering\includegraphics[width=\textwidth]{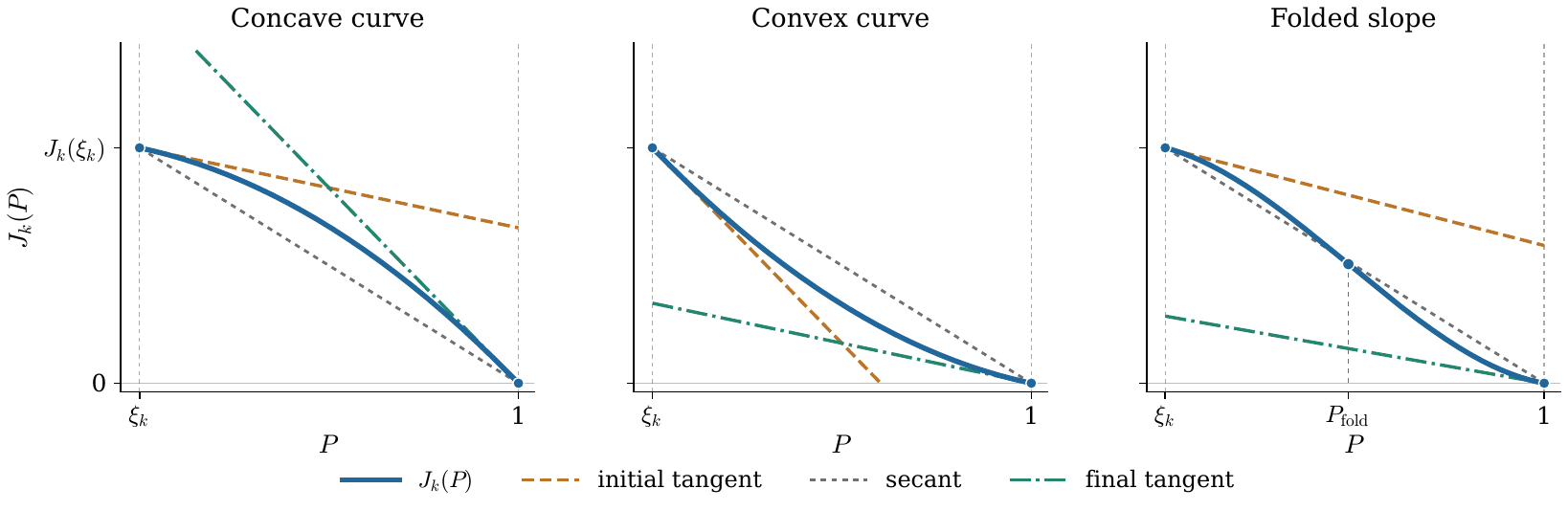}
 \caption{Schematic tangent and secant construction for concave and convex critical momentum curves and for a curve with a fold of the slope map. The absolute values of the slopes of the initial tangent, the secant and the final tangent give $w_*$, $v_{k,\rm rel}$ and $u_k$, respectively. The concave case describes the entanglement entropy for $d>2$ and the Wilson loop for $d=3$ or for $d=4$ at positive final charge. Geodesics in $d>2$ and Wilson loops in $d>4$ can have any of the three types of curves depending on the final charge and initial momentum according to (\ref{eq:probe-fold-depth}) and (\ref{eq:probe-convex-bound}).}
 \label{fig:critical-saturation-geometry}
\end{figure}

Expanding (\ref{eq:probe-momentum-radial}) about the final horizon gives $\zeta_*(P)=1+(1-P)/(2k)+O((1-P)^2)$. Substitution in (\ref{eq:probe-transform}) gives the endpoint relations
\be
 J_k(1)=0,\qquad J_k'(1)=-u_k,\qquad
 u_k=\sqrt{-\frac{a'(1)}{2k}}=\sqrt{\frac{d-1}{k}}v_B.
 \label{eq:probe-contact}
\ee
These are the momentum analogues of (\ref{eq:tangency})--(\ref{eq:tangency-2}). Repeating the static contact calculation (\ref{eq:planar-contact-large}) with $\lambda_{k,f}$ gives $t_c=R/u_k+o(R)$ for both anchoring geometries. We also introduce the relative velocity, given by the coefficient of linear growth normalized by the difference of the equilibrium area densities
\be
 v_{k,\rm rel}=\frac{J_k(\xi_k)}{1-\xi_k}
 =\frac1{1-\xi_k}\int_{\xi_k}^1dP\,w(P).
 \label{eq:probe-relative}
\ee
The relative velocity is given by the average of the slope $w(P)$ between the initial momentum and the equilibrium endpoint, so that the mutual ordering of the velocities is determined by the curvature of $J_k(P)$. For the concave and convex curves classified using (\ref{eq:probe-fold-depth}) and (\ref{eq:probe-convex-bound}) we have respectively
\be
 w_*<v_{k,\rm rel}<u_k\quad(J_k''<0),\qquad
 w_*>v_{k,\rm rel}>u_k\quad(J_k''>0).
 \label{eq:probe-velocity-order}
\ee
For a curve with a fold the slope first increases and then decreases, and the ordering of these three velocities depends on the initial momentum. In the marginal neutral case $2k=d$ all three velocities coincide and are equal to unity. Geometrically, $w_*$ and $u_k$ are the absolute values of the slopes of the tangents at the endpoints of the interval $[\xi_k,1]$, while $v_{k,\rm rel}$ is the absolute value of the slope of the secant joining these endpoints, as illustrated in Fig.~\ref{fig:critical-saturation-geometry}.

The curvature also determines how the velocities change when varying the initial state at fixed final geometry. From (\ref{eq:probe-growth-velocities}) and (\ref{eq:probe-relative}) we obtain
\be
 \frac{dv_k}{d\xi_k}=-w_*,\qquad
 \frac{dw_*}{d\xi_k}=-J_k''(\xi_k),\qquad
 \frac{dv_{k,\rm rel}}{d\xi_k}=\frac{v_{k,\rm rel}-w_*}{1-\xi_k}.
 \label{eq:probe-velocity-derivatives}
\ee
While the coefficient of linear growth decreases with increasing $\xi_k$ and the endpoint velocity $u_k$ is fixed, both the initial slope and the relative velocity increase with $\xi_k$ for a concave curve and decrease for a convex curve. The presence of a fold allows these velocities to depend nonmonotonically on the initial state, with the maximum of $w_*$ attained at $\xi_k=P_{\rm fold}$ if this momentum is accessible, while an extremum of $v_{k,\rm rel}$ occurs at $w_*=v_{k,\rm rel}$ and in general corresponds to a different initial state.

The sign of $J_k''$ also governs the variation of the local slope along a given projected surface, since by (\ref{eq:probe-characteristics}) we have
\be
 \frac{dw}{d\tau}=-\frac{D}{s}J_k(P)J_k''(P).
 \label{eq:probe-slope-evolution}
\ee
For a round contour the slope of the projected surface therefore increases on the concave part of the critical momentum curve and decreases on its convex part, with a maximum if the trajectory passes through the fold. This variation is along an individual extremal surface, whereas for parallel planes the local slope remains constant on each of the critical tubes and can vary between surfaces at different observation times.

Expanding the radial equation (\ref{eq:probe-momentum-radial}) about $P=1$ to the next order in the area growth coefficient, we obtain
\be
 J_k''(1)=\frac{a'(1)(2k-1)-a''(1)}{8k^2u_k}
 =\frac{d(d-2k)-(d-2)(3d-2-2k)\alpha_f}{8k^2u_k}.
 \label{eq:probe-endpoint-curvature}
\ee
The endpoint expansion of $J_k$ therefore gives
\be
v_{k,\rm rel}=u_k+\frac{J_k''(1)}{2}(1-\xi_k)+O((1-\xi_k)^2).
\label{eq:probe-weak-relative}
\ee
For $k=d-1$ one has $J_{d-1}''(1)=-1/\mathcal E''(v_B)$, recovering (\ref{eq:weak-velocity-2}). Only for this observable does $u_k$ coincide with the butterfly velocity. For a neutral final black hole (\ref{eq:probe-contact}) gives $u_1=\sqrt{d/2}>1$ for $d>2$, with $u_1$ characterizing the projected slope of the geodesic tube rather than causal propagation. Since $-J_k'(P)\to u_k$ uniformly on the shrinking momentum interval, the derivation of (\ref{eq:weak-tsunami}) extends to the area of a neutral probe with the corresponding anchoring geometry,
\be
\frac{\mathcal A_{k,f}-\mathcal A_k(t)}{\mathcal A_{k,f}-\mathcal A_{k,i}}\simeq
\left(1-\frac{u_kt}{R}\right)^{D+1}.
\label{eq:probe-weak-profile}
\ee
This leading weak-contrast profile applies on the regular macroscopic growth branch prior to the contact time, with $D=0$ for parallel planes and $D=k-1$ for round contours. The behavior in the vicinity of contact is discussed below.

It is also interesting to compare the relative velocities of observables with different $k$ for the same quench. Using (\ref{eq:probe-critical-envelope}), setting $r=z_i/z_f>1$ and $\xi_k=r^{-k}$ in (\ref{eq:probe-relative}), we have
\be
v_{k,\rm rel}^2=\max_\zeta\left[-a(\zeta)\frac{\zeta^{-2k}-r^{-2k}}{(1-r^{-k})^2}\right].
\label{eq:probe-hierarchy-envelope}
\ee
At fixed $1<\zeta<\min(r,\zeta_-)$ the factor multiplying $-a(\zeta)$ decreases with $k$.\footnote{Writing $x=\log\zeta$ and $y=\log r$, the factor is $e^{-kx}\sinh[k(y-x)]/[2\sinh^2(ky/2)]$. Its logarithmic derivative is $-x+(y-x)\coth[k(y-x)]-y\coth(ky/2)<0$, by monotonicity of $u\coth(ku)$ for $u>0$.} The critical depths also decrease with $k$, since the logarithmic radial derivative of the expression being maximized is $a'(\zeta)/a(\zeta)-2k/[\zeta(1-(\zeta/r)^{2k})]$, with the magnitude of the second term increasing as $k$ increases. By uniqueness of the maximum in (\ref{eq:probe-critical-envelope}) this gives the hierarchy
\be
 v_{1,\rm rel}>v_{2,\rm rel}>\cdots>v_{d-1,\rm rel}.
 \label{eq:probe-velocity-hierarchy}
\ee
\be
 z_{*,1}>z_{*,2}>\cdots>z_{*,d-1}.
 \label{eq:probe-depth-hierarchy}
\ee
Here $z_{*,k}=z_f\zeta_*(\xi_k)$ is the depth of the critical tube at the initial momentum. The geodesic therefore probes greater depths than the worldsheet and the HRT surface when these observables have distinct dimensions. The velocity inequality orders the linear extrapolation times, while the actual saturation times also depend on the selection of branches.

\subsection{Saturation of nonlocal observables}
\label{subsec:probe-saturation}

The normalized area of an extremal surface is given by the horizontal intercept in (\ref{eq:probe-endpoint-area}). Equality of the areas of the dynamical and stationary surfaces requires this intercept to coincide with the endpoint $P=1$ of the critical momentum curve, giving
\be
 \frac{t_{\rm sat}}{R}=\frac{1-P_R}{J_k(P_R)}.
 \label{eq:probe-sat-secant}
\ee
The corresponding line in the momentum plane is the secant joining the dynamical point to the equilibrium endpoint $(1,0)$. To determine the saturation time from this construction we also need the time map of the dynamical branch and the condition $t\geq t_c$ for the availability of the stationary surface. The growth rate at an exchange of the surfaces is $\sigma_k A_\Sigma J_k(P_R)$, so that the time at which saturation occurs and the continuity of the growth rate are separate properties of the transition. In what follows we consider the admissible regular critical families in the macroscopic limit.

\subsubsection*{Parallel planes}

As long as the initial footprint is macroscopic, the momentum remains constant, $P=\xi_k$, and $s_c=R-w_*t$. The linear extrapolation time $t_{\rm sat}^{\rm lin}$, the time $t_0$ when this footprint vanishes and the contact time $t_c$ are determined by two tangents and one secant of $J_k(P)$
\bea
 \frac{R}{t_0}&=&-J_k'(\xi_k)=w_*,
 \label{eq:probe-t0}\\
 \frac{R}{t_{\rm sat}^{\rm lin}}&=&\frac{J_k(\xi_k)}{1-\xi_k}=v_{k,\rm rel},
 \label{eq:probe-lin-sat}\\
 \frac{R}{t_c}&=&-J_k'(1)=u_k.
 \label{eq:probe-tc}
\eea
The ordering of these times therefore follows from the inequalities between the velocities in (\ref{eq:probe-velocity-order}). For a curve with a fold it is also necessary to compare the areas of the different dynamical branches.

\paragraph{Concave critical momentum curve.} The ordering of the velocities in (\ref{eq:probe-velocity-order}) gives
\be
 t_c<t_{\rm sat}^{\rm lin}<t_0.
 \label{eq:probe-concave-hierarchy}
\ee
The stationary surface becomes available before the area of the dynamical branch reaches its equilibrium value. As in the case of the entanglement entropy of a strip, saturation takes place at $t_{\rm sat}=t_{\rm sat}^{\rm lin}$ by an exchange of the surfaces while the initial footprint is still macroscopic, and the area growth rate decreases discontinuously to zero.

\begin{figure}[t]
 \centering\includegraphics[width=0.98\textwidth]{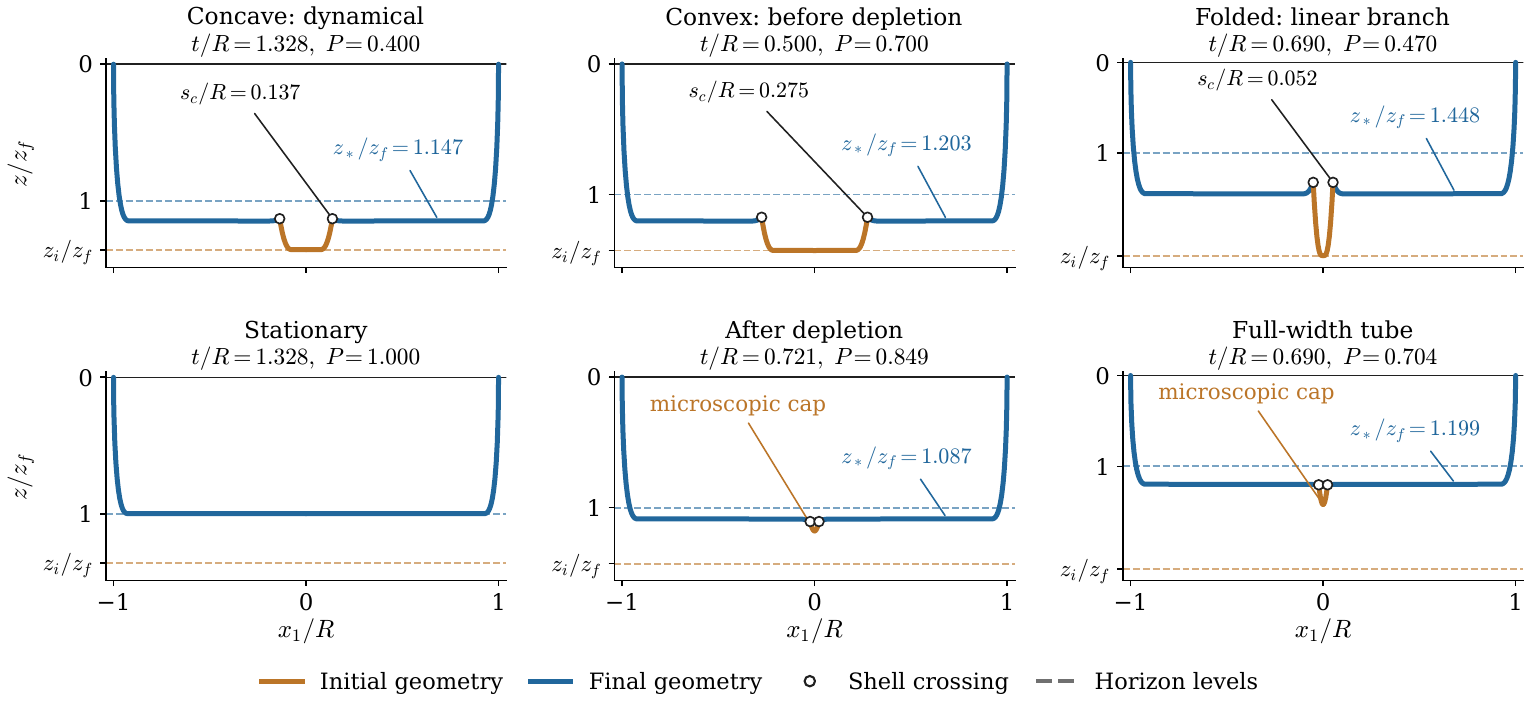}
 \caption{Schematic spatial sections of the bulk critical surfaces for the three planar saturation mechanisms in $d=4$. From left to right the columns correspond to the concave curve with $k=3$, $\alpha_f=0$ and $\xi_3=0.4$, and the convex and folded curves with $k=1$, $\alpha_f=0.25$ and $\xi_1=0.7$ and $0.47$, respectively. The concave column shows the dynamical and stationary surfaces at saturation, the convex column shows the evolution before and after depletion of the initial footprint, and the folded column shows the two dynamical surfaces with equal areas at the exchange time. Orange and blue denote the portions in the initial and final geometries, the circles mark shell crossings and the dashed lines mark the horizon depths. The radial tube and shell-crossing depths are calculated for neutral initial black holes, with the short matching regions and microscopic caps drawn schematically and enlarged for visibility.}
 \label{fig:probe-bulk-saturation}
\end{figure}

\paragraph{Convex critical momentum curve.} The opposite ordering of the velocities in (\ref{eq:probe-velocity-order}) gives
\be
 t_0<t_{\rm sat}^{\rm lin}<t_c.
 \label{eq:probe-convex-hierarchy}
\ee
The initial footprint disappears while the area is still below the equilibrium value and the static surface is unavailable. To understand the subsequent evolution, recall that the spatial momentum of a planar extremal surface with turning point $p$ is $P=(z_f/p)^k$ by the translational integral of motion. At $t>t_0$ a different critical family is possible, with a microscopic part in the initial geometry and $z_f<p<z_i$. In the macroscopic functional (\ref{eq:probe-phase-space}) the initial contribution is now subleading, and the boundary condition $P(0)=\xi_k$ associated with variation of a macroscopic footprint is replaced by the fixed endpoint $s(0)=0$ at the shell. The bulk equations for $s$ and $P$ remain the same, yielding a critical tube extending across the whole half-width $R$, with
\be
 \frac{t(P)}R=-\frac1{J_k'(P)},\qquad
 \frac{\mathcal A_k(P)}{\sigma_k V_\Sigma}
 =P-\frac{J_k(P)}{J_k'(P)},
 \qquad \xi_k<P<1.
 \label{eq:probe-tube}
\ee
For $J_k''>0$ the time is an increasing function of $P$, so the family joins the linear branch at footprint depletion and reaches equilibrium at $P=1$. The normalized area in this regime is the horizontal intercept of a moving tangent to the critical momentum curve. Using the endpoint slope and curvature of $J_k$ in (\ref{eq:probe-contact}) and (\ref{eq:probe-endpoint-curvature}) we have $1-P\simeq u_k^2(t_c-t)/[R J_k''(1)]$, and the Hamilton--Jacobi equation gives
\be
 1-\frac{\mathcal A_k(t)}{\sigma_k V_\Sigma}
 \simeq\frac{u_k^3}{2J_k''(1)}
 \left(\frac{t_c-t}{R}\right)^2.
 \label{eq:probe-convex-deficit}
\ee
Saturation is continuous and takes place at $t_{\rm sat}=t_c$. From the bulk perspective the two regimes differ in which property of the critical tube varies with the observation time. For $t<t_0$ the radial depth remains fixed and the spatial extent of the tube increases, whereas after $t_0$ the tube fills the entire subsystem at leading macroscopic order and its radial position $\zeta_*(P)$ moves towards the final horizon as $P$ increases. Fig.~\ref{fig:probe-bulk-saturation} illustrates these configurations and compares them with the exchange in the concave case.

The availability of the new family can be checked using the bulk refraction conditions. In units $z_f=1$ the shell value of the time momentum is
\be
 J_{\rm sh}(z_c;P)=\frac{h_i(z_c)-h_f(z_c)}2
 \sqrt{\frac{z_c^{-2k}-P^2}{h_i(z_c)}}.
 \label{eq:probe-tube-shell}
\ee
For $P>\xi_k$ it vanishes at $z_c=0$ and $z_c=p$, while at $z_c=\zeta_*(P)$ one has $J_{\rm sh}^2/J_k^2=1+(h_i+h_f)^2/(-4h_ih_f)\geq1$. The sign of $h_i+h_f$ determines the appropriate radial orientation as in (\ref{eq:bhbh-reflection-condition}). If this sum is negative at the critical depth the returning trajectory is obtained by reflection from the smaller-depth side, whereas for a positive sum the root on the greater-depth side gives a monotone approach. At a point between the critical depth and the respective endpoint where the sum vanishes one has $J_{\rm sh}^2=-h_f(z_c)(z_c^{-2k}-P^2)<J_k^2$ by (\ref{eq:probe-critical-envelope}), which ensures the existence of the appropriate root. The turning points and the critical tubes lie at depths smaller than $z_i$ and hence obey the full-depth bound for nonisentropic charging. These arguments concern the regular critical families with microscopic radial matching regions.

\paragraph{Folded slope map.} The distinction from the previous two cases can be seen from the time map of the full-width tube in (\ref{eq:probe-tube}). As the momentum increases from $\xi_k$ to the fold the time decreases from $t_0$ to its minimum $t_{\rm fold}$, while on the decreasing part of the slope curve the time increases towards $t_c$. Consequently, for $t_{\rm fold}<t<\min(t_0,t_c)$ the original linear solution with its finite initial footprint coexists with two full-width tubes, with different critical momenta and radial positions and with microscopic initial footprints. To determine which of these surfaces describes the evolution of the observable we compare their areas at the same time. For the linear solution (\ref{eq:probe-endpoint-area}) gives $\mathcal A_{k,\rm lin}(t)=\sigma_k[V_\Sigma\xi_k+A_\Sigma J_k(\xi_k)t]$, while for a full-width tube the area is given by (\ref{eq:probe-tube}). Using $V_\Sigma=A_\Sigma R$, the difference between the two areas at $t=t(P)$ is
\be
 \begin{aligned}
 \Delta\mathcal A_k(P)&\equiv\mathcal A_{k,\rm tube}(t(P))-\mathcal A_{k,\rm lin}(t(P))\\
 &=\sigma_k V_\Sigma\left[P-\xi_k+
 \frac{J_k(P)-J_k(\xi_k)}{w(P)}\right].
 \end{aligned}
 \label{eq:probe-fold-area}
\ee
For the branch on which $w(P)$ increases, the magnitude of the tangent slope at $P$ exceeds the magnitude of the secant slope between $\xi_k$ and $P$. The difference (\ref{eq:probe-fold-area}) is then positive, as for a strictly concave critical momentum curve, so the linear solution remains dominant when the two full-width solutions appear at the fold. On the other branch the momentum increases with the observation time, and the difference of the areas decreases monotonically. Differentiating (\ref{eq:probe-fold-area}) along the time map (\ref{eq:probe-tube}), we obtain
\be
 \frac{d\Delta\mathcal A_k}{dt}=\sigma_k A_\Sigma[J_k(P)-J_k(\xi_k)]<0.
 \label{eq:probe-fold-area-rate}
\ee

Since this branch approaches the stationary surface at $P=1$, the sign of (\ref{eq:probe-fold-area}) at contact determines whether an exchange of the dynamical surfaces has taken place. Using (\ref{eq:probe-contact}) and (\ref{eq:probe-relative}) gives
\be
 \Delta\mathcal A_k(1)=\sigma_k V_\Sigma(1-\xi_k)
 \left(1-\frac{v_{k,\rm rel}}{u_k}\right).
 \label{eq:probe-fold-contact-area}
\ee
When $v_{k,\rm rel}>u_k$, the area difference must pass through zero at some time $t_x<t_c$. If $t_0<t_c$, the comparison at contact is understood as an extrapolation of the linear area. In this case the decreasing-slope branch has a point with $w(P)=w_*$ reached at $t=t_0$, where (\ref{eq:probe-fold-area}) is already negative since the magnitude of the secant slope from $\xi_k$ to this point is larger than $w_*$. The exchange therefore occurs while the linear solution still has a finite initial footprint.

\begin{figure}[t]
 \centering\includegraphics[width=0.62\textwidth]{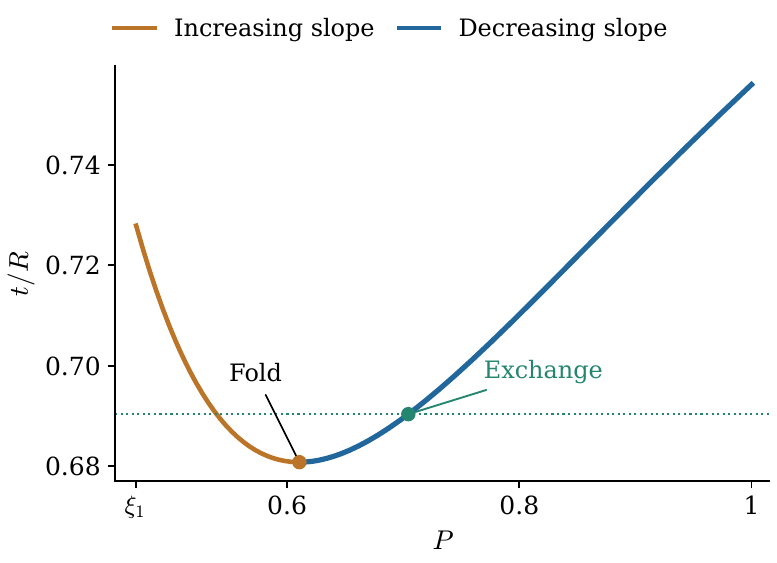}
 \caption{Time map of the full-width tube for a geodesic with a folded slope map in $d=4$, with $\alpha_f=0.25$ and $\xi_1=0.47$. The minimum of the time map corresponds to the fold. The green point denotes the exchange with the linear branch at $t_x/R\simeq0.6904$ determined by (\ref{eq:probe-fold-exchange-time}), after which the decreasing-slope branch is dominant up to contact at $t_c/R\simeq0.7559$.}
 \label{fig:probe-fold-exchange}
\end{figure}

The time of the exchange is obtained directly from the critical momentum curve by setting (\ref{eq:probe-fold-area}) to zero on the decreasing-slope branch. We find
\be
 -J_k'(P_x)=\frac{J_k(\xi_k)-J_k(P_x)}{P_x-\xi_k},
 \qquad \frac{t_x}{R}=-\frac{1}{J_k'(P_x)}.
 \label{eq:probe-fold-exchange-time}
\ee
Geometrically, the momentum $P_x$ corresponds to the point of tangency of the line passing through the initial point $(\xi_k,J_k(\xi_k))$, and the slope of this line determines the exchange time. At $t=t_x$ the momentum changes discontinuously from $\xi_k$ to $P_x$, with the initial footprint changing from $s_c=R-w_*t_x>0$ to a microscopic one. The area growth rate decreases discontinuously, while the subsequent evolution proceeds as in the convex case with the critical tube moving towards the final horizon and the growth rate approaching zero continuously at $t=t_c$. Figure~\ref{fig:probe-fold-exchange} illustrates the time map and the exchange for such a curve, and the corresponding bulk configurations at the same time are shown in Fig.~\ref{fig:probe-bulk-saturation}.

For $v_{k,\rm rel}<u_k$ we have $w_*<v_{k,\rm rel}<u_k$, so the linear branch still has a finite initial footprint when its area reaches the equilibrium value. Since the area difference remains positive up to contact, saturation takes place directly from the linear regime at $t_{\rm sat}=t_{\rm sat}^{\rm lin}>t_c$. At the separating value $v_{k,\rm rel}=u_k$, the areas coincide at contact and there is no intervening regime of full-width tube evolution. In this case $w_*<u_k$ for a genuinely folded slope map and the initial footprint is still finite immediately before saturation, so the growth rate changes discontinuously despite the absence of a saturation delay. In summary, (\ref{eq:probe-fold-contact-area}) determines the saturation mechanisms
\be
 \begin{array}{ll}
 v_{k,\rm rel}>u_k & t_{\rm sat}=t_c,\quad\text{continuous saturation},\\
 v_{k,\rm rel}=u_k & t_{\rm sat}=t_c,\quad\text{discontinuous saturation},\\
 v_{k,\rm rel}<u_k & t_{\rm sat}=t_{\rm sat}^{\rm lin}>t_c,\quad\text{discontinuous saturation}.
 \end{array}
 \label{eq:probe-fold-marginal}
\ee

At finite entropy contrast the charge separating continuous and delayed saturation is determined by $v_{k,\rm rel}=u_k$ and can differ from the charge in (\ref{eq:probe-convex-bound}) governing the curvature of the endpoint. In the weak-contrast limit the separation follows from (\ref{eq:probe-weak-relative}) and is determined by $J_k''(1)=0$. Below this charge the weak-contrast saturation is continuous at contact, while above it saturation is delayed and the leading relative delay is $-J_k''(1)(1-\xi_k)/(2u_k)$. At the limiting charge, expanding (\ref{eq:probe-transform}) to the next order gives
\be
 J_k'''(1)=\frac{d(d-1)(d-2k)(d-k-1)}{4k^3u_k(3d-2-2k)}>0,
 \label{eq:probe-threshold-third}
\ee
so the delay starts at order $(1-\xi_k)^2$ with $(t_{\rm sat}-t_c)/t_c\simeq J_k'''(1)(1-\xi_k)^2/(6u_k)$.

\paragraph{Linear critical momentum curve.} In the marginal neutral case $2k=d$ one has $J_k(P)=1-P$ and $w(P)=1$. For a rectangular Wilson loop in $d=4$ this case separates the neutral marginal curve from the concave curves at positive charge. The three characteristic times coincide, $t_0=t_{\rm sat}^{\rm lin}=t_c=R$. The initial footprint approaches zero at saturation while the growth rate $\sigma_k A_\Sigma(1-\xi_k)$ is nonzero, giving discontinuous saturation at contact with a vanishing footprint.

\subsubsection*{Round contours}

The situation for round contours is closer to that of the entanglement entropy of a ball. For $D>0$ the phase space relation (\ref{eq:probe-hamiltonian}) gives $J_k(P_R)=J_k(\xi_k)(s_c/R)^D$, so the vanishing of the initial footprint always implies $P_R\to1$ and a vanishing growth rate. For $D>1$ we introduce the analogue of (\ref{eq:ball-criterion-2})
\be
 C_k=-\frac1{u_k}+\int_1^\infty dy\left[-\frac1{J_k'(P(y))}-\frac1{u_k}\right],
 \qquad J_k(P(y))=J_k(\xi_k)y^{-D}.
 \label{eq:probe-round-criterion}
\ee
The time map near contact satisfies $t-t_c=C_k s_c+O(s_c^D/R^{D-1})$. In Appendix~\ref{app:ball-sign} we prove the pointwise inequality
\be
 1-\frac{w(P)^2}{u_k^2}<\frac{J_k(P)}{J_k(\xi_k)}
 \label{eq:probe-round-bound}
\ee
for all admissible quenches with a nonextremal final black hole. It implies $C_k<0$ and, more generally, $t(s_c)<t_c$ for every finite macroscopic footprint if $D>1$. We therefore obtain continuous contact saturation for round probes with $k\geq3$, including those for which the associated planar probes have convex or folded momentum curves, within the regular macroscopic families.

The circular Wilson loop, with $D=1$, is exceptional for the same reason as the ball in $d=3$. The expansion of the inverse slope near the endpoint gives
\be
 t-t_c=-\frac{J_2(\xi_2)J_2''(1)}{u_2^3}
 s_c\log\frac{R}{s_c}+O(s_c).
 \label{eq:probe-circle-log}
\ee
If the curve is concave, the branch with a vanishing footprint approaches contact from later times, giving delayed saturation with a finite initial footprint as in the logarithmic regime (\ref{eq:ee-ball-log})--(\ref{eq:ee-ball-log-delay}). The sign is reversed at a convex endpoint, allowing continuous contact saturation, in particular for sufficiently weak quenches. If $J_2''(1)=0$, the integral in (\ref{eq:probe-round-criterion}) is convergent also at $D=1$ and gives $C_2<0$ at weak contrast. For weak contrast and $J_2''(1)<0$ the result (\ref{eq:ee-ball-log-delay}) extends directly to the circular loop with $v_B\to u_2$ and $\mathcal E''(v_B)\to -1/J_2''(1)$, giving
\be
 \frac{t_{\rm sat}-t_c}{R}\simeq
 -\frac{J_2''(1)(1-\xi_2)}{2u_2^2}
 \exp\left[-1+\frac{u_2}{J_2''(1)(1-\xi_2)}\right].
 \label{eq:probe-circle-delay}
\ee
In $d=4$ the Wilson loop has a concave curve for every positive final charge, while for a neutral final black hole $J_2(P)=1-P$ and the profile (\ref{eq:probe-weak-profile}) is exact at leading macroscopic order for arbitrary contrast. The circular loop then saturates continuously at $t_c=R$ in contrast to the rectangular loop.

\subsubsection*{Memory loss regime}

For parallel planes ending their evolution on the linear branch, the deficit per unit area of the contour is independent of the subsystem size near saturation and is given by $\sigma_k v_k(t_{\rm sat}-t)$. The dependence on the initial state enters through $v_k$. For probes that reach saturation along the full-width tube, a different form of memory loss arises. The normalized area in (\ref{eq:probe-tube}) depends only on $t/R$ and on the final geometry, so the information about the initial state enters through the time at which this branch becomes dominant. Nevertheless, the unnormalized deficit (\ref{eq:probe-convex-deficit}) at fixed $t_c-t$ retains a dependence on $R$, even per unit area of the contour.

For round contours with $k\geq3$, substituting $s_c\simeq(t_c-t)/|C_k|$ into (\ref{eq:probe-hj-rate}) gives the analogue of (\ref{eq:ball-memory}) for the area deficit
\be
 \mathcal A_{k,f}-\mathcal A_k(t)\simeq
 \frac{\sigma_k N_\Sigma v_k}{(D+1)|C_k|^D}(t_c-t)^{D+1}.
 \label{eq:probe-round-memory}
\ee
In this regime $\ell_{\rm loc}\ll s_c\ll R$ the initial footprint is determined by the time remaining until saturation, independently of the size of the contour, while the coefficient retains the information about the initial state through $v_k$ and $C_k$. For the circular loop with convex endpoint and $J_2''(1)>0$ the logarithmic relation (\ref{eq:probe-circle-log}) instead gives a deficit proportional to $(t_c-t)^2/\log[R/(t_c-t)]$ on the regular continuously saturating branch. The weak residual size dependence comes from the time map of the footprint. In the neutral marginal case in $d=4$ the circular loop has the size-independent quadratic deficit $\sigma_2 N_\Sigma v_2(t_c-t)^2/2$. As in the regime of (\ref{eq:ball-memory}), the macroscopic limit is taken before the sufficiently late microscopic regime. The results here concern the regular critical families and do not replace the exact bulk equations for finite-size saddle selection.

\subsection{Nonlocal observables in extremal quenches}
\label{subsec:probe-extremal}

Let us now consider the initially extremal and near-extremal quenches and the evolution of nonlocal observables described by (\ref{eq:probe-functional}). The allowed transitions from an extremal initial state again increase the thermodynamic entropy density and lead to a nonextremal final black hole. Much of the analysis of the entanglement entropy extends to these observables upon replacing $d-1$ with $k$ in the area functional.

\subsubsection*{Equilibrium areas}

With the replacement $d-1\to k$ in (\ref{eq:extremal-static-density}), the radial profile of an equilibrium surface in the extremal throat satisfies the universal equation (\ref{eq:ext-static-universal}), giving
\be
1-\frac{p_a}{z_a}\simeq\frac{r_D^2z_a^2}{kKR^2},
\label{eq:probe-extremal-tip}
\ee
where $D=0$ for parallel planes and $D=k-1$ for round contours, and $K$ is given by (\ref{eq:extremal-lapse}). The algebraic approach of the turning point to the horizon leaves the leading equilibrium area (\ref{eq:probe-static-volume}) unchanged, and the same holds for the extensive part of the initial cap.

\subsubsection*{Growth in the initial extremal throat}

The early-time behavior is still given by (\ref{eq:probe-early}). In the case of weak quenches, the calculation of the growth in the initial extremal throat proceeds as in (\ref{eq:ee-throat-slope})--(\ref{eq:ee-throat-growth}), with the only change coming from the factor $\sqrt{k/(d-1)}$ in the slope at the shell. In the window $z_i\ll t\ll z_i/\kappa_f$ with $\sqrt{z_i t}\ll R$, this gives
\be
\begin{aligned}
\frac{\mathcal A_k(t)-\mathcal A_{k,i}}{\sigma_{k,i}A_\Sigma z_i}\simeq{}&
C_{k,\rm th}+\frac{\sqrt{2k}}{3}\mathcal B_i(t/z_i)^{3/2}
+\frac{\sqrt{2k}}{K}\mathcal C_i(t/z_i)^{1/2},
\end{aligned}
\label{eq:probe-throat-growth}
\ee
with the same coefficients of the shell jump (\ref{eq:ee-throat-jump}) and the same accuracy as in (\ref{eq:ee-throat-growth}). The characteristic powers $t^{3/2}$ for isoenergetic and energetic discharging and $\sqrt t$ for nonisentropic charging at fixed positive $\chi$ are therefore independent of the dimension of the surface. The correction (\ref{eq:ee-throat-corrected}) for nonisentropic charging generalizes in the same way, since the replacement $b(y)=(1-y)^{-2k}-1$ in (\ref{eq:throat-time-integral}) leaves the corrected time-depth relation (\ref{eq:throat-time-correction}) unchanged. The relative sizes of the two terms and the subleading logarithmic terms for isoenergetic and energetic discharging are as in the entanglement entropy calculation.

\subsubsection*{Growth velocities close to extremality}

In the macroscopic regime the same momentum construction (\ref{eq:probe-critical-curve}) applies to an initially extremal black hole, since the critical tubes are determined by the final geometry and the leading contribution of the initial cap is still given by its extensive area. The near-extremal limit is particularly simple in the momentum representation. Taking the joint limit specified by (\ref{eq:ext-c1-contrast}), we introduce $Q(P)=K(1-P)/(k\kappa_f)$, with $Q(\xi_k)\simeq Q_*$. In the vicinity of the final horizon, (\ref{eq:probe-transform}) gives
\be
J_k(P)\simeq\frac{\sqrt{2k}\,\kappa_f^{3/2}}{K}
\sqrt{u(P)[1-u(P)][Q(P)-u(P)]},
\label{eq:probe-ext-momentum}
\ee
where $u(P)$ is given by (\ref{eq:joint-velocity-2}) with $Q_*$ replaced by $Q(P)$. Comparing $J_k(\xi_k)$ with (\ref{eq:ext-ee-velocity}), we obtain
\be
v_k\simeq\sqrt{\frac{k}{d-1}}v_E,\qquad
\frac{v_{k,\rm rel}}{u_k}\simeq\frac{v_E}{(1-\xi)v_B}.
\label{eq:probe-ext-velocity}
\ee
Consequently, the dependence of the relative velocity on the type of quench obtained in (\ref{eq:joint-velocity}) is common to all the observables considered here. The difference between the velocities of the probes can be seen explicitly in the slope of (\ref{eq:probe-ext-momentum})
\be
-J_k'(P)\simeq\sqrt{\frac{\kappa_f}{2k}}\sqrt{1-2u(P)},
\label{eq:probe-ext-slope}
\ee
which at the equilibrium endpoint reproduces $u_k=\sqrt{\kappa_f/(2k)}$ from (\ref{eq:probe-contact}), coinciding with the butterfly velocity only for $k=d-1$.

Of importance for the saturation of the probes is that the critical curve in (\ref{eq:probe-ext-momentum}) is concave in the joint near-extremal limit, even for observables for which it can be convex or folded away from extremality. All parallel-plane probes therefore follow the delayed saturation mechanism (\ref{eq:probe-concave-hierarchy}). For round contours, the characteristic equation in (\ref{eq:probe-round-criterion}) becomes
\be
f(u(y))=f(u_*)y^{-D},\qquad
f(u)=\frac{u(1-u)}{\sqrt{1-2u}},
\label{eq:near-extremal-ball-profile}
\ee
with $u(y)=u(P(y))$ and $0\leq u(y)\leq u_*\leq1/3$. Since the ratio of $(1-2u)^{-1/2}-1$ to $f(u)$ is increasing on this interval, using (\ref{eq:probe-ext-slope}) in (\ref{eq:probe-round-criterion}) gives
\be
u_k C_k\leq-1+\frac{\sqrt{3}-1}{D-1}<0,\qquad D>1.
\label{eq:near-extremal-ball-criterion}
\ee
This agrees with the general result of Appendix~\ref{app:ball-sign}, while the circular Wilson loop exhibits the logarithmic behavior (\ref{eq:probe-circle-log}) characteristic of delayed saturation at a concave endpoint. With the same order of limits and scale separation as in the discussion of (\ref{eq:joint-velocity}), the contact and saturation times are of order $R/\sqrt{\kappa_f}$ at fixed $Q_*$. The corresponding memory loss regimes follow from the preceding saturation analysis, in particular from (\ref{eq:probe-round-memory}) for continuously saturating round contours.

\subsection{Nonlocal observables under isentropic charging}
\label{subsec:probe-C2}

We consider isentropic charging (\ref{eq:rnrn-case-C2}) with a common horizon $z_h$ as a limiting model for the evolution of nonlocal observables described by (\ref{eq:probe-functional}). The equality of the leading area densities $\sigma_{k,i}=\sigma_{k,f}=\sigma_{k,h}$ gives $\xi_k=1$ and, for a nonextremal final black hole, $v_k=J_k(1)=0$ according to (\ref{eq:probe-contact}). The volume contribution to the area of every neutral probe is constant in the momentum description, so the evolution of the observable is determined by the subleading area.

\subsubsection*{Equilibrium areas and early-time evolution}

The calculation leading to (\ref{eq:c2-edge}) generalizes directly to the functional (\ref{eq:probe-functional}), giving
\be
\mathcal A_{k,f}-\mathcal A_{k,i}=\sigma_{k,h} A_\Sigma z_h\int_0^1du\,
\frac{\sqrt{1-u^{2k}}}{u^k}
\left[\frac{1}{\sqrt{h_f(z_hu)}}-\frac{1}{\sqrt{h_i(z_hu)}}\right]+o(A_\Sigma).
\label{eq:probe-c2-edge}
\ee
The positive equilibrium difference, which remains finite also for an extremal final black hole, is of order unity for a geodesic and proportional to the contour length for a Wilson loop. The early-time evolution remains as in (\ref{eq:probe-early}), with the leading power $t^{d-k+1}$ characteristic of a nonzero change in the energy density.

\subsubsection*{Relaxation and saturation at nonzero final temperature}

The near-horizon calculation giving (\ref{eq:c2-footprint}) and (\ref{eq:c2-exp}) proceeds in the same way, with $\lambda_{k,f}^2=2\pi kT_f/z_h$ in the equation for $U$ and $V$ and with the same data at the shell. We obtain the time map of the initial footprint and the leading contact time
\be
 t=\frac{R-s_c}{u_k}+o(R),\qquad
 u_k=\sqrt{\frac{2\pi T_fz_h}{k}}=\sqrt{\frac{d-1}{k}}v_B,
 \label{eq:probe-c2-footprint}
\ee
while in the locally planar regime $(4\pi T_f)^{-1}\ll t\ll R/u_k$ the area deficit is given by
\be
\mathcal A_{k,f}-\mathcal A_k(t)\simeq A_\Sigma K_{k,if}e^{-4\pi T_ft}.
\label{eq:probe-c2-exp}
\ee
The decay exponent is common to all these observables, whereas the prefactor depends on the probe and the initial state. The same argument as for (\ref{eq:c2-macro-saturation}) gives the saturation time among regular returning exterior surfaces
\be
 t_{\rm sat}=\frac{R}{u_k}+o(R).
 \label{eq:probe-c2-sat}
\ee
The macroscopic saturation time depends on $k$ even though the microscopic relaxation exponent does not, and the same distinction between microscopic relaxation and macroscopic contact as in the entanglement entropy calculation applies.

\subsubsection*{Charging to extremality}

For an extremal final black hole the interval between the horizons closes and the endpoint velocity vanishes. The derivation of the algebraic relaxation (\ref{eq:ext-c2}) using the exact time momentum extends to (\ref{eq:probe-functional}) with $d-1\to k$ in (\ref{eq:ext-c2-nh-density}) and (\ref{eq:ext-c2-nh-radial}). In the same window $z_h/\kappa_i\ll t\ll R^2/z_h$, we find
\be
\mathcal A_{k,f}-\mathcal A_k(t)\simeq\sigma_{k,h} A_\Sigma z_h
\frac{2\sqrt{2k}\,B_0^{3/2}}{K}\sqrt{\frac{z_h}{t}},
\label{eq:probe-ext-c2}
\ee
where $B_0$ is given by (\ref{eq:ext-c2-2}). Using (\ref{eq:probe-extremal-tip}) in (\ref{eq:planar-contact}), the contact time (\ref{eq:extremal-contact-2}) generalizes to
\be
t_c\simeq\frac{k}{r_D^2}\frac{R^2}{z_h},
\label{eq:probe-ext-c2-contact}
\ee
so the dimension and shape of the extremal surface determine the coefficient of the quadratic contact law. The distinction between contact and actual saturation is the same as for the entanglement entropy at exact final extremality. For small nonzero final temperatures the algebraic deficit crosses over to (\ref{eq:probe-c2-exp}) on the scale $T_f^{-1}$, provided contact occurs later.

In both regimes of isentropic charging the deficit per unit area of the anchoring contour is independent of $R$ in the locally planar approximation, with the change from exponential to algebraic relaxation determined by the nature of the final horizon.

\FloatBarrier
\section{Equilibration of charged operators}
\label{sec:charged}

The holographic description of the nonlocal observables considered so far involves only the bulk metric, and we now extend the study of local equilibration to probes sensitive also to the bulk gauge field. This allows us to examine the effects of the change in the charge density on the dynamics beyond its contribution to the metric and to address the possibility of nonmonotonic evolution. We study the equal-time two-point function of a charged scalar operator
\be
 G_Q(t,R)=\langle \mathcal O_Q(t,R)\mathcal O_Q^\dagger(t,-R)\rangle .
 \label{eq:ch-correlator}
\ee
The bulk field dual to $\mathcal O_Q$ is a complex scalar $\Phi$ with dimensionless mass $M=m_{\mathcal O}L=\sqrt{\Delta(\Delta-d)}$ and real charge $Q$.

The worldline approximation for charged correlators was considered in \cite{Giordano:2015,Andrade:2014}. In this approach the geodesic functional $\mathcal A_1/L$ obtained from (\ref{eq:probe-functional}) at $k=1$ is generalized to $\int\dd l/L-i(Q/M)\int A$, so that a real physical charge leads to a variational problem in complexified bulk coordinates. In \cite{Giordano:2015} an auxiliary continuation of the probe charge was used to obtain real trajectories, while complex trajectories appear naturally in the charged worldline calculation of \cite{Andrade:2014}. For the time dependent problem the continuation and the selection of complex saddles introduce additional difficulties, familiar also from WKB calculations of neutral correlators \cite{Fidkowski:2004,Festuccia:2006}. Here we develop a description of the evolution of charged correlators based on the spatial screening spectrum and the subsequent propagation of the corresponding bulk scalar modes.

\subsection{Propagation of the charged scalar and early time evolution}
\label{subsec:charged-setup}

To calculate the boundary two-point function we use the BDHM prescription \cite{Banks:1998bdhm}
\be
 G_Q(t,R)=\lim_{z,z'\to0}
 \frac{\langle\Phi(t,z,R)\Phi^\dagger(t,z',-R)\rangle_{\rm bulk}}
 {(zz')^\Delta}.
 \label{eq:ch-bdhm}
\ee
The problem of determining the evolution of the boundary two-point function therefore reduces to the propagation of the bulk two-point function in the quench geometry.

We work in the probe limit, taking $G_N/L^{d-1}$ to zero at fixed $M,Q$ so that the backreaction of the scalar field and its gravitational and electromagnetic self-interactions can be neglected. In this limit the dynamics of the minimally coupled complex scalar in the prescribed metric (\ref{eq:bhbh-metric}) are governed by
\be
 (D_MD^M-m_{\mathcal O}^2)\Phi=0,\qquad D_M=\nabla_M-iQA_M.
 \label{eq:ch-kg}
\ee
In the ingoing coordinates we use the gauge $A_z=0$ in which the electric potential across the shell takes the form
\be
 A_v(v,z)=A_i(z)+\Theta(v)[A_f(z)-A_i(z)].
 \label{eq:ch-gauge}
\ee
Here $A_a(z)$ is the stationary potential (\ref{eq:rnrn-gauge}). We assume the initial thermal scalar state, no direct coupling of the scalar to the matter constituting the shell and normalizable evolution after the pulse, so that the initial bulk Wightman function on the null shell $v=0$ determines its subsequent evolution by characteristic propagation \cite{Balasubramanian:2013spectral,KeranenKleinert:2015}. The characteristic evolution at fixed spatial momentum and the subsequent boundary limit (\ref{eq:ch-bdhm}) define the correlator at all times in this approximation, with the time regimes discussed below arising from different approximations to this evolution.

\subsection*{Equilibrium correlators in the large-$R$ limit}

To determine the equilibrium two-point function at large spatial separation we consider its expansion in spatial momenta and Matsubara frequencies
\be
 G_{Q,a}(R)=T_a\sum_{l=-\infty}^{\infty}
 \int\frac{\dd^{d-1}k}{(2\pi)^{d-1}}e^{2ik_1R}
 \mathcal G_{Q,a}(i\Omega_l,\vec k),
 \qquad \Omega_l=2\pi l T_a .
 \label{eq:ch-thermal-fourier}
\ee
The large-distance asymptotics of (\ref{eq:ch-thermal-fourier}) are determined by the poles of $\mathcal G_{Q,a}(\omega,\vec k)$ in the complex momentum plane, which can be found from the solutions of the Klein--Gordon equation normalizable at the AdS boundary and regular at the horizon in the Euclidean geometry. In static coordinates we take a Fourier mode $\Phi=e^{-i\omega\tau_a+i\vec k\cdot\vec x}\phi(z)$, obtaining the radial equation
\be
 \partial_z\left(\frac{h_a}{z^{d-1}}\phi'\right)+
 \frac{1}{z^{d-1}}\left[\frac{(\omega+QA_a)^2}{h_a}
 -\vec k^{\,2}-\frac{M^2}{z^2}\right]\phi=0 .
 \label{eq:ch-static-kg}
\ee
Parametrizing the spatial poles by $\vec k^{\,2}=-p^2$, at zero frequency we obtain the self-adjoint eigenvalue problem
\be
 -\partial_z\left(\frac{h_a\phi'}{z^{d-1}}\right)+
 \frac{1}{z^{d-1}}\left(\frac{M^2}{z^2}-\frac{Q^2 A_a^2}{h_a}\right)\phi
 =\frac{p^2}{z^{d-1}}\phi .
 \label{eq:ch-screening}
\ee
We denote the lowest eigenvalue of (\ref{eq:ch-screening}) by $p_a^2$, which admits the variational representation
\be
 p_a^2=\inf_\phi
 \frac{\displaystyle\int_0^{z_a}\frac{\dd z}{z^{d-1}}
 \left[h_a|\phi'|^2+
 \left(\frac{M^2}{z^2}-\frac{Q^2A_a^2}{h_a}\right)|\phi|^2\right]}
 {\displaystyle\int_0^{z_a}\frac{\dd z}{z^{d-1}}|\phi|^2}.
 \label{eq:ch-screening-rayleigh}
\ee
At $Q=0$ the lowest eigenvalue is positive and decreases with increasing $|Q|$ at fixed mass and background geometry. The value of the charge at which $p_a^2$ first vanishes determines the appearance of a static normalizable mode at zero spatial momentum, corresponding to the onset of an instability towards the formation of a charged scalar condensate \cite{Hartnoll:2008sc,Maeda:2009sc}. We restrict our consideration to the domain of parameters with $p_i^2>0$ and $p_f^2>0$, in which both nonextremal backgrounds are stable with respect to such an instability.

Let us now consider the contribution of nonzero Matsubara frequencies to (\ref{eq:ch-thermal-fourier}). At $\omega=i\Omega_l$ the effective potential in (\ref{eq:ch-screening}) acquires the additional contribution $(\Omega_l^2-2i\Omega_l QA_a)/h_a$, so the eigenvalues $p^2$ in general become complex. Multiplying the radial equation by $\phi^*$ and integrating over $z$, with the use of (\ref{eq:ch-screening-rayleigh}) and $0<h_a\leq1$ outside the horizon we obtain
\be
 \operatorname{Re}(p^2)\geq p_a^2+\Omega_l^2 .
 \label{eq:ch-matsubara-bound}
\ee
For the poles with $\operatorname{Re}p>0$ this gives $\operatorname{Re}p\geq\sqrt{p_a^2+\Omega_l^2}$, so that all nonzero Matsubara frequencies correspond to poles lying further away from the real spatial momentum axis than the lowest static pole. We take the large-$R$ limit at fixed $M,Q$ and positive temperatures, requiring $Rp_a\gg1$ and $R\delta p_a\gg1$, where $\delta p_a$ is the gap in the real part of the screening momenta above $p_a$. In this limit the contributions of nonzero Matsubara frequencies and higher static modes are exponentially suppressed. The leading large-distance behavior of (\ref{eq:ch-thermal-fourier}) is therefore determined entirely by the lowest static pole and takes the form
\be
 G_{Q,a}(R)\simeq C_a R^{-(d-2)/2} e^{-2p_a R},\qquad a=i,f ,
 \label{eq:ch-equilibrium}
\ee
where $C_a$ depends on the residue of the pole and the normalization of the operator.

Let us now consider the screening momenta in the regime of heavy charged operators, taking the large-mass limit at fixed real $\lambda=Q/M$ so that the mass term and the contribution of the gauge field to the effective radial potential are of the same order. A sufficient hierarchy for the semiclassical approximation within the probe regime is $1\ll M\ll (L^{d-1}/G_N)^{1/2}$ and $g|Q|\ll (L^{d-1}/G_N)^{1/2}$. From (\ref{eq:ch-screening-rayleigh}) in this limit we obtain
\be
 \frac{p_a^2}{M^2}\longrightarrow
 \min_{0<z\leq z_a}\left[{\frac{1}{z^2}}-\lambda^2\frac{A_a(z)^2}{h_a(z)}\right].
 \label{eq:ch-screening-wkb}
\ee
The minimum of the effective potential gives a lower bound on $p_a^2/M^2$, which is approached at large $M$ by wave functions localized in the vicinity of the minimum. In particular, the stability condition in the semiclassical limit takes the form
\be
 \lambda^2<\inf_{0<z<z_a}\frac{h_a(z)}{z^2A_a(z)^2},
 \qquad a=i,f ,
 \label{eq:ch-screening-stability}
\ee
which is also a sufficient condition for the positivity of $p_a^2$ at finite $M$. For a nonextremal black hole and sufficiently small $|\lambda|$ the minimum in (\ref{eq:ch-screening-wkb}) is located at the outer horizon, provided
\be
 \lambda^2<\inf_{0<z<z_a}
 \frac{h_a(z)(z^{-2}-z_a^{-2})}{A_a(z)^2}.
 \label{eq:ch-screening-bound}
\ee
For $A_a=0$ both conditions are satisfied automatically. In the domain (\ref{eq:ch-screening-bound}) we have $p_a/M\simeq z_a^{-1}$ and (\ref{eq:ch-equilibrium}) reproduces the leading large-distance geodesic result (\ref{eq:probe-static-volume}). With increasing $|\lambda|$ the minimum of the effective potential can move away from the horizon towards the exterior of the black hole, leading to a dependence of the leading screening exponent on the charge of the operator. As the boundary of the stability domain is approached, the correlation length $p_a^{-1}$ diverges.

At fixed horizon units the quadratic form in (\ref{eq:ch-screening}) increases as $\alpha_a$ decreases, since $h_a$ increases and $A_a^2/h_a$ decreases. For isoenergetic and energetic discharging one has $\alpha_f\leq\alpha_i$ and $z_f<z_i$, so that $p_f>p_i$. For nonisentropic charging the change of horizon position competes with the modification of the screening potential and either ordering of the two momenta is possible. In what follows we keep $p_i$ and $p_f$ general.

\subsection*{Early-time evolution}

Let us now consider the evolution of the charged correlator, introducing the quantity
\be
 \mathcal I(t,R)=-\frac1M\log\left|\frac{G_Q(t,R)}{G_{Q,i}(R)}\right| ,
 \label{eq:ch-response}
\ee
which in the neutral large-mass limit reduces to the difference of the geodesic lengths $\mathcal I(t,R)\simeq(\mathcal A_1(t)-\mathcal A_{1,i})/L$. We first study the regime $t\ll\min(R,z_i,z_f)$ at fixed $M,Q$ and fixed thermodynamic parameters. With the large-$R$ limit taken as in (\ref{eq:ch-equilibrium}), the leading spatial dependence of the initial two-point data on the shell is determined by the lowest static pole. Since the quench preserves spatial translation invariance, the evolution of this contribution is described by (\ref{eq:ch-kg}) at fixed imaginary momentum $ip_i$. Substituting $\Phi=e^{-p_i x_1}z^\Delta Y(v,z)$ into (\ref{eq:ch-kg}), we obtain the equation in the final geometry
\be
 \begin{split}
 (2z\partial_z+N_\Delta)\partial_vY={}&zh_fY''+
 (N_\Delta h_f+zh_f'+2izQA_f)Y'\\
 &+\left[\Delta h_f'+\frac{M^2(h_f-1)}z
 +iQ(N_\Delta A_f+zA_f')+p_i^2z\right]Y ,
 \end{split}
 \label{eq:ch-characteristic}
\ee
where $N_\Delta=2\Delta-d+1$. The equation describes propagation at the selected spatial momentum for arbitrary $v>0$, whereas the restriction to this single momentum in the calculation of the correlator is justified in the early-time regime by the large spatial separation. The initial condition $Y(0,z)=Y_i(z)$ is obtained from the regular static solution of (\ref{eq:ch-screening}) in the initial geometry by transforming to the ingoing coordinates and the gauge $A_z=0$. In particular, with the normalization $Y_i(0)=1$ we have $Y_i(z)=1-iQ\mu_i z+O(z^2)$. Since the characteristic solutions for opposite charges at the static pole are complex conjugate to each other, from (\ref{eq:ch-bdhm}) the leading contribution to the boundary correlator at small times and large $R$ is given by
\be
 \frac{G_Q(t,R)}{G_{Q,i}(R)}\simeq |Y(t,0)|^2 .
 \label{eq:ch-early-propagation}
\ee

Taking the small-time limit at fixed $M,Q$ after retaining the leading large-$R$ contribution, we expand the solution of (\ref{eq:ch-characteristic}) as $Y(v,z)=\sum_{l,j\geq0}Y_{lj}v^lz^j$, with the coefficients $Y_{0j}$ determined by the initial static solution. The coefficient of $v^lz^j$ on the left-hand side of (\ref{eq:ch-characteristic}) is $(l+1)(2j+N_\Delta)Y_{l+1,j}$, while the pure AdS radial derivative on the right-hand side gives $(j+1)(j+N_\Delta)Y_{l,j+1}$ and the remaining contributions are determined by the lower radial coefficients. The change in the constant part of the electric potential introduces an overall phase in $Y(t,0)$, while the first contribution associated with the change in the electric field appears at order $t^{d-1}$ and is imaginary. At order $t^d$ both the change in the metric and the interference of the electric contribution with the initial radial phase enter the modulus of the correlator, giving
\be
 \mathcal I(t,R)=\frac{2c_\Delta}{M}
 \left[\Delta^2(m_f-m_i)-gQ^2\sqrt{2(d-1)(d-2)}
 \mu_i(q_f-q_i)\right]t^d+o(t^d),
 \label{eq:ch-early-exact}
\ee
where
\be
 c_\Delta=\frac{\prod_{j=0}^{d-2}(N_\Delta+j)}
 {d\prod_{j=0}^{d-1}(N_\Delta+2j)} .
\ee
Subsequently taking the large-$M$ limit of the early-time coefficient at fixed $\lambda$, we obtain
\be
 \mathcal I(t,R)\simeq\frac{t^d}{d}
 \left[m_f-m_i-\lambda^2g\sqrt{2(d-1)(d-2)}
 \mu_i(q_f-q_i)\right].
 \label{eq:ch-early}
\ee

For isoenergetic discharging with nonzero operator charge and nonvanishing initial electric potential, the interaction of the charged scalar with the gauge field generically changes the leading power of the early-time evolution from $t^{2d-2}$ for the neutral correlator in (\ref{eq:probe-early}) in the semiclassical limit to $t^d$. For energetic discharging the power of the early-time evolution remains unchanged, with the decrease in the charge density giving an additional contribution to the growth of $\mathcal I$, while at constant charge density the leading large-mass result is independent of the charge of the operator.

For nonisentropic charging with no charge reversal the contribution of the gauge field has the opposite sign to that of the metric, and for sufficiently large $|Q|$ the modulus of the correlator can initially increase. The condition for such behavior follows from (\ref{eq:ch-early-exact}), with the allowed values of the charge restricted by the stability of the initial and final geometries and the quench itself satisfying (\ref{eq:c1-full-depth}). For quenches accompanied by charge reversal the electric contribution depends on the signed difference $q_f-q_i$.

\subsection{Momentum curve and the intermediate regime}
\label{subsec:charged-momentum}

To extend the calculation beyond the small-time expansion of (\ref{eq:ch-characteristic}), we consider the propagation of the higher initial spatial modes together with the lowest static mode, keeping $M,Q$ fixed. According to the discussion following (\ref{eq:ch-thermal-fourier}), for each Matsubara frequency the spatial poles are determined by the normalizable solutions of (\ref{eq:ch-static-kg}) regular in the Euclidean geometry. Denoting by $s$ the pair of indices specifying the Matsubara frequency and the radial excitation, we can express the pole contributions to the spatial Fourier transform of the initial bulk two-point function on the shell as
\be
\mathcal C_i(\vec k;z,z')\simeq
\sum_s\frac{c_s\phi_{Q,s}(z)\phi_{-Q,s}(z')}
{\vec k^{\,2}+p_{i,s}^2},
\label{eq:ch-initial-covariance}
\ee
where $\phi_{\pm Q,s}$ are the radial profiles of the corresponding stationary solutions expressed in the ingoing coordinates and the gauge (\ref{eq:ch-gauge}), while the coefficients $c_s$ are determined by the residues of the poles. Equation (\ref{eq:ch-initial-covariance}) retains the pole part of the initial covariance. Since spatial translation invariance is preserved by the quench, each of these contributions evolves independently according to (\ref{eq:ch-characteristic}) with $p_i$ replaced by $p_{i,s}$ and with the initial conditions determined by the corresponding radial profiles in (\ref{eq:ch-initial-covariance}). We denote the characteristic solutions for the two charges by $Y_{\pm Q,s}(v,z)$, choosing the normalization $Y_{\pm Q,s}(0,0)=1$. At large $R$ and before the overlap of the causal domains of the two insertions at $t=R$, the contributions of these poles are obtained by performing the spatial Fourier transform and taking the boundary limit (\ref{eq:ch-bdhm})
\be
G_Q(t,R)\simeq
\frac{1}{R^{(d-2)/2}}
\sum_s C_{i,s}e^{-2p_{i,s}R}
Y_{Q,s}(t,0)Y_{-Q,s}(t,0),
\label{eq:ch-poles}
\ee
where the coefficients $C_{i,s}$ account for the residues and the normalization of the initial radial profiles and are independent of $t$ and $R$ at leading order, with complex screening momenta entering together with their conjugate contributions. At $t=0$ the term with the lowest screening momentum reproduces (\ref{eq:ch-equilibrium}), while retaining its time dependence gives (\ref{eq:ch-early-propagation}). The pole representation (\ref{eq:ch-poles}) does not rely on an expansion in small $t/z_a$, and it applies when the contributions from the initial spatial poles dominate the Fourier integral. This is the regime of large $R$ at fixed $t$, and its extension to times of order $R$ within $t<R$ requires the remaining contour contributions to be negligible. Causal overlap at $t=R$ limits the use of this representation as a general approximation to the full correlator, although an individual pole contribution can remain important at later times.

For each fixed momentum we can also expand the characteristic solution at times large compared with its prompt transient scales in terms of the quasinormal modes of the final geometry \cite{Balasubramanian:2013spectral,KeranenKleinert:2015}
\be
Y_{Q,s}(t,0)\simeq
\sum_n a_{n,Q;s}e^{-i\omega_{n,Q}(ip_{i,s})t},
\label{eq:ch-temporal-expansion}
\ee
where the frequencies are determined by the ingoing and normalizable boundary conditions for (\ref{eq:ch-static-kg}) in the final geometry, and the coefficients $a_{n,Q;s}$ depend on the initial radial profiles. The temporal expansion (\ref{eq:ch-temporal-expansion}) is a late-time approximation at fixed momentum, independently of whether that momentum belongs to the initial screening spectrum. Its use in (\ref{eq:ch-poles}) involves both approximations. The spatial momenta are inherited from the screening spectrum of the initial state, while the temporal frequencies are determined by the quasinormal spectrum of the final state. For imaginary spatial momentum $k=ip$ with real $p$, the quasinormal frequencies of the scalar fields with opposite charges satisfy $\omega_{-Q}(ip)=-\omega_Q(ip)^*$, and the time dependence associated with a pair of such frequencies is determined entirely by their imaginary parts. For a given branch of the quasinormal spectrum we introduce the momentum curve
\be
j_f(p)=-\operatorname{Im}\omega_f(ip).
\label{eq:ch-curve}
\ee
The contribution of an initial spatial mode with real screening momentum $p_{i,s}$ and a corresponding pair of conjugate temporal modes to (\ref{eq:ch-poles}) then takes the form
\be
G_{Q,s}(t,R)\simeq
\frac{\widetilde C_{i,s}}{R^{(d-2)/2}}
\exp\left[-2p_{i,s}R-2j_f(p_{i,s})t\right],
\label{eq:ch-momentum-correlator}
\ee
where $\widetilde C_{i,s}$ is determined by the spatial pole residue and the projections onto the corresponding pair of quasinormal modes and is independent of $t$ and $R$ at the order considered. This is the contribution of the pair at late times and large separation, and additional temporal or spatial modes may have to be included to determine the correlator.

To establish the relation between the curve (\ref{eq:ch-curve}) and the critical momentum curve $J_k(P)$ introduced in (\ref{eq:probe-critical-curve}), we return to the large-$M$ limit at fixed $\lambda=Q/M$. This approximation to the radial spectrum is independent of the time regime in which a particular spectral branch dominates the evolution of the correlator. Introducing the mass-normalized spatial momentum $P=p/M$ and the complex temporal momentum $\mathcal J=i\omega/M$, from the eikonal representation of the radial wave function $\phi(z)=B(z)e^{iMS(z)}$ in (\ref{eq:ch-static-kg}) we obtain the Hamilton--Jacobi equation
\be
h_f(z)^2\Pi_z^2+
(\mathcal J+i\lambda A_f(z))^2+
h_f(z)(z^{-2}-P^2)=0,
\label{eq:ch-eikonal-radial}
\ee
where $\Pi_z=S'(z)$ is the radial momentum. As in the momentum description of the extremal surfaces, we consider configurations stationary in the radial direction, for which $\Pi_z=0$. The relation between the spatial and temporal momenta at a given radial position then takes the form
\be
\mathcal J_\lambda(z,P)=
-i\lambda A_f(z)\pm\sqrt{-h_f(z)(z^{-2}-P^2)},
\label{eq:ch-eikonal}
\ee
where the sign of the square root specifies the local branch of this relation. Equation (\ref{eq:ch-eikonal}) generalizes the momentum relation (\ref{eq:probe-transform}) to the case of a charged probe, with the additional contribution to the temporal momentum associated with its interaction with the gauge field. The stationary radial configurations are determined by the radial Hamilton equation at fixed spatial momentum, giving
\be
\left.\partial_z\mathcal J_\lambda(z,P)\right|_{z=z_*(P)}=0,
\qquad
\mathcal J_{\lambda,*}(P)=\mathcal J_\lambda(z_*(P),P).
\label{eq:ch-eikonal-critical}
\ee
For a branch of the quasinormal spectrum governed in the semiclassical limit by such a configuration, the momentum curve (\ref{eq:ch-curve}) is given to leading order in $M$ by
\be
j_f(p)\simeq M\operatorname{Re}\mathcal J_{\lambda,*}(p/M).
\ee
In the neutral limit the temporal momentum on the decaying interior branch becomes real, and upon introducing the dimensionless radial coordinate $\zeta=z/z_f$ we recover the momentum relation (\ref{eq:probe-transform}) and its radial stationarity condition (\ref{eq:probe-momentum-radial}) for $k=1$, giving
\be
\frac{z_f}{M}j_f(p)
\simeq J_1\left(\frac{z_fp}{M}\right).
\ee
The momentum curve governing the propagation of the heavy neutral scalar is therefore related to precisely the same family of stationary radial configurations that determines the macroscopic evolution of the geodesic length. For nonzero $\lambda$ both the temporal momentum and the stationary radial position can become complex, reflecting the additional structure of the spectral problem for charged operators. Moreover, for modes localized in the exterior of the black hole the damping can be determined by tunneling effects beyond the leading eikonal approximation \cite{Festuccia:2009}. In the following we determine the momentum curves directly from the quasinormal spectrum of the charged scalar in the final geometry, which also allows us to study the evolution of correlators at finite $M$.

Let us now establish the time regime in which (\ref{eq:ch-momentum-correlator}) with the lowest initial screening momentum gives the leading contribution to the correlator. At fixed nonextremal parameters the spatial suppression of a higher initial mode is given by $\exp[-2R(\operatorname{Re}p_{i,s}-p_i)]$, while the contribution of the temporal evolution to the exponent is of order $t$ for each fixed mode. For $R\delta p_i\gg1$ and sufficiently small $t/R$, the spatial suppression dominates the possible differences in temporal damping among the contributing modes. On the other hand, (\ref{eq:ch-temporal-expansion}) at $ip_i$ reduces to an isolated least-damped pair with nonzero projections once the other temporal contributions have become subleading. If $\delta j_i>0$ denotes the difference in damping rates between the selected mode and the next contributing mode at $ip_i$, a sufficient temporal separation for this reduction is $t\delta j_i\gg1$ after the prompt transient and with the relative projections taken into account. Denoting the time scale required for this temporal mode selection by $\tau_{\rm rel}$, we thus consider the intermediate regime $\tau_{\rm rel}\ll t\ll R$ at fixed $M,Q$ and background parameters, provided the spectral contributions satisfy these separation conditions. From (\ref{eq:ch-momentum-correlator}) we then find
\be
G_Q(t,R)\simeq
\frac{\widetilde C_i}{R^{(d-2)/2}}
\exp[-2p_iR-2j_f(p_i)t].
\label{eq:ch-intermediate-correlator}
\ee
Using (\ref{eq:ch-equilibrium}) and (\ref{eq:ch-response}), and omitting the additive contribution associated with the microscopic transient, we obtain the linear regime of evolution
\be
\mathcal I(t,R)\simeq\frac{2j_f(p_i)}{M}t.
\label{eq:ch-linear}
\ee
The emergence of the linear regime in the propagation of the charged scalar admits an interpretation analogous to that of the parallel-plane observables. The final state determines the momentum curve, while the initial state selects a point on it through its lowest screening momentum, which here plays the role of the initial momentum $\xi_k$ of the extremal surface up to the corresponding normalization. For as long as the evolution is governed by this spatial mode and the corresponding branch of the quasinormal spectrum, the selected momentum remains unchanged and the logarithm of the correlator evolves linearly independently of the separation of the operators. At times comparable to $R$ the spatial suppression of higher initial modes can be compensated by their slower temporal decay, and the Fourier integral can also become dominated by momenta different from the initial screening poles.

\begin{figure}[t]
 \centering\includegraphics[width=0.94\textwidth]{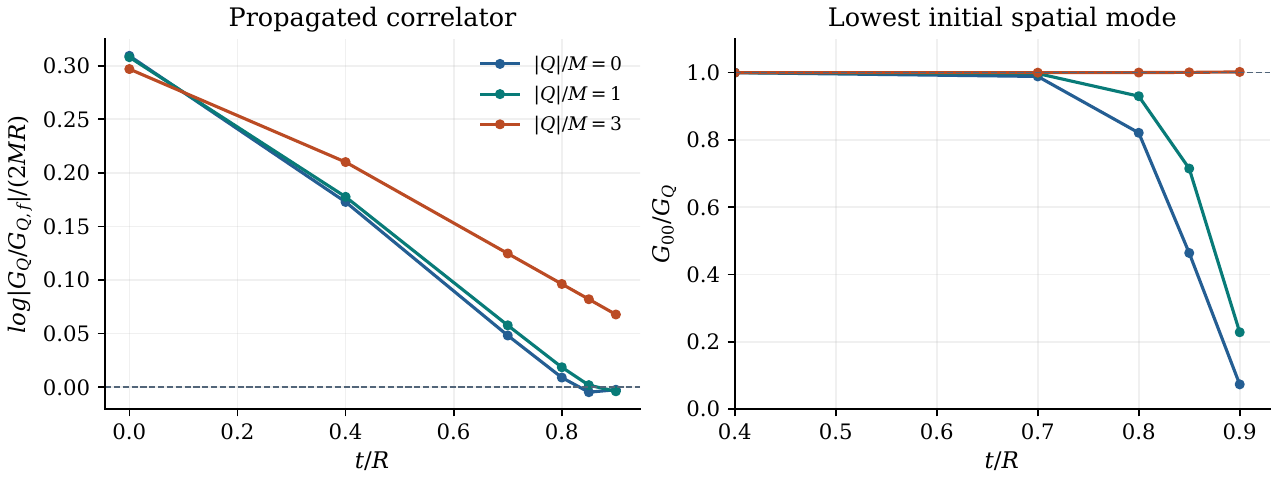}
 \caption{Characteristic propagation for nonisentropic charging in $d=3$, $g=1/2$, $M=4$, $q_i=0.5$, $q_f=0.8$, $z_i=1$ and $z_f=0.8$, at $R=10$. The left panel shows the correlator obtained by summing the resolved initial thermal modes and the right panel shows the relative contribution of the lowest static mode $G_{00}$. The points are computed for $t<R$, with connecting lines as guides.}
 \label{fig:ch-spectral-modes}
\end{figure}

In Fig.~\ref{fig:ch-spectral-modes} we illustrate the evolution of the charged correlator and the relative contribution of the lowest initial screening mode for several values of $|Q|/M$. While the dominance of this mode accounts for the appearance of the linear regime, the range of its dominance depends considerably on the charge of the operator. In particular, for the neutral and weakly charged operators the contribution of higher spatial modes becomes appreciable as $t$ approaches $R$. For the strongly charged operators the dominance of the lowest spatial mode can persist throughout the displayed interval, independently of whether a single final temporal mode already dominates. The existence of the linear regime requires a separation between the spatial and temporal scales specified above, and the approximation is nonuniform in limits in which either of the spectral gaps becomes small.

\subsection*{Growth coefficients and characteristic velocities}

The momentum curve (\ref{eq:ch-curve}) allows us to introduce the analogues of the characteristic velocities. In particular, the value of the curve and its derivative at the initial screening momentum determine the dimensionless coefficient of linear growth and the initial tangent velocity
\be
v_Q=\frac{z_f}{M}j_f(p_i),\qquad
w_*=-j_f'(p_i).
\label{eq:ch-growth-velocities}
\ee
For a branch of the momentum curve connected to the lowest static mode of the final geometry we have $j_f(p_f)=0$, which also allows us to introduce the relative velocity and the endpoint velocity
\be
v_{Q,\rm rel}=\frac{j_f(p_i)}{p_f-p_i},\qquad
u_f=-j_f'(p_f).
\label{eq:ch-relative-velocity}
\ee
As in the tangent and secant construction (\ref{eq:probe-relative}), the relative velocity is determined by the slope of the secant joining the initial momentum and the equilibrium point, while the other two velocities characterize the tangents at the endpoints of this interval. In particular, for $p_i<p_f$ and a smooth strictly concave or strictly convex curve on $[p_i,p_f]$ the relative ordering of these velocities is given by (\ref{eq:probe-velocity-order}). These velocities characterize the selected spectral branch, while their use in determining saturation requires the momentum selection in the Fourier integral.

The endpoint velocity can be obtained directly from the static radial wave function of the final geometry without calculating the quasinormal spectrum over a range of spatial momenta. Denoting by $\phi_f$ the real normalizable solution of (\ref{eq:ch-screening}) corresponding to $p_f$, we introduce the quantities
\be
I_f=\int_0^{z_f}\frac{\phi_f^2}{z^{d-1}}\dd z,\qquad
B_f=\int_0^{z_f}\frac{A_f\phi_f^2}{z^{d-1}h_f}\dd z,\qquad
H_f=\frac{\phi_f(z_f)^2}{z_f^{d-1}}.
\ee
Expanding the radial equation (\ref{eq:ch-static-kg}) about $p=p_f$ and $\omega=0$ and projecting it onto $\phi_f$, with the ingoing condition at the horizon giving the boundary contribution $i\omega H_f$, we obtain
\be
\omega_f(ip)=\frac{(p_f^2-p^2)I_f}{2QB_f+iH_f}
+O((p-p_f)^2).
\label{eq:ch-endpoint-omega}
\ee
Using (\ref{eq:ch-curve}), we find the endpoint velocity
\be
u_f=-j_f'(p_f)=
\frac{2p_f I_fH_f}{4Q^2B_f^2+H_f^2}.
\label{eq:ch-endpoint-slope}
\ee
For quenches characterized by a small difference of the equilibrium screening momenta on a regular simple branch connected to $p_f$, the coefficient of (\ref{eq:ch-linear}) in the intermediate regime $\tau_{\rm rel}\ll t\ll R$ can therefore be expanded as
\be
\mathcal I(t,R)\simeq\frac{2t}{M}\left[
u_f(p_f-p_i)+\frac{j_f''(p_f)}{2}(p_f-p_i)^2+\cdots
\right].
\label{eq:ch-weak-growth}
\ee
The corresponding expansion of the relative velocity in (\ref{eq:ch-relative-velocity}) gives
\be
v_{Q,\rm rel}=u_f+\frac{j_f''(p_f)}{2}(p_f-p_i)
+O((p_f-p_i)^2),
\ee
which is analogous to (\ref{eq:probe-weak-relative}). In particular, in the limit of vanishing screening contrast on a regular branch all three characteristic velocities entering the tangent and secant construction approach $u_f$.

Independently of the time interval over which the linear regime is realized, in the large-$M$ limit the endpoint velocity can also be obtained from the semiclassical momentum relation (\ref{eq:ch-eikonal}). Provided that the minimum in (\ref{eq:ch-screening-wkb}) for the final state is attained at the horizon, we have $p_f/M\simeq1/z_f$, and the endpoint of the momentum curve corresponds to the stationary radial configuration approaching the final horizon. Introducing $\kappa_f=4\pi T_fz_f$ and $E_f=-z_f^2A_f'(z_f)$, and writing $\zeta=1+x$ and $z_fP=1-\delta$, the expansion of (\ref{eq:ch-eikonal}) in the vicinity of this endpoint gives
\be
z_f\mathcal J_\lambda\simeq
i\lambda E_f x+\sqrt{2\kappa_f x(\delta-x)}.
\ee
Using the radial stationarity condition (\ref{eq:ch-eikonal-critical}), we obtain on the branch connected to the neutral interior configuration
\be
z_f\mathcal J_{\lambda,*}(P)\simeq
\frac{\delta}{2}\left(
i\lambda E_f+\sqrt{2\kappa_f-\lambda^2E_f^2}
\right).
\ee
Taking the real part and using the definition of the endpoint velocity, we find
\be
u_f\simeq\sqrt{\frac{\kappa_f}{2}-\frac{\lambda^2E_f^2}{4}},
\label{eq:ch-wkb-velocity}
\ee
where the electric field at the horizon is given by $E_f=g\sqrt{2(d-1)(d-2)}\,q_fz_f^{d-1}$. This expression holds on the regular horizon branch with a positive radicand and provided that the horizon screening condition (\ref{eq:ch-screening-bound}) is satisfied. In the neutral limit we recover the endpoint velocity $u_1=\sqrt{d-1}\,v_B$ obtained in (\ref{eq:probe-contact}). The interaction of the charged scalar with the gauge field decreases the endpoint velocity. For sufficiently large values of the charge the screening wave function can become localized in the exterior away from the horizon, in which case the ratio $H_f/I_f$ in (\ref{eq:ch-endpoint-slope}) can become parametrically small, giving rise to a much slower evolution of the correlator. The characteristic velocities of the charged correlator therefore depend on the properties of the operator in addition to the thermodynamic parameters of the state.

Let us now consider the sign of the linear growth coefficient for different preparations of the initial state. For imaginary spatial momenta $ip$ with $0\leq p<p_f$ the quadratic form associated with (\ref{eq:ch-screening}) after subtracting $p^2$ is strictly positive. Assuming that there exists an ingoing normalizable solution with $\operatorname{Im}\omega>0$, its radial wave function in static coordinates vanishes at the horizon, and after multiplying (\ref{eq:ch-static-kg}) by $\phi^*$ and integrating over $z$ we obtain
\be
\int_0^{z_f}\frac{\dd z}{z^{d-1}}
\left[
h_f|\phi'|^2+
\left(\frac{M^2}{z^2}-\frac{Q^2A_f^2}{h_f}-p^2\right)|\phi|^2
\right]
=
\int_0^{z_f}\frac{\dd z}{z^{d-1}h_f}
(\omega^2+2\omega QA_f)|\phi|^2.
\ee
Since the left-hand side is real and strictly positive, from the imaginary part of this relation we have $\operatorname{Re}\omega=-Q\langle A_f\rangle_\phi$, where the average is taken with the positive radial measure $|\phi|^2/(z^{d-1}h_f)$. Using this relation in the real part of the right-hand side gives
\be
-|\omega|^2\int_0^{z_f}\frac{|\phi|^2}{z^{d-1}h_f}\dd z<0,
\ee
which contradicts the positivity of the left-hand side. Furthermore, a real nonzero frequency is excluded by the ingoing flux at the horizon, while the positivity of the quadratic form excludes a static solution at $p<p_f$. We therefore have
\be
j_f(p)>0,\qquad 0\leq p<p_f,
\ee
for every finite quasinormal frequency in the nonextremal final geometry, independently of the preparation of the initial state. According to (\ref{eq:ch-linear}), the ordering $p_i<p_f$ ensures the growth of $\mathcal I$ during the intermediate regime, while for $p_i>p_f$ the positivity argument ceases to apply and a decrease of $\mathcal I$ becomes possible.

\begin{figure}[t]
 \centering\includegraphics[width=0.95\textwidth]{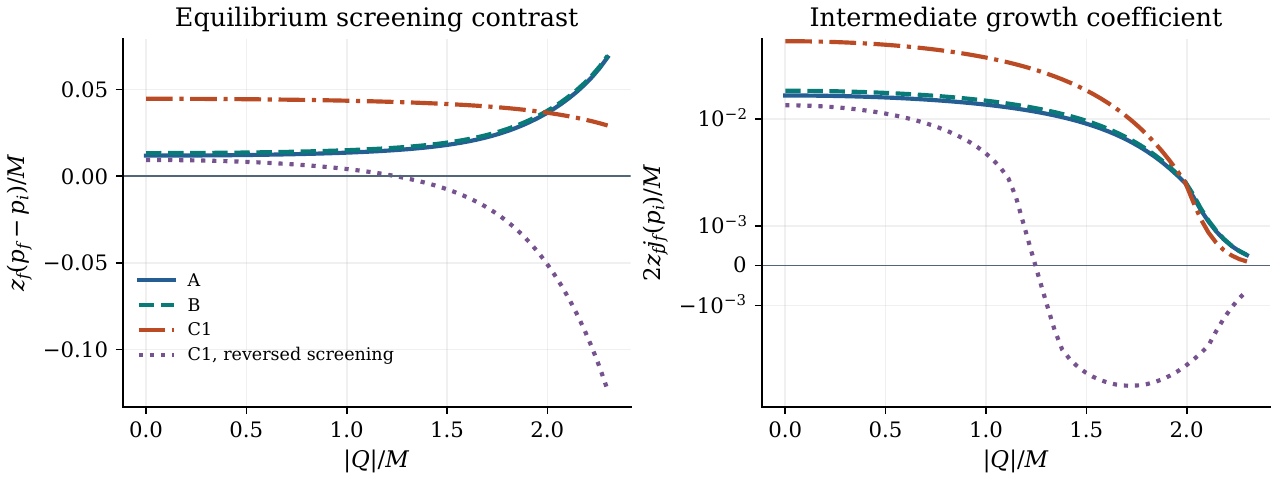}
 \caption{Screening contrast and linear growth coefficient for $d=3$, $g=1/2$, $M=8$, $\alpha_f=1.8$ and $z_f=1$. The preparations corresponding to isoenergetic discharging (A) and energetic discharging (B) have $\alpha_i=1.87$ with $z_f/z_i=(2.8/2.87)^{1/3}$ and $(1.8/1.87)^{1/4}$, respectively. The two examples of nonisentropic charging (C1) have $(\alpha_i,z_f/z_i)=(1.8,0.96)$ and $(1.6,0.985)$, with $z_{\rm NEC}/z_i=1.14254$ and $1.05671$. Both backgrounds are in the stable screening domain throughout the displayed range. The right panel uses a symmetric logarithmic vertical scale.}
 \label{fig:ch-charge-scan}
\end{figure}

In Fig.~\ref{fig:ch-charge-scan} we illustrate the dependence of the difference of the equilibrium screening momenta and the coefficient of linear growth on the charge of the operator for representative quenches, with the momentum curves calculated directly from the radial spectrum at finite $M$. For isoenergetic and energetic discharging the ordering $p_f>p_i$ is maintained, as follows from the discussion of the equilibrium correlators, while the growth coefficients decrease considerably with increasing $|Q|/M$. For nonisentropic charging the modification of the screening spectrum by the electric field can also change the ordering of the initial and final screening momenta, allowing for a decrease of $\mathcal I$ during the intermediate regime. The appearance of a negative $j_f(p_i)$ at imaginary spatial momentum in this case is compatible with the stability of the final state at real momentum. Comparing these results with the early-time evolution in (\ref{eq:ch-early-exact}), we see that the interaction of the scalar with the gauge field can affect the two regimes in different ways, leading to the possibility of nonmonotonic evolution of the charged correlator. In the following we consider how the subsequent evolution towards equilibrium is determined by the shape of the momentum curve and the competition between the spatial and temporal modes.

\subsection{Saturation and spectral competition}
\label{subsec:charged-saturation}

To study the evolution on the scale of the separation of the operators, we take $R\to\infty$ at fixed $\theta=t/R$ and at fixed $M,Q$ and nonextremal background parameters with positive screening momenta. In terms of the response (\ref{eq:ch-response}) the macroscopic evolution is determined by the exponent
\be
 \mathcal F(\theta)=-\lim_{R\to\infty}
 \frac{\log|G_Q(\theta R,R)|}{2R},\qquad \theta=\frac{t}{R}.
 \label{eq:ch-rate-function}
\ee
We have $\mathcal F(0)=p_i$, and (\ref{eq:ch-equilibrium}) gives $\mathcal I(\theta R,R)=2R[\mathcal F(\theta)-p_i]/M+o(R)$. We define saturation at this order by $\mathcal F(\theta)=p_f$ for all $\theta>t_{\rm sat}/R$, since the equality of the correlator to its equilibrium value at a single time is in general insufficient to establish its approach to equilibrium.

While (\ref{eq:ch-poles}) describes the contributions of the initial spatial poles, at macroscopic times the Fourier integral can also receive leading contributions from saddles at momenta which were absent from the initial screening spectrum. The expansion in final quasinormal modes (\ref{eq:ch-temporal-expansion}) can still be used at fixed spatial momentum after the prompt transient, and we now perform this expansion at general $\vec k$, keeping the spatial Fourier integral. It is convenient to subtract the scalar two-point function of the final stationary geometry already on the shell. Denoting its Fourier transform on the shell by $\mathcal C_f(\vec k;z,z')$, the difference $G_Q(t,R)-G_{Q,f}(R)$ is obtained by characteristic propagation of $\mathcal C_i-\mathcal C_f$ followed by the boundary limit (\ref{eq:ch-bdhm}). This subtraction is valid at arbitrary times in the probe limit, whereas the quasinormal approximation to the propagated difference at sufficiently late times gives
\be
 \begin{split}
 G_Q(t,R)-G_{Q,f}(R)\simeq{}&
 \sum_{n,m}\int\frac{\dd^{d-1}k}{(2\pi)^{d-1}}\,
 e^{2ik_1R}c_{nm}(\vec k)\\
 &\times e^{-it[\omega_{n,Q}(\vec k)+\omega_{m,-Q}(\vec k)]}.
 \end{split}
 \label{eq:ch-transient}
\ee
Here $c_{nm}$ includes the two projections of the difference of the full shell covariances, including the terms omitted in the pole approximation (\ref{eq:ch-initial-covariance}), and the boundary normalization. The representation (\ref{eq:ch-transient}) is particularly useful in the regime $t\sim R$ and beyond causal overlap at $t>R$, with the temporal expansion understood at the momenta relevant to the Fourier integral. At small real momenta an isolated slow mode can dominate after a finite relaxation time, while the temporal relaxation scales need not be bounded uniformly in momentum, as illustrated by the slowly damped high-momentum modes studied in \cite{Festuccia:2009}. The use of a single momentum curve in the macroscopic limit therefore requires control over the other temporal branches and over the deformation of the momentum contour.

Let us distinguish the two possible orderings of the equilibrium screening momenta. For $p_i<p_f$ the initial spatial pole is closer to the real momentum axis than the final one, and the final screening pole is outside the interval of imaginary momenta accessible by a contour deformation up to the initial pole. This allows us to develop a saturation criterion from the momentum curve of a selected branch at finite $M,Q$ and away from a static critical point, subject to the spectral and contour selection conditions.

For the reversed screening contrast $p_i>p_f$, possible for nonisentropic charging, the initial covariance is regular at $\vec k^{\,2}=-p_f^2$, so the residue of $\mathcal C_i-\mathcal C_f$ at the final static pole is opposite to that of the final equilibrium covariance. Since the final static mode at $ip_f$ has vanishing frequency, the pole residue is unchanged by the characteristic propagation in the final geometry. Upon deforming the contour in (\ref{eq:ch-transient}) past this pole, the corresponding residue cancels the leading pole contribution of $G_{Q,f}$. The comparison of the equilibrium exponent with the transient exponent as two independent contributions is therefore insufficient for this ordering. In particular, such a comparison by taking the minimum with $p_f$ would already give an incorrect exponent in the linear regime, in which $\mathcal F$ can be larger than $p_f$ since $\mathcal F(0)=p_i$. A separate consideration of the Fourier integral accounting for the cancellation is required, and we will analyze this situation close to a static critical point.

Let us first consider $p_i<p_f$ and a contributing branch of the momentum curve connected to the equilibrium point $(p_f,0)$. For the pair of final frequencies in (\ref{eq:ch-momentum-correlator}) continued to $k_1=ip$, with vanishing transverse momentum, the exponent in (\ref{eq:ch-transient}) gives the family of straight lines
\be
 F(p,\theta)=p+\theta j_f(p).
 \label{eq:ch-contact-lines}
\ee
If the contribution on a contour shifted to imaginary momentum $ip$ has its smallest real exponent at vanishing real momentum, we obtain the strongest exponential bound by maximizing (\ref{eq:ch-contact-lines}) over the accessible shifts. When a saddle or the initial pole realizes this bound with a nonzero projection and the other contributions are subdominant, this bound becomes the leading transient exponent. For $p_i<p_f$ the initial pole limits the accessible shifts to $0\leq p\leq p_i$ in the absence of other intervening singularities, while the equilibrium screening pole lies beyond this interval. If the stationary contribution and the leading transient do not cancel at exponential order, the macroscopic evolution is then described by
\be
 \mathcal F(\theta)=\min\left[p_f,\max_{0\leq p\leq p_i}
 \big(p+\theta j_f(p)\big)\right].
 \label{eq:ch-branch-selection}
\ee
The maximization is associated with the selection of the momentum in the Fourier integral, whereas the minimization accounts for the competition with the equilibrium correlator. For sufficiently small $\theta$ the maximum is attained at $p_i$, recovering the exponent of (\ref{eq:ch-intermediate-correlator}) in the macroscopic limit. Under the same spectral and contour assumptions, the time after which the transient exponent is no smaller than $p_f$ is determined by
\be
 \frac{R}{t_{\rm sat}}=
 \max_{0\leq p\leq p_i}\frac{j_f(p)}{p_f-p}.
 \label{eq:ch-sat-ratio}
\ee
As in the construction (\ref{eq:probe-lin-sat}), the ratio in (\ref{eq:ch-sat-ratio}) is the absolute value of the slope of a secant connecting a point on the critical momentum curve to the equilibrium point. The saturation time is now determined by the largest such slope over the accessible momenta.

\paragraph{Direct saturation.} If the maximum in (\ref{eq:ch-sat-ratio}) is attained at the initial momentum, the linear regime (\ref{eq:ch-linear}) extends to saturation at
\be
 \frac{t_{\rm sat}}R=\frac1{v_{Q,\rm rel}}=
 \frac{p_f-p_i}{j_f(p_i)}.
 \label{eq:ch-sat-direct}
\ee
For a curve strictly concave on the interval $[0,p_f]$ this mechanism is realized in (\ref{eq:ch-branch-selection}), since the secant slope increases with $p$ and attains its maximum over the accessible interval at $p_i$. In particular, if $w_*>0$, the ordering $w_*<v_{Q,\rm rel}<u_f$ discussed following (\ref{eq:ch-relative-velocity}) gives $t_{\rm sat}<R/w_*$, so that equilibrium is reached before the temporal exponent can be governed by a regular interior saddle. At small screening contrast on a branch with direct saturation, the expansion (\ref{eq:ch-weak-growth}) gives $u_ft_{\rm sat}/R=1-j_f''(p_f)(p_f-p_i)/(2u_f)+O((p_f-p_i)^2)$.

\paragraph{Saturation through an interior saddle.} If the largest secant slope is attained at a regular interior point $0<p_c<p_i$, the saturation time is determined by the tangent to the momentum curve passing through $(p_f,0)$
\be
 j_f(p_c)+(p_f-p_c)j_f'(p_c)=0,\qquad
 \frac{t_{\rm sat}}R=-\frac{1}{j_f'(p_c)}.
 \label{eq:ch-sat-interior}
\ee
In this case a linear extrapolation from (\ref{eq:ch-linear}) generally overestimates the saturation time. For a smooth detachment of the selected momentum from $p_i$ the onset of the saddle regime occurs at $t_0/R=1/w_*$ with $w_*>0$, and $w(p)=-j_f'(p)=R/t$ thereafter. This smooth detachment requires the relevant part of the momentum curve to be concave and the saddle to remain dominant. In contrast to the full-width tube of (\ref{eq:probe-tube}), on a regular maximizing saddle with $j_f''(p)<0$ the selected momentum decreases as time increases. The curvature also determines the evolution of the exponent along this part of the curve, since $\partial_\theta\mathcal F=j_f(p)$ and $\partial_\theta^2\mathcal F=-1/[\theta^3j_f''(p)]$. In analogy with (\ref{eq:probe-boundary-reconstruction}), the selected portion of the momentum curve can be reconstructed from the evolution of the correlator using $p=\mathcal F-\theta\partial_\theta\mathcal F$ and $j_f(p)=\partial_\theta\mathcal F$. When the curve is nonconcave, the selected momentum need not vary continuously, and the competition between the accessible saddles and the initial pole has to be resolved using (\ref{eq:ch-branch-selection}). In particular, the possibility of interior contact depends on the shape of the curve between the accessible momenta and $p_f$, and is excluded by strict concavity on the entire interval $[0,p_f]$.

\begin{figure}[t]
 \centering\includegraphics[width=0.59\textwidth]{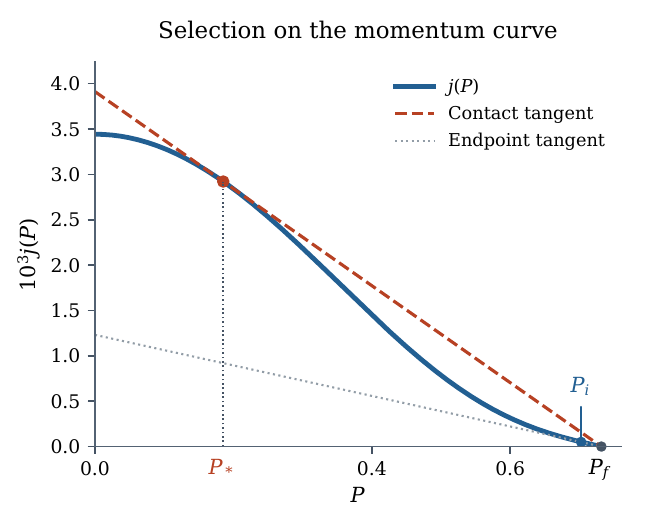}
 \caption{Interior contact for nonisentropic charging with $d=3$, $g=1/2$, $M=8$, $|Q|/M=2.3$, $\alpha_i=\alpha_f=1.8$, $z_f=1$ and $z_f/z_i=0.96$, satisfying $z_{\rm NEC}/z_i=1.14254$. In this figure $P=p/M$, $P_{i,f}=p_{i,f}/M$ and $j(P)=j_f(MP)/M$. The dashed line is the contact tangent to the momentum curve at $P_*=p_c/M$, passing through the equilibrium point $(P_f,0)$, while the dotted line is the tangent at the equilibrium endpoint. The momenta are $p_i\simeq5.61941$, $p_f\simeq5.85356$ and $p_c\simeq1.48244$, giving $t_{\rm sat}/R\simeq187.07$ from (\ref{eq:ch-sat-interior}) compared with $575.07$ from the linear extrapolation (\ref{eq:ch-sat-direct}).}
 \label{fig:ch-spectral-contact}
\end{figure}

The momentum curve in Fig.~\ref{fig:ch-spectral-contact} illustrates the saturation through an interior saddle for a strongly charged operator in the case of nonisentropic charging. The long relaxation time in this example is associated with a slowly damped exterior mode, with (\ref{eq:ch-sat-interior}) giving a saturation time well beyond causal overlap, although considerably smaller than that obtained from the linear extrapolation (\ref{eq:ch-sat-direct}). The same interior contact is obtained for the preparations corresponding to isoenergetic and energetic discharging in Fig.~\ref{fig:ch-charge-scan} with the same final state. The prediction concerns the selected spectral branch and relies on the spectral and contour conditions entering (\ref{eq:ch-branch-selection}).

\paragraph{Memory loss regime.} Both types of contact at $p<p_f$ have nonvanishing slope of $\mathcal F$ immediately before saturation. Denoting the equilibrium value of (\ref{eq:ch-response}) by $\mathcal I_{\rm sat}$, we have at leading macroscopic order $\mathcal I_{\rm sat}-\mathcal I(t,R)\simeq2j_f(p_c)(t_{\rm sat}-t)/M$, with $p_c=p_i$ for direct saturation. The leading deficit expressed through the time remaining until saturation is independent of $R$, as in the memory loss regime for the parallel-plane area functionals. An additional loss of information about the initial state occurs for an interior contact, since both $p_c$ and $t_{\rm sat}/R$ are then determined by the final state and the parameters of the operator, provided the initial edge lies above $p_c$ and the same saddle is selected. The preceding linear evolution still contains the initial screening momentum. These statements concern the approach to contact of the macroscopic exponent and do not account for the microscopic terminal regime or shifts of the contact due to the pole and saddle prefactors at finite $R$.

\subsection*{Saturation close to a static critical point}

An analytical description of saturation for both orderings of the screening momenta can be obtained close to an isolated static instability of the nonextremal charged scalar. On the stable side of the transition to a state with a scalar condensate the lowest screening momentum becomes small and the corresponding quasinormal frequency approaches zero \cite{Hartnoll:2008sc,Maeda:2009sc}. We take the soft-mode limit at fixed positive temperature, with the relevant momenta small on the microscopic scale and with the other modes separated on the momentum and frequency scales entering the critical expansion. The corresponding evolution is considered at times large compared with the relaxation times of the nonsingular modes, keeping the time dependence of the isolated soft mode. Expanding the simple soft frequency branch in $p^2-p_f^2$ using the projection leading to (\ref{eq:ch-endpoint-omega}), we obtain
\be
 j_f(p)\simeq D_f(p_f^2-p^2),\qquad
 D_f=\frac{I_fH_f}{4Q^2B_f^2+H_f^2}.
 \label{eq:ch-soft-dispersion}
\ee
For initial and final poles within the critical scaling regime and at such late times, retaining the soft contribution to the stationary and transient terms of (\ref{eq:ch-transient}) gives the projected correlator in momentum space
\be
 G_Q(t,k)\simeq\frac{Z_f}{k^2+p_f^2}
 [1-e^{-2D_f(k^2+p_f^2)t}]
 +\frac{Z_i}{k^2+p_i^2}e^{-2D_f(k^2+p_f^2)t},
 \label{eq:ch-soft-correlator}
\ee
where $Z_i,Z_f$ are the projected residues and regular contributions are omitted. The approximation applies on the long spatial and temporal scales of the soft mode, and the faster nonsingular modes are assumed not to dominate the Fourier integral at these scales. The subtraction cancels the final pole in the generated contribution at finite time, provided the initial covariance is regular at that pole. Introducing a Schwinger parameter $s$ and performing the Gaussian $k$ integral, the final contribution involves the interval $0<s<2D_ft$ with exponent $p_f^2s+R^2/s$, while the initial one involves $2D_ft<s<\infty$ with exponent $p_i^2s+R^2/s+2D_ft(p_f^2-p_i^2)$. Their free stationary points are at $s=R/p_f$ and $s=R/p_i$, respectively.

\begin{figure}[t]
 \centering\includegraphics[width=0.95\textwidth]{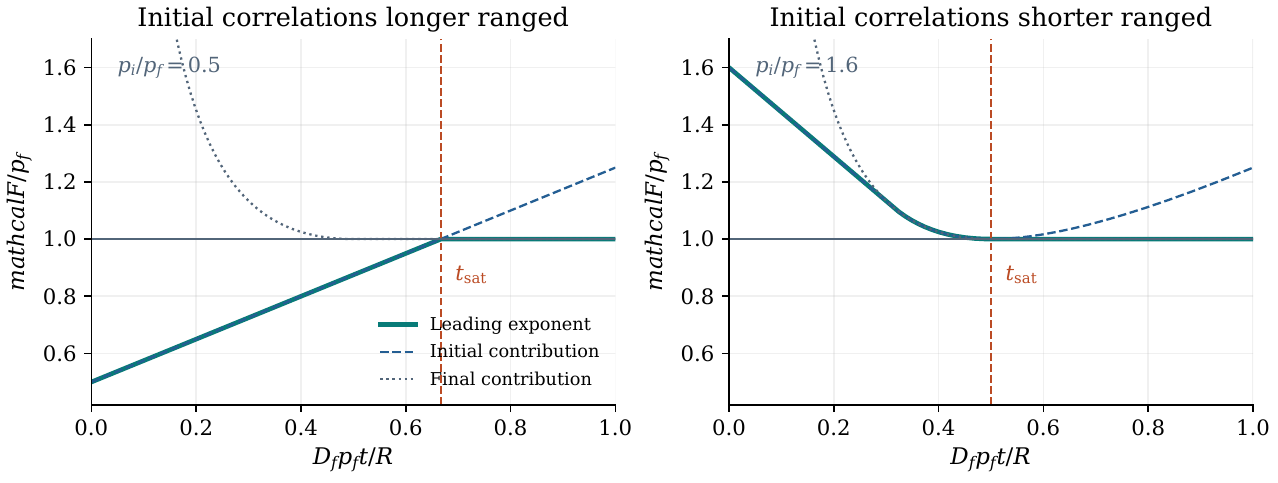}
 \caption{Analytical scaling curves of the leading exponent from (\ref{eq:ch-soft-correlator}). For $p_i/p_f=0.5$ (left) the initial pole remains selected until a contact with nonzero slope. For $p_i/p_f=1.6$ (right) there is an intermediate saddle regime followed by a contact with vanishing slope. The dashed and dotted curves are the exponents of the initial and generated final contributions.}
 \label{fig:ch-soft-contact}
\end{figure}

For nonzero small $p_i,p_f$ we consider the large-$R$ limit with $Rp_i,Rp_f\gg1$ and $t/R$ of order $1/(D_fp_f)$ at fixed ratio $p_i/p_f$, after the faster temporal modes have decayed. For $p_i<p_f$ the soft momentum curve (\ref{eq:ch-soft-dispersion}) is strictly concave up to the equilibrium point and gives direct saturation (\ref{eq:ch-sat-direct}), with nonzero slope at
\be
 \frac{t_{\rm sat}}R=\frac1{D_f(p_f+p_i)} .
 \label{eq:ch-soft-direct}
\ee
For $p_i>p_f$, possible for nonisentropic charging, the evaluation of the Schwinger integrals takes into account the cancellation of the final pole discussed above. The initial pole ceases to determine the Fourier integral at $t_0/R=1/(2D_fp_i)=1/w_*$. Subsequently the momentum of the saddle decreases from $p_i$ towards $p_f$ according to $p=R/(2D_ft)$, and the endpoint of the Schwinger integrals gives
\be
 \mathcal F(\theta)=D_fp_f^2\theta+\frac{1}{4D_f\theta},
 \qquad
 \frac1{2D_fp_i}<\theta<\frac1{2D_fp_f},
 \label{eq:ch-soft-saddle}
\ee
for generic nonvanishing projected contributions. The derivative of this exponent vanishes as the selected momentum reaches $p_f$, giving continuous contact with
\be
 \frac{t_{\rm sat}}R=\frac1{2D_fp_f}=\frac1{u_f}.
 \label{eq:ch-soft-cont}
\ee
These two cases are illustrated in Fig.~\ref{fig:ch-soft-contact}. Close to the continuous contact, $\mathcal F-p_f\simeq2D_f^2p_f^3[(t_{\rm sat}-t)/R]^2$, so that the initial screening momentum drops out of the deficit at this order. The coefficient in the mass-normalized logarithm retains a factor of $1/R$, in contrast to the size-independent linear deficit at a nonzero-slope exchange.

The limit in which the final screening momentum tends to zero calls for a different macroscopic scaling. To see this, consider the final state exactly at an isolated static critical point, $p_f=0$, with a regular projected initial covariance at zero spatial momentum. This requires a stable screened initial state, which can occur for nonisentropic charging provided the background satisfies (\ref{eq:c1-full-depth}) and the quadratic form (\ref{eq:ch-screening-rayleigh}) is strictly positive in the initial geometry. In the linearized soft-mode description (\ref{eq:ch-soft-correlator}) the final contribution to the correlator in position space is proportional to $\int_0^{2D_ft}ds\,s^{-(d-1)/2}\exp(-R^2/s)$. In the limit of large $R$ with $D_ft/R^2$ fixed, the initial contribution is suppressed by two additional inverse powers of $R$ if its Fourier transform is regular at zero momentum. Dividing by the equilibrium integral with infinite upper limit gives, for $d>3$,
\be
\frac{G_Q(t,R)}{G_{Q,f}(R)}\simeq
\frac{\Gamma\left(\frac{d-3}{2},\frac{R^2}{2D_ft}\right)}
{\Gamma\left(\frac{d-3}{2}\right)} .
\label{eq:ch-critical-diffusive}
\ee
Here $\Gamma(a,x)$ denotes the upper incomplete gamma function. In particular, for $d=4$ the ratio is $\operatorname{erfc}(R/\sqrt{2D_ft})$. The resulting critical relaxation scale is of order $R^2/D_f$, consistent with the dynamical critical exponent of the isolated scalar mode \cite{Maeda:2009sc}. The approach to equilibrium on this scale is gradual and the exponential screening rate used to define saturation earlier ceases to characterize the equilibration of the leading critical correlator. For $d=3$ the equilibrium integral is infrared divergent and requires a separate regularization. This result is restricted to the isolated Gaussian soft mode at finite final temperature, with the probe and critical limits taken so that nonlinear scalar effects and other modes can be neglected.

The soft approximation gives a controlled saturation analysis for both orderings of the screening momenta on the critical scales, provided the isolated soft contribution dominates the Fourier integral. In particular, (\ref{eq:ch-soft-correlator}) illustrates how the cancellation of the final pole can be accounted for explicitly in the momentum description and how continuous saturation emerges for the reversed screening contrast.

\subsection{Extremal quenches of charged operators}
\label{subsec:charged-extremal}

Let us now consider the evolution of charged correlators from initially extremal states, again restricting ourselves to the admissible transitions with increasing thermodynamic entropy density and positive final temperature. The final state is described by the same spectral construction as above, while the initial extremal throat modifies the screening spectrum entering the calculation of the bulk two-point function on the shell.

\subsubsection*{Equilibrium correlators}

At zero temperature the Matsubara sum in (\ref{eq:ch-thermal-fourier}) is replaced by a frequency integral, and the double horizon (\ref{eq:extremal-lapse}) changes the lowest spatial singularity from a discrete pole into a continuum threshold. The scalar index in the near-horizon $AdS_2$ geometry is
\be
 \nu_k^2=\frac14+\frac{M^2+k^2z_i^2-2g^2Q^2}{K}.
 \label{eq:ch-ext-index}
\ee
The role of this index in low-frequency correlators was studied in \cite{Faulkner:2009ads2,Iqbal:2011semlocal}. We consider the stable regime with $\nu_0^2>0$, excluding the marginal case, and retain the positivity condition (\ref{eq:ch-screening-rayleigh}) for the nonextremal final state.

To determine the position of the screening threshold and to exclude a discrete static pole below it, we introduce $u=z/z_i$, the Liouville coordinate $\dd\ell=\dd u/\sqrt{h_i}$ and $\psi=u^{(1-d)/2}h_i^{1/4}\phi$. The static equation (\ref{eq:ch-screening}) takes the form $-\partial_\ell^2\psi+V\psi=p^2z_i^2\psi$, where
\be
 V=\frac{M^2}{u^2}-2g^2Q^2 b(u)+W(u),\qquad
 b(u)=\frac{K(1-u^{d-2})^2}{(d-2)^2h_i(u)},
\ee
\be
 4W=(d^2-1)\frac{h_i}{u^2}-2(d-1)\frac{h_i'}u+h_i''
 -\frac{h_i'^2}{4h_i}.
\ee
Here primes denote differentiation with respect to $u$. As the horizon is approached, $V$ tends to $M^2+K/4-2g^2Q^2$. For the extremal RN function one has
\be
 1\leq b(u)\leq u^{-2},\qquad
 4W-Kb(u)\geq(d^2-1)(u^{-2}-b(u)).
\ee
The first bound follows from the quadratic expansion of $u^{-2}$ about $u^{d-2}=1$ and the monotonicity of $1/b$. For the second bound, introducing $r=d-2$ and $y=u^r$, the difference between the two sides equals $(r+1)^2[r^2y^2(1-u^2)-2ry(1-y)+(r+2)(1-y)^2]/(r^2h_i)$, which is nonnegative by the quadratic Taylor bound on $(1+w)^{-2/r}$ with $w=(1-y)/y$. It follows that $V\geq(M^2+K/4-2g^2Q^2)b(u)\geq M^2+K/4-2g^2Q^2$, so there is no discrete static pole below the continuum and the initial screening threshold is given by
\be
 p_i=\frac1{z_i}\sqrt{M^2+\frac{K}4-2g^2Q^2}.
 \label{eq:ch-ext-screen}
\ee
The bound (\ref{eq:ch-matsubara-bound}) continues to hold at nonzero Euclidean frequency with $p_i$ now the lower edge of the static spectrum. Matching the low-frequency solution in the throat to the exterior gives the separation of the first frequency-dependent spatial level from the threshold to leading order
\be
 p(\Omega)-p_i\simeq
 \frac{K\pi^2}{2p_i z_i^2\log^2(1/(|\Omega|z_i))}.
 \label{eq:ch-ext-level}
\ee
The regular inner solution cuts off the throat at $-\log(1-z/z_i)\simeq\log(1/(|\Omega|z_i))$, and matching the logarithmic derivatives of the outer and inner solutions quantizes the radial wave number over this interval. At large $R$ and fixed $M,Q$ with a regular nonzero threshold projection, the frequency integral yields the leading screening exponent $2p_iR$, with a correction of order $R^{1/3}$ to the logarithm of the correlator suggested by this matched expansion. The leading exponent in (\ref{eq:ch-equilibrium}) is therefore preserved with the replacement of the initial pole by (\ref{eq:ch-ext-screen}), although the prefactor of the nonextremal correlator no longer applies.

In the large-mass limit at fixed $\lambda$, (\ref{eq:ch-ext-screen}) gives $p_i/M\simeq z_i^{-1}\sqrt{1-2g^2\lambda^2}$ away from marginality, so in contrast to (\ref{eq:ch-screening-bound}) for a nonextremal geometry the leading horizon screening exponent is modified even at small nonzero $|\lambda|$. The neutral limit recovers the leading geodesic exponent. Another difference from the nonextremal preparations is the ordering of the equilibrium screening momenta. Using the monotonicity of the static radial quadratic form in horizon units discussed after (\ref{eq:ch-screening-bound}), we obtain
\be
 p_f z_f\geq p_i z_i,\qquad p_f>p_i
 \label{eq:ch-ext-order}
\ee
in all three allowed classes, including nonisentropic charging. The reversed screening contrast possible for quenches between nonextremal states is therefore excluded for the initially extremal setups considered here.

\subsubsection*{Early-time evolution}

The near-boundary calculation at $t\ll\min(R,z_i,z_f)$ is performed as in (\ref{eq:ch-characteristic})--(\ref{eq:ch-early}), using the exterior profile at the initial screening threshold as the shell datum, and gives the same early-time coefficients. In $d=3$ the bound $2g^2Q^2<M^2+K/4<\Delta^2$ together with (\ref{eq:c1-full-depth}) ensures that the coefficient in (\ref{eq:ch-early-exact}) is positive also for nonisentropic charging, while in higher dimensions an initial increase of the modulus of the correlator is still possible. The additional growth regime obtained from the extremal throat for neutral extremal surfaces does not follow from this calculation for charged correlators, for which the evolution at times beyond the early-time expansion has to be studied using the scalar spectrum.

\subsubsection*{Momentum curve and saturation}

In contrast to (\ref{eq:ch-poles}), the spatial contribution at the initial screening edge now comes from an integral over frequencies with no finite gap separating it from the rest of the spectrum. In the large-$R$ limit at fixed positive final temperature and sufficiently small $t/R$, the frequency region close to the threshold (\ref{eq:ch-ext-level}) controls the leading exponent. After the selection of an isolated contributing temporal branch of the final geometry we obtain the same linear evolution (\ref{eq:ch-linear}) in the interval $\tau_{\rm rel}\ll t\ll R$, with $p_i$ given by (\ref{eq:ch-ext-screen}). The matched asymptotic estimate of the subleading correction associated with (\ref{eq:ch-ext-level}) amounts to replacing $R$ with $R+t j_f'(p_i)$ in the fractional-power term. According to (\ref{eq:ch-ext-order}) and the positivity argument based on (\ref{eq:ch-screening-rayleigh}), the coefficient of linear growth is positive, so an initial increase of the correlator modulus predicts nonmonotonic evolution if the intermediate regime is realized.

The velocities are determined as before by (\ref{eq:ch-growth-velocities}) and (\ref{eq:ch-relative-velocity}), with the endpoint slope given by (\ref{eq:ch-endpoint-slope}). In particular (\ref{eq:ch-weak-growth}) applies to a regular simple branch at fixed nonzero final temperature and small screening contrast. In the joint limit towards final extremality the relaxation scales can become large and the endpoint expansion need not be uniform. The neutral near-extremal result (\ref{eq:probe-ext-momentum})--(\ref{eq:probe-ext-slope}) cannot be extended directly to charged operators, since the low-frequency scalar spectrum also changes in this limit.

For macroscopic times with $t/R$ fixed, the same saturation construction (\ref{eq:ch-sat-ratio}) can be used at leading exponential order, provided the selected spectral branch and the relevant momentum contours obey the conditions of (\ref{eq:ch-branch-selection}), with the accessible shifts now bounded by the initial screening threshold. The direct and interior contacts (\ref{eq:ch-sat-direct}) and (\ref{eq:ch-sat-interior}) and their corresponding memory loss regimes are therefore unchanged at this order. In contrast to the initially nonextremal case, (\ref{eq:ch-ext-order}) prevents us from approaching the final static critical point while the initial threshold in horizon units remains finite. A simultaneous limit towards marginality of the initial scalar and criticality of the final spectrum requires a separate consideration of the initial continuum and is not described by (\ref{eq:ch-soft-correlator}) with an isolated initial pole.

\subsection{Isentropic charging for charged operators}
\label{subsec:charged-c2}

Let us now turn to isentropic charging (\ref{eq:rnrn-case-C2}) at unchanged horizon position $z_h=z_i=z_f$. While the leading area density of a neutral surface is determined solely by this position, the leading screening exponent of a charged correlator depends also on the gauge field. Isentropic charging therefore does not in general lead to a degeneracy of the charged correlator at large spatial separation.

\subsubsection*{Equilibrium correlators and early-time evolution}

At positive initial and final temperatures the monotonicity of (\ref{eq:ch-screening-rayleigh}) at fixed horizon position gives $p_i>p_f$ for nontrivial charging. In the regime of exterior localization of the radial wave function, the leading large-mass screening exponent from (\ref{eq:ch-screening-wkb}) can already differ between the two states at order $M$. If both states satisfy the horizon screening condition (\ref{eq:ch-screening-bound}), this difference vanishes at leading order in $M$. To resolve the equilibrium change in the latter regime, we expand (\ref{eq:ch-screening}) at $1-z/z_h=O(M^{-1})$ and obtain from the regular decaying near-horizon wave function
\be
 p_a z_h=M+\chi_a+O(M^{-1}),\qquad
 \chi_a=\sqrt{\frac{4\pi T_a z_h}{2}-\frac{\lambda^2 E_a^2}{4}},
 \label{eq:ch-c2-screen}
\ee
where $E_a=-z_h^2A_a'(z_h)$ and we assume a positive radicand. The same combination of the horizon electric field and temperature appears in the endpoint velocity (\ref{eq:ch-wkb-velocity}). In particular $\chi_f<\chi_i$ for nontrivial charging, and at fixed large but finite $M$ the equilibrium change $\mathcal I_{\rm sat}\simeq 2R(p_f-p_i)/M$ remains extensive in $R$, with its coefficient of order $M^{-1}$ on the horizon branch. This is a distinction from (\ref{eq:probe-c2-edge}), since taking the large-mass limit first would suppress this contribution to the normalized logarithm of the correlator. The early-time evolution for $t\ll\min(R,z_h)$ still follows (\ref{eq:ch-early-exact}), with the sign of the coefficient determined by the competition between the metric and electric contributions even at equal thermodynamic entropy densities.

\subsubsection*{Relaxation and saturation at nonzero final temperature}

The intermediate regime is described by (\ref{eq:ch-linear}), with the initial pole now lying beyond the static endpoint of the final momentum curve. On the regular horizon branch, the same near-horizon expansion used in (\ref{eq:ch-c2-screen}) gives the large-mass approximation to the final quasinormal frequency at the initial pole
\be
 z_h\omega_f(ip_i)\simeq(\lambda E_f/2-i\chi_f)(\chi_f-\chi_i).
 \label{eq:ch-c2-mode}
\ee
Consequently, $j_f(p_i)<0$ on this branch and $\mathcal I$ decreases in the regime $\tau_{\rm rel}\ll t\ll R$ when this mode dominates. The evolution in this regime is governed by the screening contrast rather than by a subleading area deficit of the type (\ref{eq:probe-c2-exp}).

The reversed ordering $p_i>p_f$ means that the same cancellation of the final static pole discussed in connection with (\ref{eq:ch-transient}) must be taken into account for isentropic charging. In particular, one cannot determine the saturation time from (\ref{eq:ch-sat-ratio}). When both screening momenta lie in the isolated soft-mode regime the calculation based on (\ref{eq:ch-soft-correlator}) applies without modification, giving the intermediate saddle (\ref{eq:ch-soft-saddle}) and continuous saturation (\ref{eq:ch-soft-cont}), while a general determination of the saturation time away from criticality requires the corresponding Fourier integral with spectral branch selection.

\subsubsection*{Charging to extremality}

The equilibrium screening exponent of an exactly extremal final state reached by isentropic charging is determined by the same continuum threshold (\ref{eq:ch-ext-screen}) with the common horizon $z_h$, provided the extremal scalar satisfies the stability condition $M^2+K/4-2g^2Q^2>0$. The comparison of static quadratic forms at fixed horizon position again gives $p_i>p_f$, while the finite-temperature horizon expansion (\ref{eq:ch-c2-screen}) is no longer applicable to the final state. In addition, the final temporal spectrum develops a low-frequency continuum, so the mode selection and the isolated-frequency approximation used in (\ref{eq:ch-c2-mode}) require a different analysis. Unlike the algebraic relaxation (\ref{eq:probe-ext-c2}) derived for neutral extremal surfaces, the relaxation law of the charged correlator in this singular limit is outside the scope of our calculation.

\section{Conclusion}
\label{sec:conclusion}

In this paper we considered the process of equilibration in a holographic system initially in equilibrium at finite energy and charge densities, focusing on the role of the initial state at different stages of the evolution. By studying the entanglement entropy, spatial Wilson loops and two-point functions of neutral and charged operators, we were able to identify a number of common features of the relaxation of nonlocal observables and develop a description of their macroscopic evolution in terms of momentum curves.

The presence of a nontrivial initial state considerably enriches the possible scenarios of equilibration. At early times the dynamics is sensitive to the individual changes in the energy and charge densities, with different types of quenches characterized by different powers of time. In particular, for transitions at constant energy density the leading growth of the entanglement entropy becomes proportional to $t^d$, while more generally for observables described by extremal surfaces of dimension $k$ the leading power changes from $d-k+1$ to $2d-k-1$. Consequently, two quenches leading to the same final state from initial states with equal thermodynamic entropy densities can exhibit qualitatively different behavior at early times. The distinction between these preparations disappears in the subsequent macroscopic evolution of the neutral observables, which is determined entirely by the initial thermodynamic entropy density and the parameters of the final state.

Central result of this work is the formulation of the macroscopic dynamics of nonlocal observables in terms of a critical momentum curve $J_k(P)$. This description generalizes the membrane theory of entanglement growth to observables for which the corresponding membrane tension need not be a single valued function of the membrane slope. In the momentum representation the different branches of the tension are incorporated into a single geometrical object, whose properties determine both the evolution and the competition between different extremal surfaces. In particular, the initial state selects a point on the critical momentum curve of the final geometry, with the value and the derivative of the curve at this point determining the coefficient of linear growth and the leading correction associated with the curvature of the anchoring contour, respectively. The momentum curves associated with different observables are related to one another through the common bulk geometry, opening up the possibility of reconstructing the dynamics of one observable from the evolution of another.

The momentum representation also provides a unified interpretation of the characteristic velocities of equilibration and their relation to quantum chaos. The velocities introduced in this work admit a geometrical interpretation in terms of the slopes of tangents and secants of the critical momentum curve. In particular, the slope at the equilibrium endpoint is universally related to the butterfly velocity through $u_k=\sqrt{(d-1)/k}\,v_B$. In the limit of small contrast between the equilibrium area densities at fixed nonzero final temperature, the normalized evolution of the neutral observables is described by the same shrinking volume law, with the characteristic velocity $u_k$ depending on the dimension of the corresponding extremal surface. The identification of this velocity with the velocity of spreading of local perturbations is specific to the entanglement entropy.

While the different observables admit a common description in the momentum plane, the mechanisms of their saturation can differ considerably. For parallel-plane geometries the concavity or convexity of the critical momentum curve determines whether the evolution remains linear up to saturation or develops an additional nonlinear regime after the initial footprint becomes microscopic. Curves with a fold of the slope map give rise to a competition between different dynamical branches and allow for both continuous and discontinuous saturation. For round contours the saturation behavior exhibits a greater degree of universality. Throughout the admissible domain of quenches with a nonextremal final state, the observables described by surfaces with $k\geq3$ saturate continuously at $t_{\rm sat}=R/u_k$, independently of the curvature of their momentum curves. The circular Wilson loop, similarly to the entanglement entropy of a ball in $d=3$, is exceptional in this respect, with its saturation behavior depending on the curvature of the momentum curve near the equilibrium endpoint.

Another manifestation of the role of the initial state is found in quenches from extremal black holes. For sufficiently weak quenches the extremal throat of the initial geometry gives rise to an additional regime of growth preceding the macroscopic evolution, with the characteristic powers $t^{3/2}$ and $t^{1/2}$ depending on the type of quench and being common to all the neutral observables considered in this work. The vicinity of extremality also reveals the limitations of the universal behavior obtained in the limit of small contrast at fixed final temperature. When the contrast and the final temperature tend to zero simultaneously, the relation between the characteristic velocities depends on the way in which the initial and final states approach one another in the space of thermodynamic parameters. Remarkably, in this limit the shape of the rescaled critical momentum curve becomes universal, including for observables whose curves can be convex or folded away from extremality.

The study of charged operators allows us to extend the consideration of equilibration to observables sensitive directly to the bulk gauge field. The interaction with the gauge field modifies the early time evolution and can lead to nonmonotonic relaxation of the correlator, a possibility absent from the neutral geometric description considered above. Despite the different holographic prescription for calculating charged correlators, their evolution in the intermediate regime can again be described in terms of a momentum curve, now determined by the damping rates of the quasinormal modes of the final black hole. In the neutral semiclassical limit the corresponding interior branch reproduces the critical momentum curve of the geodesic. For charged operators the initial state selects a point on the momentum curve through its screening spectrum, which contains information about the initial temperature and charge density beyond that contained in the thermodynamic entropy density. In particular, the modification of the screening spectrum by the electric field allows for either ordering of the initial and final correlation lengths and, consequently, for different signs of the coefficient of linear growth. The geometry of the momentum curve also provides information about possible saturation mechanisms, although in this case its application requires establishing which branches of the spectrum contribute to the macroscopic evolution. Close to a static critical point the competition between these contributions can be studied analytically, revealing both continuous and discontinuous approaches of the leading screening exponent to its equilibrium value.

The momentum description allows us to distinguish several forms of memory loss in the process of equilibration. For the neutral observables the loss of dependence on the subsystem size in the vicinity of saturation generally leaves information about the initial state in the coefficient governing the approach to equilibrium. A stronger form of memory loss occurs when the evolution proceeds along a branch with a microscopic initial footprint, for which the leading normalized area becomes entirely determined by the final state and the scaled observation time. A similar phenomenon occurs for charged correlators when saturation is governed by an interior point of the momentum curve, in which case both the selected momentum and the saturation time per unit separation become independent of the initial state. Even in these regimes the initial state determines the preceding evolution and the conditions under which the corresponding branch becomes dominant.

The limiting case of isentropic charging provides a further illustration of the importance of considering different observables when studying equilibration. For all the neutral observables the leading volume contribution remains unchanged, with the evolution governed by the subleading area contribution. The corresponding relaxation is exponential at nonzero final temperature and becomes algebraic when the final state is extremal. Charged correlators, on the other hand, can distinguish equilibrium states with the same horizon position already through their extensive screening contribution. Subject to the limitations associated with the microscopic realization of such transitions, this example illustrates that the absence of evolution at the leading order of the membrane approximation does not in general imply the absence of relaxation of nonlocal correlations.

We expect that the momentum representation can be useful in the study of more general processes of equilibration, particularly in situations where the membrane description becomes multivalued or where the initial state introduces additional scales into the dynamics. It would be of interest to extend this formalism to inhomogeneous quenches and examine the relation between the momentum curves and the local hydrodynamic variables along the lines of \cite{MezeiVirrueta:2020}. Another direction is to explore the relation between the critical momentum curves of different observables and the dynamics of heavy probes, motivated by the connection between the membrane tension and the drag force found in \cite{Ageev:2026drag}. In the second part of this work we will consider the equilibration of charged states in systems of finite spatial volume, where the size of the system imposes additional restrictions on the possible transitions and the subsequent relaxation dynamics.\footnote{The authors used AI tools during work on this manuscript. They reviewed and edited the content as needed and take full responsibility for the content of the publication.}

\FloatBarrier
\appendix
\section{Continuous saturation of round contours}
\label{app:ball-sign}

We establish the sign of (\ref{eq:probe-round-criterion}) for round contours with $k\geq3$, including the entanglement entropy of a ball in $d\geq4$. The proof uses the restriction $h_f(z_i)<0$ obeyed by the initial and final geometries for quenches with increasing thermodynamic entropy density, as follows from (\ref{eq:rnrn-nec-bulk-2}) and (\ref{eq:c1-full-depth}), and applies also at the limiting value $h_f(z_i)=0$ for a nonextremal final black hole. We first prove the required pointwise inequality for the entanglement entropy, for which the membrane tension is available explicitly, and extend this inequality to general $k$ by comparing the critical momentum curves at fixed radial depth. All statements concern the regular macroscopic critical families.

\subsection*{Entanglement entropy of the ball}

It is convenient to introduce the dimensionless quantities $B=v_B^2$, $b=(d-2)/d$, $\gamma=B/(1-B)$ and $Q=(1+b)\gamma$, which are local to this Appendix. In particular $1/2\leq b<1$, $B>0$ and $Q>0$. From (\ref{eq:tension}) and (\ref{eq:membrane-vb}) we express the tension as
\be
\mathcal E^2(w)=F(X),\qquad X=w^2,\qquad
F(X)=\frac{(1-B)^{1+b}}{b}(1-X)^{-b}-\alpha_f.
\ee
We introduce $r=1-w^2/B$ and $r_*=1-w_*^2/B$, so that $0\leq r\leq r_*\leq1$ along the dynamical branch. In terms of these variables, define
\be
g(r)=(1+\gamma r)^{-1-b},\qquad
Z(r)=\frac{F(B(1-r))}{B}
=1+\frac{(1+\gamma r)^{-b}-1}{b\gamma}.
\ee
Using $F_X=g(r)$, $Z'(r)=-g(r)$ and $\mathcal E'(w)=wF_X/\mathcal E(w)$, we obtain the dimensionless negative Hamiltonian density
\be
j(r)=\frac{\mathcal E(w)-w\mathcal E'(w)}{v_B}
=\frac{N(r)}{\sqrt{Z(r)}},\qquad
N(r)=Z(r)-(1-r)g(r).
\ee
The characteristic equation (\ref{eq:ball-sat-characteristic}) becomes $j(r(y))=j(r_*)y^{-D}$.

It is sufficient to prove
\be
\frac{j(r)}{r}>j(r_*),\qquad 0<r<r_*.
\label{eq:app-ball-pointwise}
\ee
Indeed, this inequality implies $r(y)<y^{-D}$ and, consequently, $w(y)/v_B>\sqrt{1-y^{-D}}$. For $D=d-2\geq2$ it then follows that
\be
v_B C_{\rm ball}
=-1+\int_1^\infty dy\left[\frac{1}{\sqrt{1-r(y)}}-1\right]
<-1+\int_1^\infty dy\left[\frac{y}{\sqrt{y^2-1}}-1\right]=0.
\label{eq:app-ball-integral}
\ee
We establish (\ref{eq:app-ball-pointwise}) separately in two parameter ranges.

\paragraph{The range $Q\geq4/5$.}
At fixed $Q$ and $r$ the function $g(r)=(1+Qr/(1+b))^{-1-b}$ decreases with $b$, and it also decreases with $Q$. This follows from the inequality $\log(1+x)-x/(1+x)\geq0$ for $x\geq0$. Hence $g(1)\leq(15/23)^{3/2}<11/20$, while integrating $Z'=-g$ gives
\be
2Z(1)\geq 2\left[1-\frac{15}{4}\left(1-\sqrt{15/23}\right)\right]>11/20.
\ee
Both bounds follow by taking $Q=4/5$ and $b=1/2$. Since $N'(r)=-(1-r)g'(r)$, one has $j(1)=\sqrt{Z(1)}$ and $j'(1)=g(1)/(2\sqrt{Z(1)})<j(1)$.

To analyze the sign of the derivative of $j(r)/r$, we use
\be
j'(r)=\frac{\sqrt B}{2}\mathcal E''(w),\qquad
j''(r)=-\frac{B^{3/2}}{4w}\mathcal E'''(w).
\ee
Introducing $H=F_X$, $G=H_X/H$ and $A=H/F$, differentiation of the tension gives
\be
\frac{\sqrt F\,\mathcal E'''(w)}{3wHG}
=\left(2-\frac AG\right)(1-XA)+\frac{4X(2+b)}{3(1-X)}.
\ee
Here $G=(1+b)/(1-X)$, and
\be
\frac AG=\frac{b}{(1+b)[1-\alpha_f(1-X)^b/A_d(\alpha_f)]}.
\ee
The ratio $A/G$ is nonincreasing with $X$, while $1-XA$ is nonnegative and decreases with $X$, since $\partial_X(XA)=A[1-XA+XG]>0$. In the range where $2-A/G$ is negative its product with $1-XA$ therefore increases with $X$. Where $2-A/G$ is nonnegative, the right-hand side is positive for $X>0$. At $X=B$ one has $1-XA=0$, so that the right-hand side is positive. Consequently $j''(r)$ starts negative at $r=0$ and, with increasing $r$, can change sign at most once to positive.

Now $rj'(r)-j(r)$ vanishes at $r=0$, and its derivative is $rj''(r)$. It can initially only decrease and subsequently only increase towards its negative value at $r=1$. It follows that $(j/r)'<0$. Since $j'(r)>0$ by convexity of the tension, this proves $j(r)/r>j(1)\geq j(r_*)$ for $0<r<r_*$.

\paragraph{The range $0<Q\leq4/5$.}
We first use the depth restriction to bound the entropy contrast. With $\nu=(d-2)/(d-1)=2b/(1+b)$ the inequality $a(\xi^{-1/(d-1)})\leq0$ is equivalent to $\alpha_f-(1+\alpha_f)\xi^\nu+\xi^2\leq0$. Using $1+\alpha_f=2/[\nu(1+\gamma)]$, one obtains
\be
1+\gamma\geq\frac{2(1-\xi^\nu)}{\nu(1-\xi^2)}
\geq\frac{2+(1-\nu)(1-\xi)}{1+\xi}.
\ee
The second inequality uses the expansion of $1-\xi^\nu$ about $\xi=1$ through the quadratic term, with a nonnegative remainder. Hence $Q\geq2(1-\xi)/(1+\xi)$, or
\be
\xi\geq\frac{1-Q/2}{1+Q/2}.
\ee

By convexity of $\mathcal E$, the value $j(r_*)$ is the minimum of $(\mathcal E(w)-\xi w)/v_B$. As $b<1$, we have $g(r)\geq(1+Qr/2)^{-2}$ and $Z(r)\leq1-r/(1+Qr/2)$. Evaluating the expression for the minimum on the trial slope $w=v_B/2$, for which $r=3/4$, gives
\be
\begin{aligned}
\frac{j(r_*)}{Q}&\leq
\frac{\sqrt{1-\frac{3}{4(1+3Q/8)}}-1/2}{Q}
+\frac{1-\xi}{2Q}\\
&\leq\frac{9}{32(1+3Q/8)}+\frac{1}{2+Q}\equiv U(Q).
\end{aligned}
\ee
For a lower bound on $j(r)/r$ we integrate $N'(r)=Q(1-r)(1+\gamma r)^{-2-b}$, which gives
\be
\frac{N(r)}{Qr}=\int_0^1 dx\,(1-rx)(1+\gamma rx)^{-2-b}.
\ee
Since $(2+b)/(1+b)\leq5/3$, using $\log(1+x)\leq x$ and the convexity of the exponential under the positive weight $1-rx$, we find
\be
\frac{N(r)}{Qr}\geq
\left(1-\frac r2\right)e^{-u},\qquad
u=\frac{5Qr(3-2r)}{9(2-r)}.
\ee
From $e^{-u}\geq(2-u)/(2+u)$ for $0\leq u<2$ and the upper bound on $Z(r)$ it follows that
\be
\frac{j(r)}{Qr}\geq
\frac{(1-r/2)(2-u)}{(2+u)\sqrt{1-r/(1+Qr/2)}}\equiv L(r,Q).
\ee

It remains to compare the two elementary bounds $L(r,Q)$ and $U(Q)$. Both decrease with $Q$. For each of the intervals $[Q_0,Q_1]=[0,1/2],[1/2,7/10],[7/10,4/5]$, it suffices to show $L(r,Q_1)>U(Q_0)$ for $0\leq r\leq1$. Squaring and taking the difference reduces the inequality to positivity of
\be
\left(1-\frac r2\right)^2\left(\frac{2-u(r,Q_1)}{2+u(r,Q_1)}\right)^2
-U(Q_0)^2\left(1-\frac{r}{1+Q_1r/2}\right).
\label{eq:app-ball-polynomial}
\ee
Substituting $r=x/(1+x)$ with $x\geq0$, clearing the positive denominators and removing the common positive integer factor gives a polynomial of degree seven. For completeness its coefficients in ascending powers of $x$ are given in Table~\ref{tab:app-ball-polynomial}. All are positive, with the coefficient of $x^7$ also establishing the strict sign at $r=1$ by continuity of the original rational expression.

\begin{table}[htbp]
\centering
\small
\setlength{\tabcolsep}{3.5pt}
\begin{tabular}{c|c|rrrr}
$[Q_0,Q_1]$&$U(Q_0)$&\multicolumn{4}{c}{$x^0,\ldots,x^3$}\\
&&\multicolumn{4}{c}{$x^4,\ldots,x^7$}\\\hline
$[0,1/2]$&$25/32$&8273664&29189376&37329516&20197287\\
&&3903744&643770&677364&179455\\[2pt]
$[1/2,7/10]$&$121/190$&2224869120&8834234112&13675534092&10567647477\\
&&4343900568&983067645&143695366&15432212\\[2pt]
$[7/10,4/5]$&$3235/5454$&31235043420&125240986188&195025285035&150333336690\\
&&59414580787&11057517645&737107350&18144997
\end{tabular}
\caption{Coefficients of the primitive numerator polynomial obtained from (\ref{eq:app-ball-polynomial}) for the three ranges of $Q$.}
\label{tab:app-ball-polynomial}
\end{table}

We therefore have $j(r)/r>j(r_*)$ also at $0<Q\leq4/5$. In combination with (\ref{eq:app-ball-integral}) this proves $C_{\rm ball}<0$ in the leading membrane description over the full admissible domain for every integer $d\geq4$. The proof makes no assumption of small contrast or proximity to extremality.

\subsection*{Extension to arbitrary dimension of the surface}

We now extend the pointwise inequality (\ref{eq:app-ball-pointwise}) to arbitrary $1\leq k\leq d-1$. The case of interest for the saturation of round contours is $D=k-1\geq2$. With $r_k(P)=1-w(P)^2/u_k^2$ the inequality to be established takes the form
\be
 r_k(P)<\frac{J_k(P)}{J_k(\xi_k)},\qquad \xi_k\leq P<1.
 \label{eq:app-probe-pointwise}
\ee
For $k=d-1$ this is precisely the result of the preceding consideration, with the endpoint $P=\xi_k>0$ included since $r_k(\xi_k)<1$. We will show that the ratio of the two sides of (\ref{eq:app-probe-pointwise}) at a fixed critical radial depth increases when $k$ is increased towards $d-1$, keeping the initial and final black hole geometries fixed.

For a neutral final black hole and $2k<d$ the slope $w(P)>u_k$ so that (\ref{eq:app-probe-pointwise}) holds immediately, as it does at the marginal value $2k=d$. For $2k>d$ we set $B_0=u_k^2=d/(2k)$ and use the explicit radial dependence of $w$ to express the negative Hamiltonian density in terms of $r_k$
\be
 \frac{J_k(r_k)}{u_k}
 =\frac{r_k}{1-B_0}
 \left(1+\frac{B_0r_k}{1-B_0}\right)^{-\frac{k}{d}-\frac12}.
 \label{eq:app-probe-neutral}
\ee
Since $J_k(r_k)/r_k$ decreases with $r_k$, the same argument leading from (\ref{eq:app-ball-pointwise}) to (\ref{eq:app-ball-integral}) proves (\ref{eq:app-probe-pointwise}) for neutral geometries. We now consider nonzero final charge.

We introduce $x=\log\zeta$, $\ell=\log(z_i/z_f)$ and the functions $g(x)=-a(e^x)$, $H(x)=g'(x)$ and $\kappa=H(0)=d-(d-2)\alpha_f>0$. In the following all quantities are dimensionless and the symbols $g$, $H$ and $r_k$ are local to this part of the proof. At a critical radial depth $x$ the stationarity relation (\ref{eq:probe-momentum-radial}) gives
\be
 P_k(x)^2=e^{-2kx}\left(1-\frac{2kg(x)}{H(x)}\right),\qquad
 \mathscr J_k(x)\equiv J_k(P_k(x))=
 \sqrt{2k}\frac{g(x)e^{-kx}}{\sqrt{H(x)}}.
 \label{eq:app-probe-radial}
\ee
The normalized slope deficit at this depth is $r_k(x)=[\kappa-H(x)+2kg(x)]/\kappa$, by (\ref{eq:probe-radial}) and $u_k^2=\kappa/(2k)$. We denote the critical depth at the initial momentum by $x_k$, so $P_k(x_k)=e^{-k\ell}$. It follows that
\be
 \frac{H(x_k)}{g(x_k)}
 =\frac{2k}{1-e^{-2k(\ell-x_k)}}.
 \label{eq:app-probe-initial-depth}
\ee
The function $g(x)=e^{dx}[1+\alpha_f-e^{-dx}-\alpha_f e^{(d-2)x}]$ is strictly logarithmically concave on $0<x<\ell$, since the positive function in brackets is strictly concave. Hence $H/g$ decreases with $x$, while the right hand side of (\ref{eq:app-probe-initial-depth}) increases both with $x_k$ and, at fixed $x_k$, with $k$. This gives a unique initial critical depth which decreases with increasing $k$. Also $H>0$ for $0\leq x\leq x_k$, and $P_k(x)$ decreases along this interval.

We prove the monotonicity of the ratio
\be
 \mathcal R_k(x)=r_k(x)\frac{\mathscr J_k(x_k)}{\mathscr J_k(x)},\qquad
 \left.\partial_k\log\mathcal R_k(x)\right|_{x,\ell}>0
 \quad\text{for}\quad
 0<x\leq x_k,\ \ r_k(x)>0.
 \label{eq:app-probe-monotonicity}
\ee
To this end we introduce $M=2k$, $n=d-2$, $A=M-d$ and $\delta=\ell-x_k$, together with
\be
 \chi(x)=\frac{\alpha_f(e^{(2d-2)x}-1)}{(1+\alpha_f)(e^{dx}-1)},
 \qquad B(x)=\frac{n\chi(x)}{1-\chi(x)}.
\ee
The depth restriction ensures $\chi(\ell)\leq1$, while for $0<x<\ell$ we have $0<\chi(x)<1$. Direct substitution gives $(\kappa-H+Mg)/g=A+B$. The value $\mathscr J_k(x_k)=J_k(e^{-k\ell})$ is stationary with respect to the radial coordinate in (\ref{eq:probe-critical-envelope}), so its $k$ derivative at fixed $\ell$ can be computed without differentiating $x_k$. Using (\ref{eq:app-probe-radial}) we obtain
\be
 \partial_k\log\mathcal R_k(x)
 =\frac{2}{A+B(x)}-(x_k-x)-E_M(\delta),\qquad
 E_M(\delta)=\frac1M-\frac{\delta}{e^{M\delta}-1}.
 \label{eq:app-probe-derivative}
\ee
The last function is the mean of the distribution proportional to $e^{-My}$ on $0<y<\delta$, so that $0<E_M(\delta)<\delta/2$, and it decreases with increasing $M$ and increases with increasing $\delta$. Another useful relation follows from
\be
 \frac{\dd\log\chi}{\dd x}=
 \frac{2d-2}{1-e^{-(2d-2)x}}-\frac d{1-e^{-dx}}>\frac n2.
\ee
Here the inequality follows by writing $b/(1-e^{-bx})=b/2+(b/2)\coth(bx/2)$ and using the monotonicity of the second term with $b$. Integration up to $\ell$, with $\chi(\ell)\leq1$, therefore gives
\be
 \ell-x<\frac{2}{n}\log\left(1+\frac nB\right)<\frac2B.
 \label{eq:app-probe-depth-bound}
\ee
We need only consider $A+B>0$, corresponding to positive $r_k$. For $A\leq0$, the positivity of (\ref{eq:app-probe-derivative}) follows immediately from (\ref{eq:app-probe-depth-bound}) since $x_k-x+E_M(\delta)<\ell-x<2/B\leq2/(A+B)$.

For $A>0$ the inequality $x_k\leq\ell/2$ follows by evaluating the two sides of (\ref{eq:app-probe-initial-depth}) at $x_k=\ell/2$, using $H(x)/g(x)=d/(1-e^{-dx})-\chi'(x)/(1-\chi(x))$ and $M>d$. It follows that $x_k\leq\delta$. If $B\geq3A$, we have
\be
 x_k-x+E_M(\delta)
 <x_k-x+\frac{\delta}{2}
 \leq\frac34(\ell-x)<\frac{3}{2B}\leq\frac{2}{A+B}.
\ee
It remains to consider $A>0$ and $0<B<3A$. Equation (\ref{eq:app-probe-initial-depth}) takes the form
\be
 \frac{d}{e^{dx_k}-1}-\frac{M}{e^{M\delta}-1}
 =A+\frac{\chi'(x_k)}{1-\chi(x_k)}
 \geq A+\frac B2.
\ee
Since $A=M-d\leq n<d$, $x_k\leq\delta$, and the function $f(y)=y/(e^y-1)$ is convex for $y>0$, the function $\lambda/(e^{\lambda x_k}-1)-(\lambda+A)/(e^{(\lambda+A)\delta}-1)$ decreases with $\lambda$. Its value at $\lambda=A$ thus gives
\be
 \frac{A}{e^{Ax_k}-1}-\frac{2A}{e^{2A\delta}-1}\geq A+\frac B2.
\ee
From (\ref{eq:app-probe-depth-bound}) we also have $\delta<(2/A)\log(1+A/B)$, since $n\geq A$. Introducing $\eta=B/(A+B)<3/4$, using the preceding bound on $x_k$ and $E_M(\delta)\leq E_{2A}(\delta)$, and increasing $\delta$ to its upper bound in these estimates, we obtain
\be
 A[x_k-x+E_M(\delta)]\leq
 \log(1+1/U)+\frac12+\frac{2\eta^4\log\eta}{1-\eta^4},
 \qquad U=\frac{2-\eta}{2(1-\eta)}+\frac{2\eta^4}{1-\eta^4}.
 \label{eq:app-probe-last-bound}
\ee
The right hand side is smaller than $2(1-\eta)$. Indeed, using $\log(1+z)\leq z(2+z)/[2(1+z)]$ for $z\geq0$ and $\log\eta\leq-2(1-\eta)/(1+\eta)$, the difference between $2(1-\eta)$ and the resulting rational upper bound in (\ref{eq:app-probe-last-bound}) is
\be
 \frac{(1-\eta)^2\Pi(\eta)}{2(1+\eta)^2(1+\eta^2)(4+\eta+\eta^2+\eta^3+\eta^4)(2+\eta+\eta^2+\eta^3+3\eta^4)},
\ee
where
\be
\begin{aligned}
 \Pi(\eta)={}&12+30\eta+29\eta^2-6\eta^3-8\eta^4-10\eta^5
 -30\eta^6\\
 &-54\eta^7-28\eta^8-28\eta^9-23\eta^{10}-12\eta^{11}.
\end{aligned}
\ee
The function $\Pi(\eta)/\eta^2$ decreases on $0<\eta\leq3/4$, while $\Pi(3/4)=1580853/65536>0$. It follows that $x_k-x+E_M(\delta)<2(1-\eta)/A=2/(A+B)$, establishing (\ref{eq:app-probe-monotonicity}) also in this range.

Consider now a given starting value of $k$ and fixed $0<x\leq x_k$ with $r_k(x)>0$. As $k$ increases, $r_k(x)$ increases and $x_k$ decreases. If $x\leq x_{d-1}$, the monotonicity in (\ref{eq:app-probe-monotonicity}) together with the entanglement entropy inequality (\ref{eq:app-ball-pointwise}) gives $\mathcal R_k(x)\leq\mathcal R_{d-1}(x)<1$. If instead $x=x_{k_0}$ for some intermediate dimension $k_0\leq d-1$, we have $\mathcal R_k(x)\leq\mathcal R_{k_0}(x)=r_{k_0}(x)<1$ since $w_{k_0}^2(x)>0$. For $r_k(x)\leq0$ the inequality is immediate. This completes the proof of (\ref{eq:app-probe-pointwise}) for the whole interval $\xi_k\leq P<1$.

Finally, using (\ref{eq:probe-hamiltonian}) in (\ref{eq:app-probe-pointwise}) we have $r_k(P(y))<y^{-D}$, so for $D\geq2$
\be
 u_k C_k<-1+\int_1^\infty dy\left[\frac1{\sqrt{1-y^{-D}}}-1\right]\leq0.
\ee
The same inequality with upper limit $R/s_c$ implies $t(s_c)<R/u_k$ for every $s_c>0$ at macroscopic order. Hence the regular round critical branches with $k\geq3$ cannot have a finite macroscopic initial footprint at or after contact, even if the slope map has a fold. The disappearance of the footprint forces the growth rate to vanish, giving the continuous saturation following from (\ref{eq:probe-round-criterion}) and (\ref{eq:probe-hj-rate}).

\FloatBarrier

\end{document}